\documentclass[manuscript,nonacm]{acmart}

\setcopyright{none}
\AtBeginDocument{%
  }

\usepackage{multirow}
\usepackage{graphicx}
\usepackage{caption}
\usepackage{subcaption}
\usepackage{wrapfig}
\usepackage{booktabs}
\usepackage{amsfonts}
\usepackage{amsmath}

\usepackage{amssymb}
\usepackage{hyperref}
\usepackage{algorithm}
\usepackage{algpseudocode}
\usepackage{xr}
\usepackage{tcolorbox}
\usepackage{float}
\usepackage[T1]{fontenc}
\usepackage[utf8]{inputenc}
\usepackage{microtype}
\usepackage{adjustbox}
\usepackage{textcomp}
\usepackage{xcolor}

\newcommand{\SFull}{Full}
\newcommand{\SReuse}{Frozen+reuse}
\newcommand{\SNew}{Frozen+new}
\newcommand{\SScratch}{Scratch}

\providecommand{\editstart}{}
\providecommand{\editstop}{}
\renewcommand{\editstart}{}
\renewcommand{\editstop}{}

\begin{document}

\title{A Systematic Evaluation of Fine-Tuning Strategies for Selected Graph Foundation Models in Molecular Property Prediction}

\author{Linda Ungerboeck}
\affiliation{%
  \institution{University of Tennessee, Knoxville}
  \city{Knoxville}
  \state{TN}
  \country{USA}
}
\email{lungerbo@vols.utk.edu}

\author{Arindam Chowdhury}
\affiliation{%
  \institution{Oak Ridge National Laboratory}
  \city{Oak Ridge}
  \state{TN}
  \country{USA}
}
\email{chowdhurya1@ornl.gov}

\author{Massimiliano Lupo Pasini}
\affiliation{%
  \institution{Oak Ridge National Laboratory}
  \city{Oak Ridge}
  \state{TN}
  \country{USA}
}
\email{lupopasinim@ornl.gov}

\author{Prasanna Balaprakash}
\affiliation{%
  \institution{Oak Ridge National Laboratory}
  \city{Oak Ridge}
  \state{TN}
  \country{USA}
}

\renewcommand{\shortauthors}{Ungerboeck et al.}

\acmArticleType{Research}
\acmCodeLink{https://github.com/lungerbo/gnn_fine_tuning}
\acmContributions{LU, AC, PB.}

\begin{abstract}
We present a systematic analysis of fine-tuning strategies for selected graph foundation models (GFMs) in molecular property prediction. Using HydraGNN GFM2024 as the primary controlled model, we compare four adaptation strategies---full fine-tuning, training from scratch, and two frozen-parameter variants---across diverse molecular domains and data regimes. We further conduct targeted validation experiments using the PaiNN-based HydraGNN GFM2026 and MACE-MP-0, including fresh-head adaptation, pretrained-decoder reuse, full fine-tuning, and LoRA. Our experiments reveal that transfer effectiveness depends strongly on the alignment between pretraining and downstream data distributions, as well as the downstream property, model architecture, adaptation strategy, and available training data. Within GFM2024, full fine-tuning generally provides the strongest performance and data-efficiency gains in well-aligned regimes, including optimized molecular structures and molecular-dynamics configurations, while providing more limited benefits for transition-state structures. However, the cross-model results show that these trends are not universal. GFM2024 performs best on the selected QM9 properties and atomization energy, whereas GFM2026 and MACE-MP-0 perform substantially better on MD17, and MACE-MP-0 performs best on Transition1x. These findings provide task-dependent guidance for selecting pretrained models and fine-tuning strategies for molecular property prediction.
\end{abstract}

\maketitle

{\footnotesize \noindent This manuscript has been authored in part by UT-Battelle, LLC, under contract DE-AC05-00OR22725 with the US Department of Energy (DOE). The US government retains and the publisher, by accepting the article for publication, acknowledges that the US government retains a nonexclusive, paid-up, irrevocable, worldwide license to publish or reproduce the published form of this manuscript, or allow others to do so, for US government purposes. DOE will provide public access to these results of federally sponsored research in accordance with the DOE Public Access Plan (\url{http://energy.gov/downloads/doe-public-access-plan}).}

\section{Introduction}
\label{intro}
Molecular property prediction stands as a fundamental challenge in computational chemistry, materials science, and drug discovery, where understanding the relationship between molecular structure and function drives innovation across multiple domains. Graph neural networks (GNNs) have emerged as powerful tools for addressing these challenges by efficiently encoding the structural and relational patterns inherent in molecular systems~\cite{duvenaud2015convolutional, gilmer2017neural, schutt2017schnet, dimenet, zang2023hierarchical, gale-day2024proximity, chen2025uncertainty}. However, traditional GNN approaches face a critical limitation: they require substantial amounts of labeled training data for each new property or molecular system, creating a bottleneck precisely where data is most expensive and time-consuming to obtain---often requiring expensive quantum mechanical calculations or extensive experimental validation that can cost thousands of dollars per data point and days of supercomputing time per molecule.

The recent emergence of graph foundation models (GFMs)---models pretrained on large-scale datasets to learn broadly transferable representations---offers a promising solution to this data bottleneck~\cite{hu2020strategies, rampasek2022recipe, takeda2023multimodal, 10.1145/3624062.3626081, beaini2024towards, sypetkowski2024on, barrosoluque2024openmaterials2024omat24}. By leveraging \editstart large volumes of labeled and/or unlabeled molecular data \editstop during pretraining, GFMs can learn generalized chemical knowledge that potentially transfers to specialized downstream tasks \cite{mendez-lucio2024mole}, similar to breakthrough successes in natural language processing and computer vision~\cite{devlin2018bert, he2016deep}. However, despite recent benchmarks that compare fine-tuning mechanisms across multiple pretrained molecular models~\cite{liu2025roftmol}, detailed understanding remains limited for
large atomistic GFMs, particularly regarding which parameters should be
adapted, frozen, or reused across downstream tasks and data-availability
regimes.

Critical questions about optimal fine-tuning strategies remain largely unresolved in the molecular domain.
While recent work has \editstart shown that pretraining can improve molecular property prediction performance
and that foundation models can be fine-tuned effectively for specific downstream tasks
\cite{ept_2024, liu2025roftmol, mace_dataefficient_2025, zaverkin2023transfer}\editstop,
\editstart detailed investigations of how fine-tuning behavior varies across
different adaptation strategies, atomistic tasks, data regimes, and pretrained architectures remain limited\editstop.
Questions that motivate this study in the context of
\editstart foundation models for chemistry and materials science \editstop are:

\begin{itemize}
    \item When is full fine-tuning (consisting in updating all the parameters of the model) necessary?
    \item When can a frozen message-passing backbone provide useful transfer to a downstream task?
    \item How does performance vary with data availability?
    \item When does training from scratch remain competitive?
    \item To what extent do the fine-tuning trends observed within HydraGNN GFM2024 extend to GFM2026 and MACE-MP-0?
\end{itemize}
The transfer learning literature in computer vision and natural language processing has extensively studied these
questions, identifying phenomena such as catastrophic forgetting and negative transfer. However, the distinct characteristics of molecular data---including the importance of physical symmetries, the diversity of property types, and
varying scales of molecular systems---mean that findings from other domains may not directly apply to chemical
applications. Therefore, domain-specific investigations are essential to understand how these strategies perform in
molecular contexts. 

To address these open questions, we conduct a systematic empirical study centered on HydraGNN GFM2024. We first perform a controlled comparison of full fine-tuning, two frozen-backbone strategies, and training from scratch across different molecular tasks and data regimes. We then conduct targeted validation experiments using HydraGNN GFM2026 and MACE-MP-0 to assess which findings from the controlled GFM2024 study extend to other pretrained atomistic architectures and adaptation mechanisms. Our goal is to clarify when and why fine-tuning succeeds or fails across distinct molecular regimes. Figure~1 provides an overview of our experimental design.

The remainder of this paper is organized as follows. Section \ref{sec:background} presents the motivation behind developing and fine-tuning FMs for chemistry along with existing work in this field. Section \ref{sec:methods} describes the methodology used for the controlled GFM2024 fine-tuning study and the targeted validation experiments with GFM2026 and MACE-MP-0.  Section~\ref{sec:results} presents numerical results, which are later discussed in Section~\ref{sec:discussion}. Section~\ref{sec:conclusions} summarizes the conclusions from our work and presents future research directions.

\section{Background}
\label{sec:background}
The success of transfer learning in language and vision has sparked intense interest in foundation models (FMs) for molecular science \editstart~\cite{pretraining_attention_potentials_2024, zaverkin2023transfer, mace_dataefficient_2025, radova2025fine}\editstop. However, the unique characteristics of molecular data—graph structures, physical symmetries, and diverse property types—raise fundamental questions about how transfer learning principles translate to chemical domains. This section examines the theoretical foundations of transfer learning, reviews recent advances in molecular FMs, and situates our controlled GFM2024 study
and targeted cross-model validation within the broader landscape of fine-tuning research for chemistry.
\subsection{Transfer Learning and Foundation Models}

Transfer learning methods based on pretrained FMs have transformed multiple fields~\cite{devlin2018bert, he2016deep, brown2020language}, including natural language processing, computer vision, and speech recognition~\cite{howard2018universal, dosovitskiy2020image}. FMs learn in two main phases: first, they are trained on large datasets to learn generalizable representations, then adapted for specific task requirements~\cite{bommasani2021opportunities}. Pretrained models can significantly improve downstream task performance while reducing computational costs~\cite{ruder2019transfer}, \editstart thereby mitigating data and compute constraints for downstream tasks \editstop. This paradigm's success has driven interest in FMs for molecular and materials science applications, where data scarcity and experimental costs make transfer learning particularly attractive.

\begin{table}[h]
\centering
\caption{Domain-specific characteristics affecting transfer learning effectiveness}
\begin{tabular}{@{}llll@{}}
\toprule
\textbf{Domain} & \textbf{Data Structure} & \textbf{Symmetries} & \textbf{Transfer Challenges} \\ \midrule
Language & Sequential tokens & Word order & Syntax/semantics transfer broadly \\
Vision & Grid pixels & Translation, rotation & Low-level features transfer well \\
Molecular & Graph/3D geometry & Permutation, SE(3) & Property-dependent; physical laws \\ \bottomrule
\end{tabular}
\end{table}

\subsection{Related Work: Molecular Foundation Models}

Early work on molecular FMs investigated how to best apply graph neural networks and self-supervised learning to molecular representations. Hu et al.~\cite{hu2020strategies} systematically evaluated pretraining strategies for graph neural networks using molecular structures and protein-protein interaction networks, comparing node-level, edge-level, and graph-level objectives. Their results showed that proper pretraining substantially improves downstream molecular property prediction, particularly in low-data regimes. Building on this direction, subsequent work explored graph-based \editstart pretraining \editstop methods that leverage intrinsic molecular graph structure~\cite{liu2022graph, xu2025pretrained, LU2025491} .

Beyond graph-centric methods, recent research has \editstart also explored \editstop transformer architectures for molecular representation learning, which use attention mechanisms to capture long-range interactions~\cite{rampasek2022recipe}. Within this space, a number of equivariant \editstart and \editstop transformer-based geometric FMs have emerged. EquiformerV2~\cite{equiformerv2_2024} scales equivariant attention to higher-degree representations and has become widely adopted in materials FMs. EPT (Equivariant Pretrained Transformer)~\cite{ept_2024} provides a unified geometric FM spanning small molecules and proteins, raising questions about cross-domain transfer and catastrophic forgetting. Similarly, JMP~\cite{jmp_2024} jointly pretrains on molecules and materials, directly motivating investigations of task alignment across chemical domains. Equivariant neural networks~\cite{schutt2017schnet, satorras2021n} encode physical symmetries such as \editstart permutational, \editstop rotational and translational invariance, ensuring consistent predictions under geometric transformations \editstart and atom reordering\editstop—an essential property for accurately modeling quantum mechanical behaviors. Complementary work on pretraining attention-based deep learning potentials~\cite{pretraining_attention_potentials_2024} further shows that combining large-scale pretraining with finetuning yields data efficiency for organic molecules.

Large-scale molecular and materials FMs have also emerged. Merchant et al.~\cite{merchant2023scaling} showed that scaling both model size and the diversity of training data leads to improved performance across materials discovery tasks, training on millions of material structures. OMat24~\cite{barrosoluque2024openmaterials2024omat24} offers over 110 million DFT single-point calculations along with pretrained GFMs, while publicly available pretrained models such as MACE-MP-0 provide relevant external architectures for the targeted cross-model validation conducted in this work. Public pretrained equivariant potentials, including MACE-MP and MACE-foundations~\cite{mace_foundations_2024}, now cover broad chemical spaces and are widely fine-tuned for downstream materials problems. Hybrid models such as HIENet~\cite{hienet_2025}, which combine invariant and equivariant architectures, highlight the diversity of design choices explored in recent literature. These large-scale models generally improve generalization across chemical systems, though the optimal pathways for adapting them to specialized downstream tasks remain open questions.

\subsection{\editstart Fine-tuning Foundation Models for Chemical and Materials Systems \editstop}

A growing body of work examines how molecular FMs can be effectively adapted through fine-tuning\editstart~\cite{radova2025fine, mace_dataefficient_2025, zaverkin2023transfer, pretraining_attention_potentials_2024}\editstop. Studies have shown that FM potentials can achieve chemical accuracy when combined with targeted fine-tuning strategies. For example, \editstart Radova et al. \editstop~\cite{radova2025fine} showed benefits from partially frozen weight schemes when adapting MACE-MP to reactive surface chemistry and alloy property prediction, emphasizing the importance of identifying which parameters to adjust. Data-efficient fine-tuning protocols~\cite{mace_dataefficient_2025} show strong performance with limited data availability. Parameter-efficient fine-tuning methods such as low-rank adaptation (LoRA)~\cite{hu2022lora} provide an additional approach by updating a small number of trainable parameters while retaining most pretrained model weights. Practical fine-tuning platforms such as MatterTune~\cite{mattertune_2025} now support multiple leading backbones (ORB, MACE, EquiformerV2), reflecting growing community interest in standardized fine-tuning evaluations. \editstart HydraGNN is not among the backbones currently implemented in MatterTune, which would
require nontrivial adaptation of its native data pipeline to MatterTune's backbone abstraction. \editstop

\editstart A key challenge for fine-tuning FMs in chemistry is computational cost: fine-tuned models can be substantially more expensive than smaller from-scratch models trained for specific tasks. Addressing this cost-accuracy tradeoff is critical for practical deployment. Approaches such as mixture of linear experts (MoLE)~\cite{wood2025uma} and knowledge distillation offer promising pathways to reduce inference costs while maintaining the benefits of large-scale pretraining. \editstop

Despite this progress, systematic comparisons of fine-tuning strategies for large atomistic FMs remain limited. \editstart A recent benchmark, RoFt-Mol~\cite{liu2025roftmol}, addresses part of this gap by classifying eight fine-tuning methods into three mechanisms---weight-based, representation-based, and partial fine-tuning---and evaluating them across six pretrained molecular models and twelve downstream datasets. Our study addresses a complementary setting by performing an in-depth
controlled analysis within HydraGNN GFM2024 using dataset-alignment analysis, sample-efficiency curves, convergence dynamics, and representation-space diagnostics, together with targeted validation using GFM2026 and MACE-MP-0 to assess which observations extend across selected pretrained atomistic architectures. We therefore view our study as complementary to RoFt-Mol,
emphasizing mechanistic depth within GFM2024 together with targeted cross-model validation. \editstop
Even benchmarks of this scope primarily identify which fine-tuning mechanism performs best rather than explaining why. Questions such as how fine-tuning effectiveness varies across molecular property types, when full parameter adaptation is necessary, and when frozen-backbone or parameter-efficient strategies are sufficient remain open even after cross-architecture comparison. While transfer learning
research in computer vision and natural language processing has extensively analyzed related issues~\cite{yosinski2014transferable, kumar2022fine, ben2010theory}, the unique
characteristics of molecular data (e.g., physical symmetries,
heterogeneous property types, and scale variation) limit \editstart direct application \editstop of those findings. \editstart Our work complements this landscape by providing a systematic empirical analysis of fine-tuning behavior within GFM2024, together with targeted cross-model validation using GFM2026 and MACE-MP-0 across diverse molecular domains and data availability regimes. \editstop

\subsection{Graph Foundation Models and Fine-tuning Strategies}

GFMs are pretrained on large-scale datasets to learn broadly useful graph representations~\cite{hu2020strategies, liu2022graph}. Fine-tuning adapts these pretrained models for specific downstream tasks through gradient-based optimization to specialize the learned representations for the target application~\cite{howard2018universal}. When labeled training data is limited or costly to obtain, fine-tuning pretrained models for downstream tasks provides substantial benefits~\cite{yosinski2014transferable}. Fine-tuning GFMs involves adapting general-purpose representations, learned from large and diverse pretraining data, to often narrow and domain-specific downstream tasks. This adaptation can be hindered by mismatches in graph topology, feature distributions, and label semantics between the pretraining and fine-tuning datasets, leading to issues such as negative transfer or catastrophic forgetting. Moreover, graph-specific inductive biases (e.g., node and edge feature heterogeneity), varying graph sizes, and task-dependent relational structures—complicate gradient-based adaptation compared to Euclidean domains. The optimization dynamics are further influenced by model architecture choices (e.g., message-passing depth, normalization, or positional encodings), fine-tuning protocol (full-model versus partial or adapter-based tuning), and data regimes (low-label, noisy-label, or multi-task settings). These factors make fine-tuning GFMs a nontrivial process requiring careful experimental design and principled regularization strategies to ensure stable and effective transfer.

Success in the execution of the fine-tuning relies heavily on multiple factors~\cite{kumar2022fine}, most importantly the compatibility between the pretrained model and the target task, the similarity between the pretrained and fine-tuning data distributions, and the specific fine-tuning strategy being used~\cite{ben2010theory}. Understanding how to best fine-tune GFMs is critical for achieving optimal performance in real world applications. 

Molecular applications have distinct challenges for transfer learning compared to domains like natural language or images. Therefore, guidelines established for transformers in language and vision are not directly transferable to molecular and materials applications. Chemical systems obey fundamental physical laws that constrain valid molecular geometries and properties—representations must respect permutational symmetries (atom ordering should not affect predictions) and rotational/translational invariances (molecular orientation in space should not \editstart affect predictions\editstop). Pretraining objectives for molecules vary widely, such as masked atom prediction\editstart~\cite{hu2020strategies}\editstop, energy matching\editstart~\cite{pretraining_attention_potentials_2024}\editstop, and contrastive learning\editstart~\cite{liu2022graph}\editstop, each capturing different aspects of chemical knowledge. The diversity of molecular properties—from electronic structure (HOMO-LUMO gaps, orbital energies), thermodynamics (enthalpies, free energies), kinetics (reaction barriers, transition states), to spectroscopy—means that pretraining on one specific set of tasks might not benefit all downstream applications equally. The relationship between molecular structure and properties can vary drastically across chemical space, from small organic molecules to extended inorganic materials to biological macromolecules. Together, these sources of variability complicate the identification of an effective fine-tuning strategy for a given downstream task. 

In addition, recent work in computer vision and NLP has identified phenomena called "catastrophic forgetting" where fine-tuning can degrade useful pretrained features~\cite{kumar2022fine}, as well as "negative transfer" where pretraining actually hurts downstream performance\editstart~\cite{ben2010theory}\editstop. In the molecular domain, the conditions under which these phenomena occur remain unclear.

\section{Methods}
\label{sec:methods}

\subsection{HydraGNN GFM2024 Architecture}
\begin{figure}[H]
  \centering
  \includegraphics[width=\linewidth]{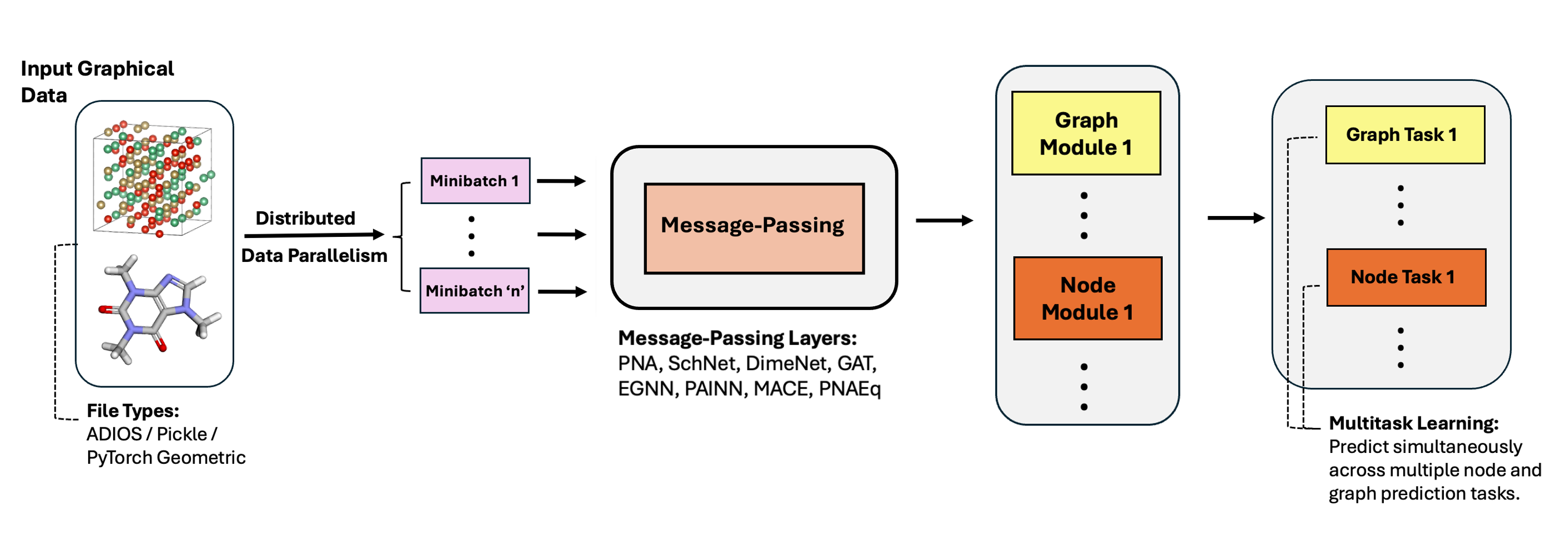}
  \caption{Illustration of a multi-tasking HydraGNN architecture that uses flexible graph embeddings built by different message passing layers for simultaneous prediction of graph-level and node-level outputs.}
  \label{fig:hydragnn-architecture}
\end{figure}

The primary GFM used in our controlled fine-tuning study was developed using HydraGNN~\cite{osti_code-121354, osti_2224153}, a scalable GNN architecture specifically designed for training and fine-tuning equivariant GNNs on large volumes of data using large-scale distributed computing resources. We illustrate the structure of the HydraGNN architecture used in this controlled
study  in Figure \ref{fig:hydragnn-architecture}. 
HydraGNN is suitable to our work for multiple reasons. Firstly, its equivariant architecture explicitly respects the permutational, rotational and translational symmetries fundamental to molecular systems, ensuring physically meaningful representations throughout the learning process. Secondly, HydraGNN has shown scalability to thousands of GPUs while maintaining computational efficiency, making it suitable for studying fine-tuning behavior in a production-scale GFM.  Thirdly, HydraGNN offers strong computational assistance for managing large-scale graph datasets and enables the methodical investigation of different fine-tuning strategies. Finally, HydraGNN provides publicly available pretrained models with documented training procedures, enabling reproducibility and fair comparison across fine-tuning strategies.

\subsection{Open-Source HydraGNN GFM2024}

\editstart The GFM used for the primary controlled study is one of fifteen HydraGNN architectures that were evaluated during hyperparameter optimization, all pretrained on five open-source datasets~\cite{LupoPasini2025HydraGNN}. We specifically use the model with hyperparameter configuration ID 229 for all GFM2024 fine-tuning experiments. The pretraining data comprises over 154 million atomistic structures, predominantly from the OC2020 dataset (materials and catalysts), with approximately 9 million molecular structures from ANI-1x, QM7-x, and related datasets. The pretraining covers both organic and inorganic compounds spanning over two-thirds of the natural elements of the periodic table. 

The GFM was pretrained with two separate prediction heads: one for energies (graph-level property) and one for forces (node-level property). For downstream graph-level property prediction, we use the pretrained graph-level branch, while the force prediction head remains unused. \editstop The GFM pretraining scaled to more than 16,000 GPUs on the OLCF-Frontier exascale system and over 2,000 GPUs on the NERSC-Perlmutter petascale system. \editstart The scale of the pretraining data and computational resources makes
this model a suitable production-scale setting for the controlled GFM2024
fine-tuning analysis. \editstop

The entire ensemble of HydraGNN Predictive GFMs is publicly available on Hugging Face (\url{https://huggingface.co/mlupopa/HydraGNN_Predictive_GFM_2024}) and also on the OLCF Data Constellation Facility.

\subsection{GFM2024 Fine-Tuning Strategies}
For the controlled GFM2024 study, we systematically evaluate the following four distinct fine-tuning strategies on each downstream task:

\begin{enumerate}
\item \textbf{Scratch-GNN: The Baseline for Comparison}

This baseline is completely free from pretraining and starts with random initialization for \emph{all} parameters, including the four-layer EGNN backbone and the graph-level prediction head~\cite{satorras2021n}. Due to the architecture being held constant across all GFM2024 experiments, this model represents the performance achievable by the network family when no external knowledge is provided. Critically, any improvements observed in fine-tuned settings can be attributed to information inherited from the GFM rather than architectural advantages, providing a fair comparison for evaluating the value of pretrained chemical knowledge.

\item \textbf{FT-Full: Complete Parameter Adaptation}

This approach loads the complete set of pretrained backbone \emph{and task-head} weights from the Graph Foundation Model (GFM2024, ID 229) and retains the original task head. All layers—including the pretrained backbone and head—are allowed to update during optimization~\cite{howard2018universal}. This configuration evaluates the transferability of the entire pretrained model (representation + head) and tests whether pretrained chemical knowledge can be effectively adapted to new tasks through full parameter optimization.

\item \textbf{Freeze MPNN – Reuse Head: Linear Probing with Pretrained Head}

We construct a linear-probe variant in which the EGNN backbone is \emph{frozen} and only the pretrained task head is fine-tuned~\cite{alain2016understanding}. This approach measures the expressiveness of the pretrained representation as a fixed feature extractor combined with the task head that was optimized during pretraining. Success in this regime would validate that the GFM already encodes features that are linearly separable for the target properties, with a task head that can directly transfer its learned mappings.

\item \textbf{Freeze MPNN – New Head: Pure Representation Transfer}

Finally, we freeze the backbone \emph{and} replace the task head with a randomly initialized new head, creating the most stringent test of representational quality~\cite{chen2020simple}. This approach keeps the backbone weights identical to those learned during pretraining, meaning the downstream task must be solved purely by learning a fresh mapping from static pretrained features. Any improvement over the scratch baseline in this setting reflects the intrinsic suitability of the pretrained embedding space, independent of any previously trained head. This strategy directly tests whether pretrained molecular representations alone—without backbone adaptation—can provide meaningful improvements for downstream prediction tasks.
\end{enumerate}
\begin{figure}[H]
  \centering
  \includegraphics[width=0.85\linewidth]{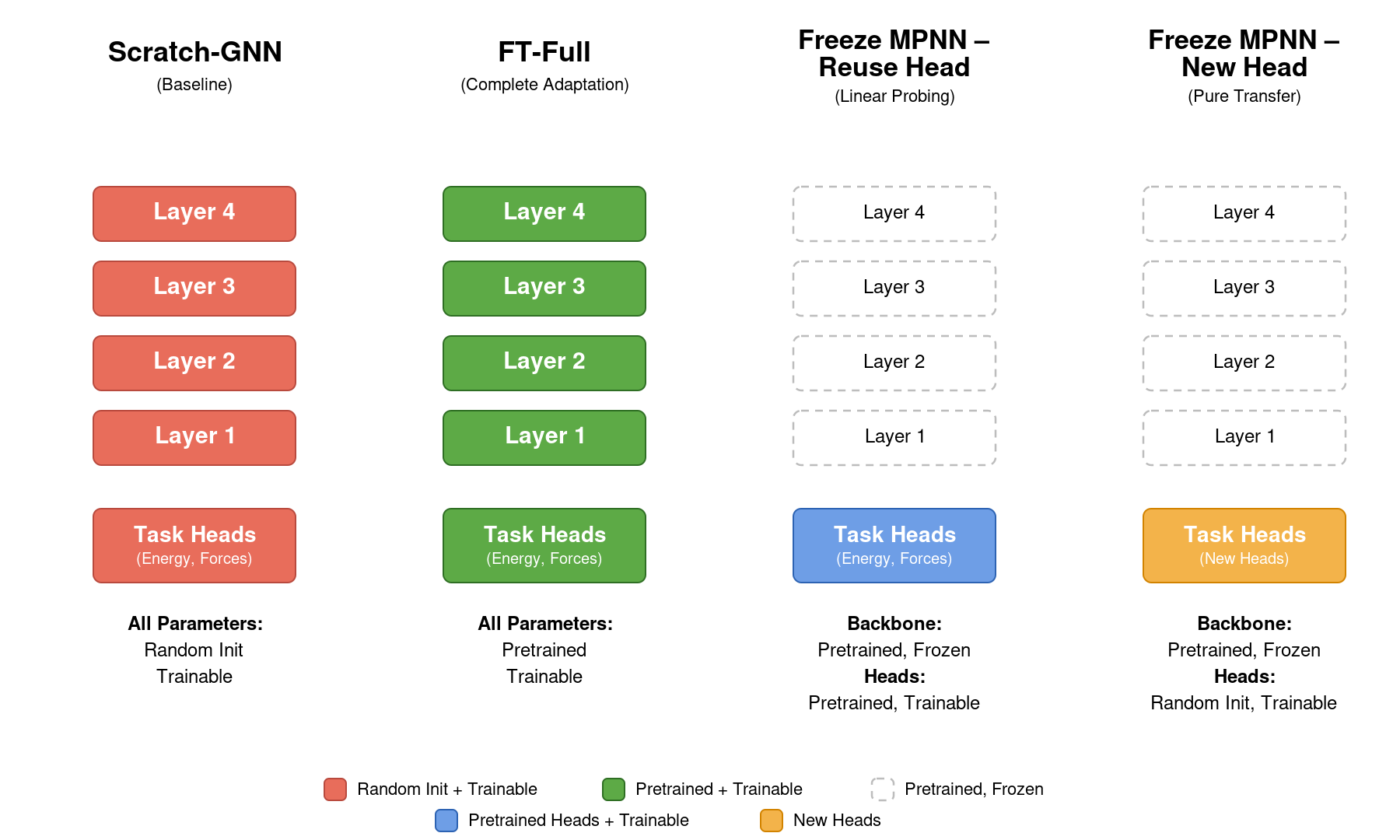}
  \caption{Overview of the four training strategies evaluated in
  the controlled GFM2024 study.}
  \label{fig:transfer_strategies}
\end{figure}

We focus on assessing how these different fine-tuning strategies alter predictive performance, sample efficiency, convergence speed, and representation quality. Within the controlled GFM2024 study, this experimental design enables us to answer when and why fine-tuning provides advantages over scratch training by isolating different aspects of knowledge transfer.

\begin{figure}[H]
  \centering
  \includegraphics[width=0.72\linewidth]{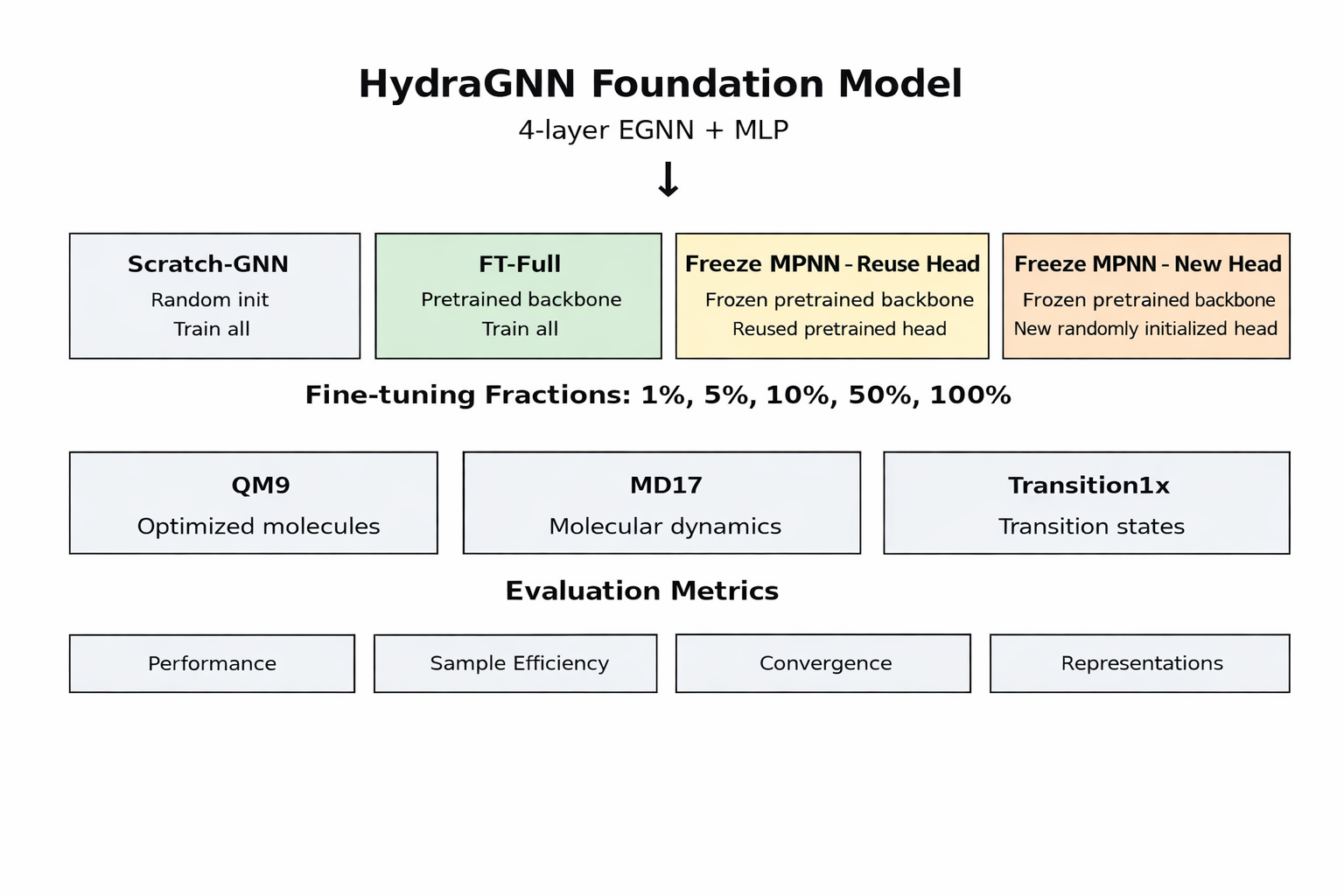}
  \caption{Overview: pretrained HydraGNN → adaptation strategies → datasets → evaluation metrics.}
  \label{fig:overview}
\end{figure}

We systematically evaluate the four GFM2024 training strategies along three critical dimensions: \emph{molecular domain diversity}, \emph{task complexity}, and \emph{data availability scenarios}. This systematic approach enables assessment of fine-tuning effectiveness across diverse molecular property prediction applications that practitioners encounter in real-world discovery.

\subsection{Targeted Cross-Model Validation}

\editstart
To assess whether the fine-tuning trends observed in the controlled GFM2024 study extend to other pretrained atomistic architectures, we conduct targeted validation experiments using HydraGNN GFM2026 and MACE-MP-0. These experiments are intended as cross-model validation rather than an exhaustive benchmark
across foundation-model architectures.

HydraGNN GFM2026 uses a PaiNN-based message-passing architecture and represents a more recent HydraGNN foundation model. We evaluate two downstream adaptation configurations: retaining the pretrained output decoder and replacing it with
a newly initialized task-specific head. These experiments test whether reuse of the pretrained decoder provides an advantage over learning a fresh downstream mapping when adapting the newer pretrained backbone.

We additionally evaluate MACE-MP-0, a publicly available pretrained equivariant atomistic model~\cite{mace_foundations_2024}. For MACE-MP-0, we compare full fine-tuning with low-rank adaptation (LoRA)~\cite{hu2022lora}. Full fine-tuning updates the model parameters during downstream adaptation, whereas LoRA provides a parameter-efficient alternative by introducing trainable low-rank updates while retaining the majority of the pretrained parameters.

Because GFM2024, GFM2026, and MACE-MP-0 differ in architecture, pretraining data, pretrained objectives, and optimization settings, the cross-model experiments are interpreted as pipeline-level comparisons rather than controlled architecture-only comparisons. The controlled four-strategy GFM2024 experiments therefore remain the primary basis for analyzing the
effects of fine-tuning strategy, while GFM2026 and MACE-MP-0 are used to evaluate the extent to which those observations generalize across selected pretrained models.
\editstop

\subsection{Datasets}
\label{sec:data-task}
Our numerical experiments are performed across three open-source datasets that cover diverse molecular configurations, thus allowing us to probe the generalizability of pretrained chemical knowledge across molecular diversity, complexity of the predictive task, and amount of data available.

\paragraph{\textbf{QM9}: \editstart Optimized Structures of Small Organic Molecules\editstop}
The QM9 dataset contains quantum mechanical properties for approximately 134,000 \editstart optimized (minimum-energy) structures of small organic molecules with no more than 9 heavy atoms (C, N, O, and F)\editstop, providing 12 distinct molecular properties ranging from electronic properties to thermodynamic quantities. \editstart Results for all 12 properties are provided in the supplementary information. For detailed analysis in the main text, we focus on three representative properties: dipole moment ($\mu$), polarizability ($\alpha$), and heat capacity ($c_v$). These properties span different physical phenomena—electrostatics, electronic response, and thermodynamics—enabling assessment of fine-tuning effectiveness across diverse quantum mechanical property types. \editstop \editstart This dataset represents fully optimized molecular structures (minimum-energy configurations) and tests \editstop the model's ability to predict fundamental chemical properties from structure alone. The diversity of properties—including HOMO-LUMO gaps, atomization energies, and molecular polarizabilities—enables comprehensive evaluation across different structure-property relationships.
The QM9 dataset serves as our primary testbed for assessing sample efficiency of fine-tuning, as \editstart its diverse set of molecular properties allows for evaluation across multiple quantum mechanical phenomena, revealing whether fine-tuning advantages are consistent across different property types\editstop.

\paragraph{\textbf{MD17 (Uracil)}: \editstart Molecular Dynamics\editstop}
\editstart The complete MD17 dataset contains ab initio molecular dynamics trajectories for eight small molecules, including aspirin, benzene, ethanol, malonaldehyde, naphthalene, salicylic acid, toluene, and uracil. In this study, we utilize only the trajectories for the nucleobase uracil. For brevity, we refer to this subset as MD17 in the remainder of the text. \editstop The MD17 dataset contains molecular dynamics trajectories \editstart capturing finite-temperature behavior as bond lengths and bond angles oscillate near their equilibrium values\editstop. This dataset tests whether pretrained models can transfer knowledge to dynamic molecular systems that exhibit temporal correlations \editstart and structures that deviate from fully optimized geometries\editstop.

\paragraph{\textbf{Transition1x}: Reaction Transition States}
The Transition1x dataset contains 9.6 million Density Functional Theory (DFT) evaluations of forces and energies for molecular configurations sampled along reaction pathways between reactants and products using the Nudged Elastic Band (NEB) method~\cite{schreiner2022transition1x}. These configurations include reactants, products, transition states, and intermediate images along minimum energy paths, \editstart providing \editstop a dense representation of both near-equilibrium and high-energy, reactive regions of potential energy surfaces\editstart~\cite{schreiner2022transition1x}\editstop. \editstart This dataset presents a challenging benchmark containing high-energy reactive configurations that differ substantially from optimized and near-equilibrium molecular structures. \editstop

In this work, we specifically evaluate model performance on transition-state configurations extracted from the full Transition1x dataset, as they represent challenging reactive configurations relative to the equilibrium molecular
structures. \editstart For the controlled GFM2024 study, Transition1x serves as a stress test for fine-tuning by probing how the pretrained representation adapts to reactive transition-state configurations that differ from the structural motifs emphasized in the GFM2024 pretraining corpus. \editstop
\editstart The cross-model experiments further allow us to assess whether performance on these reactive configurations depends on the pretrained model and adaptation strategy. \editstop

\begin{table}[h]
\small
\caption{Benchmark datasets used for fine-tuning and evaluation. We report the number of structures/snapshots as a comparable size metric across datasets.}
\label{tab:datasets}
\centering
\begin{tabular}{l c l l l}
\hline
\textbf{Dataset} & \textbf{\# Structures} & \textbf{Domain} & \textbf{Elements} & \textbf{Fine-tune Target(s)} \\
\hline
QM9 & 133{,}885 & Optimized small molecules & C,H,N,O,F &
12 molecular properties\footnotemark[1] \\
MD17 (Uracil) & 133{,}770 & \emph{Ab initio} MD snapshots & C,H,N,O & Energy\footnotemark[2] \\
Transition1x & 9.6M (full dataset; TS subset used) & NEB reaction pathways ($\sim$10k reactions) & C,H,N,O & Energy\footnotemark[2] \\
\hline
\end{tabular}
\end{table}
\footnotetext[1]{QM9 contains \editstart 12 \editstop quantum-mechanical \editstart properties \editstop (e.g., HOMO/LUMO energies, dipole moment, polarizability, heat capacity, and atomization energy). Results for all 12 properties are reported in the supplementary information, while selected properties are analyzed in detail in the main text. QM9 is also the only dataset \editstart that \editstop includes fluorine (F), which \editstart may \editstop affect transferability from pretraining data (ANI-1x,QM7-x) that lack F-containing molecules\editstop.}
\footnotetext[2]{MD17 and Transition1x provide energies and forces; we fine-tune only \editstart on the energy objective in this study.}

\editstart
For the controlled GFM2024 experiments, target labels are standardized using the mean and standard deviation computed from each dataset’s training split, with targets normalized during fine-tuning and denormalized for evaluation. This procedure stabilizes optimization across datasets with different target ranges and avoids information leakage. The preprocessing and normalization procedures used for the cross-model validation experiments are described with their respective training configurations below.
\editstop

\subsection{Training Setup}

\subsubsection{Controlled GFM2024 Architecture}
To rigorously compare fine-tuning strategies against scratch training, we establish a controlled experimental framework with consistent architectural choices and standardized training protocols. This design isolates the impact of initialization strategies—pretrained versus random weights—enabling direct assessment of when and how FM checkpoints provide transferable chemical knowledge across diverse molecular prediction tasks.

All controlled GFM2024 experiments have been performed using one of the fifteen GFMs trained with HydraGNN (HydraGNN gfm\_0.229), which relies on the equivariant graph neural network (EGNN) to perform message passing operations. This architecture employs:

\begin{itemize}
\item 4 equivariant convolutional layers with 576 channels per layer
\item Multilayer perceptron (MLP) output decoding head for graph level predictions consisting of:
  \begin{itemize}
  \item 2 fully connected layers, each with 50 neurons 
  \item subsequent 3 fully connected layers, each with 888 neurons
  \end{itemize}
\item Node features: three-dimensional positions and atomic numbers
\item Edge features: interatomic distances
\end{itemize}

This controlled architectural design isolates the contributions of different fine-tuning strategies by maintaining consistency across all GFM2024 experiments, ensuring that any performance differences can be attributed to the fine-tuning approach rather than architectural variations.

\subsubsection{GFM2024  Hyperparameters for Batched Stochastic Optimization}
For the controlled GFM2024 experiments, fine-tuning was performed in FP32 using AdamW with a learning rate of 0.001, without weight decay, and with a ReduceLROnPlateau learning-rate scheduler that reduces the learning rate by a factor of 0.5 if the validation loss does not decrease across 5 consecutive epochs. Training proceeded for 100 epochs without early stopping. The batch size was set to 64 for QM9 and Transition1x and to 32 for MD17. Results are reported over five random seeds as mean $\pm$ standard deviation.

\subsubsection{Cross-Model Training Configurations}
The targeted cross-model validation uses identical sample-level data splits across GFM2024, GFM2026, and MACE-MP-0, while retaining the model-specific architectures and optimization procedures of each pretrained model. These experiments are therefore interpreted as pipeline-level comparisons rather
than controlled architecture-only comparisons. Unlike the GFM2024 results, which are averaged over five random seeds, the GFM2026 and MACE-MP-0 results are obtained from single training runs.

GFM2026 uses the PaiNN-based pretrained checkpoint and selects branch 9, which corresponds to OMol25-neutral in the multidataset model's dataset-to-branch mapping. The model is fine-tuned in FP64 for 100 epochs using AdamW with a learning rate of $1\times10^{-5}$, batch size 32, and a ReduceLROnPlateau scheduler (factor 0.5, patience 5 epochs) matching the GFM2024 schedule. Freshhead uses the pretrained backbone with a newly initialized downstream decoder, whereas Keepdecoder retains the pretrained branch-9 decoder associated with OMol25-neutral. Freshhead is evaluated across the selected GFM2026 tasks, while Keepdecoder is additionally evaluated for QM9 dipole moment, QM9 atomization energy, and MD17. GFM2026 uses the same mean-standard-deviation target normalization procedure as GFM2024.

MACE-MP-0 uses the medium pretrained checkpoint and is fine-tuned in FP64 for 100 epochs using Adam with a learning rate of $1\times10^{-4}$ and batch size 64. We compare full fine-tuning with LoRA~\cite{hu2022lora}, using rank $r=4$ and $\alpha=1.0$ (729{,}094 trainable parameters). Rather than mean-standard-deviation normalization, MACE-MP-0 fits atomic reference energies via least-squares regression; this procedure is applied uniformly across all evaluated target properties, including non-energetic ones (e.g., $\mu$), where it functions as a generic per-element scalar correction rather than a physical reference energy.

\section{Results}
\label{sec:results}

\subsection{Predictive Performance of GFM2024 Fine-Tuning Strategies}\label{sec:results1}

In this experiment, we evaluate the predictive performance of GFM2024 across multiple molecular property prediction tasks spanning different chemical domains. For all datasets, models are trained on the entirety of the available training set and then evaluated on the held-out test set. \editstart We compare three fine-tuning strategies: (i) full fine-tuning of all GFM layers (FT-Full), (ii) partial fine-tuning with the pretrained  GFM2024 backbone frozen and pretrained task heads reused (Freeze MPNN – Reuse Head), and (iii) partial fine-tuning with frozen backbone and newly initialized task heads (Freeze MPNN – New Head). As a baseline for comparison, we also train models from scratch with randomly initialized weights (Scratch-GNN), which does not use any pretrained initialization. \editstop To ensure robustness in initialization and data shuffling, all experiments are repeated across five random seeds. For the regression tasks, we report mean absolute error (MAE) \editstart as our primary evaluation metric  computed on the test set for each seed\editstart. MAE is also used as the loss function during training\editstop. \editstart Root mean squared error (RMSE) and $R^2$ values are provided in the supplementary information for completeness. \editstop We report mean and standard deviation across seeds to assess performance variability. Our experimental evaluation encompasses diverse molecular datasets including QM9 for small organic molecules, MD17 for molecular dynamics trajectories, and Transition1x for transition state properties. This diverse collection allows us to assess how GFM2024 performance varies across different molecular property types, dataset sizes, and chemical domains.

\subsubsection{Fine-Tuning on QM9 Dataset}

\begin{figure}[H]
  \centering
  \includegraphics[width=1.1\linewidth]{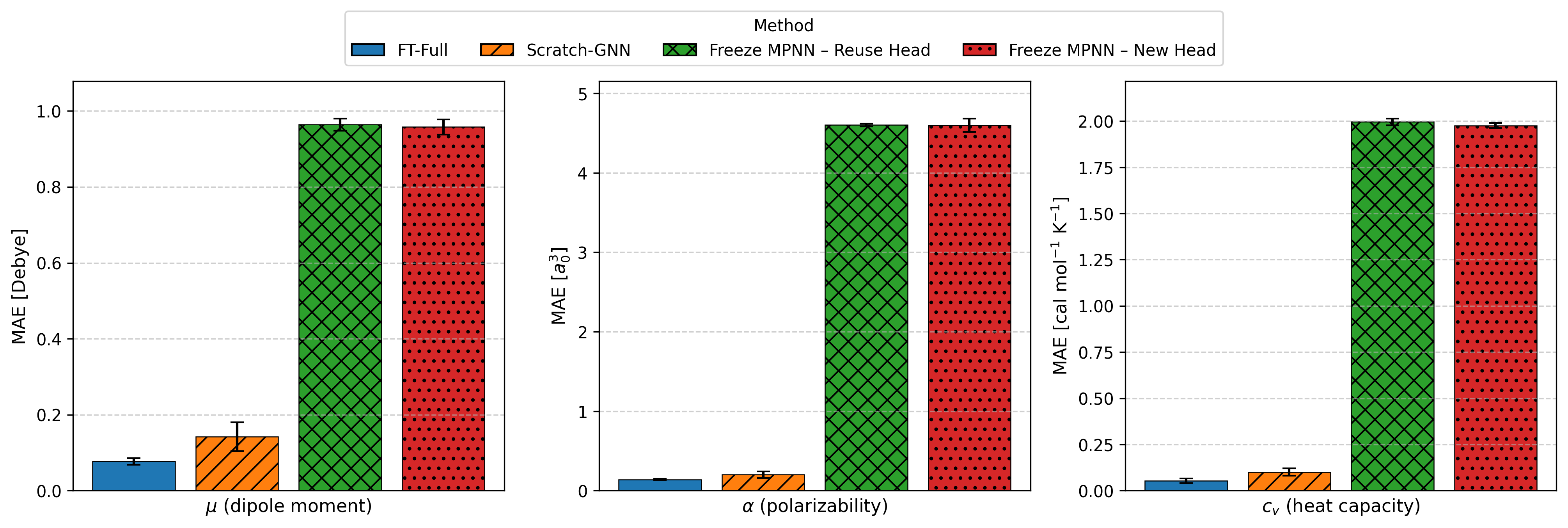}
  \caption{Mean absolute error (MAE) on the QM9 test set (100\% training data; mean $\pm$ sd over 5 seeds) for dipole moment ($\mu$), polarizability ($\alpha$), and heat capacity ($c_v$) across GFM2024 fine-tuning strategies.}
  \label{fig:qm9_mae_properties}
\end{figure}

We first investigate the performance of different fine-tuning strategies on the QM9 dataset, focusing on selected quantum mechanical properties. Figure~\ref{fig:qm9_mae_properties} reports the mean absolute error (MAE) for dipole moment ($\mu$), polarizability ($\alpha$), and heat capacity ($c_v$) when models are evaluated using full fine-tuning (FT-Full), training from scratch (Scratch-GNN), and fine-tuning variants that freeze the GFM2024 backbone.

Overall, FT-Full consistently outperforms Scratch-GNN across the selected QM9 properties, although the magnitude of improvement varies by property. For dipole moment $\mu$ (reported in Debye), FT-Full achieves an MAE of $0.077 \pm 0.009$, compared to $0.142 \pm 0.038$ for Scratch-GNN. For polarizability $\alpha$ (reported in $a_0^3$), FT-Full reaches an MAE of $0.141 \pm 0.008$, versus $0.201 \pm 0.043$ for Scratch-GNN. For heat capacity $c_v$ (reported in cal\,mol$^{-1}$\,K$^{-1}$), FT-Full attains an MAE of $0.0527 \pm 0.0126$, compared to $0.1005 \pm 0.0205$ for Scratch-GNN. While FT-Full improves performance across all three properties, the relative gains are property-dependent, indicating that pretrained representations transfer more effectively for some molecular targets than others.

Fine-tuning approaches that freeze the shared graph layers of the GFM2024 architecture consistently underperform relative to FT-Full on QM9, as shown in Fig.~\ref{fig:qm9_mae_properties}. For example, frozen-backbone methods achieve MAE values of approximately $0.96$ for dipole moment and $\sim 4.6$ for polarizability, substantially worse than the corresponding FT-Full results. The comparable performance of the frozen\editstart-\editstop reuse\editstart-\editstop head and frozen\editstart-\editstop new\editstart-\editstop head variants suggests that the primary limitation arises from the inability to adapt the backbone representations, rather than from the choice of task head initialization. At the same time, freezing large portions of the model can reduce training cost and mitigate overfitting, highlighting an inherent tradeoff between computational efficiency and predictive accuracy.

A possible explanation for the limited effectiveness of frozen-backbone strategies on QM9 lies in the composition \editstart and imbalance \editstop of the GFM2024 pretraining data. Although datasets such as ANI-1x and QM7-x contain many near-equilibrium small organic molecules and are well-suited for transfer learning to QM9-style tasks, they constitute only a small fraction (approximately 9M out of 154M structures) of the data used to pretrain the HydraGNN GFM2024. The majority of the pretraining corpus is dominated by large-scale datasets such as OC2020, which focus on inorganic materials and catalytic surfaces. As a result, the pretrained backbone may not provide an optimal initialization for small-molecule quantum property prediction, limiting the effectiveness of approaches that freeze the backbone entirely. In this setting, full fine-tuning (FT-Full) allows the model to better realign its representations with equilibrium molecular properties, leading to consistently improved performance on QM9.

\subsubsection{Fine-Tuning on MD17 (Uracil) Dataset}
\begin{figure}[H]
  \centering
  \includegraphics[width=0.3\linewidth]{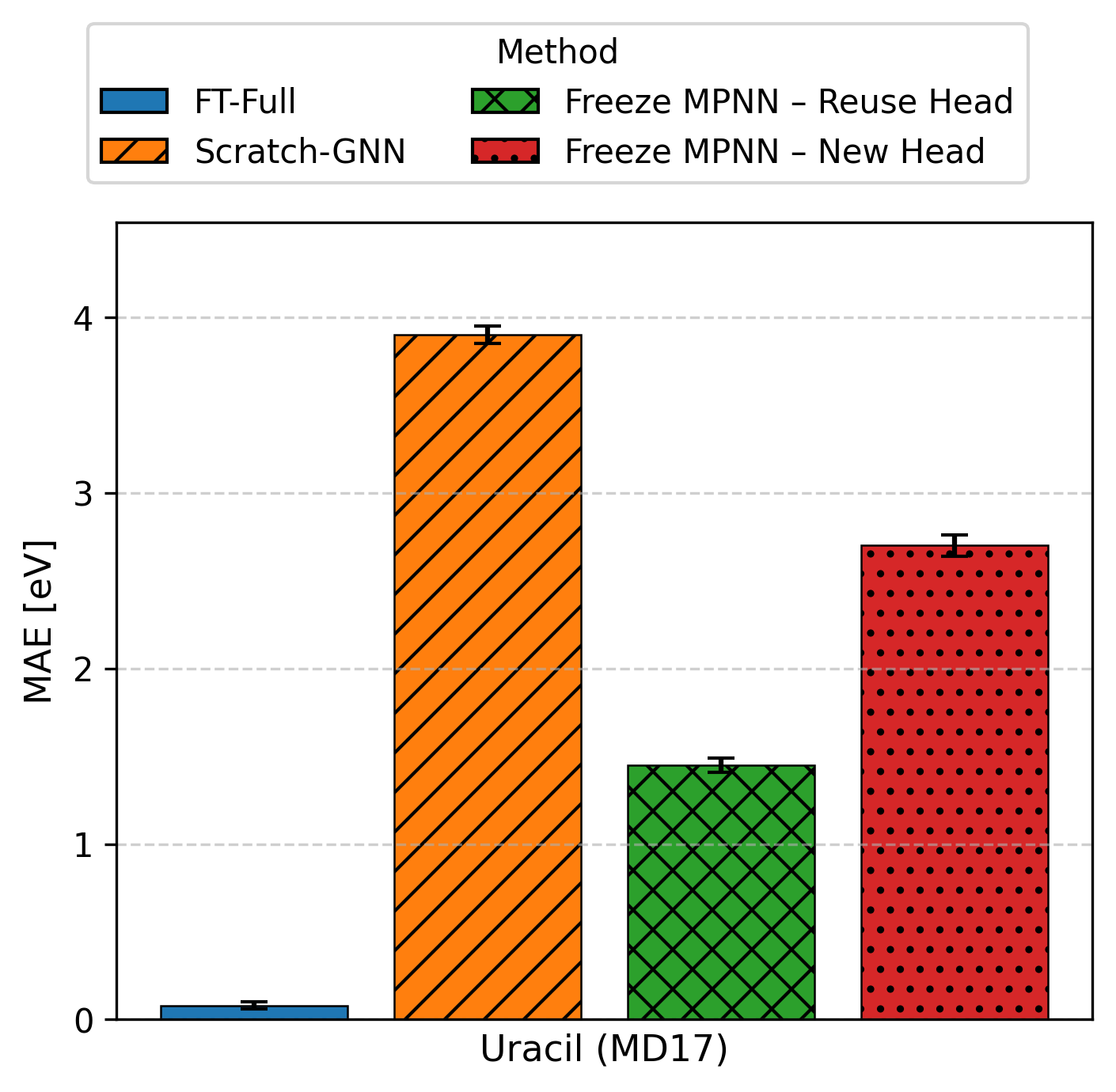}
  \caption{MD17 (Uracil) energy prediction (test set): mean absolute error (MAE) in eV across GFM2024 fine-tuning strategies (100\% training; mean $\pm$ sd over 5 seeds).}
  \label{fig:md17_results}
\end{figure}

\editstart We next examine fine-tuning performance on the MD17 (Uracil) dataset. Figure~\ref{fig:md17_results} reports the MAE for energy prediction across the different GFM2024 fine-tuning approaches. Unlike QM9—which evaluated properties beyond energies and forces—both MD17 and Transition1x focus on energy prediction, matching the targets used during GFM pretraining.\editstop

MD17 presents a different pattern from QM9. Within GFM2024, FT-Full achieves the best performance (MAE 0.079 ± 0.017), while Freeze MPNN – Reuse Head substantially outperforms Scratch-GNN (MAE 1.422 ± 0.029 versus 3.852 ± 0.000). Under the controlled training setup shared across all baselines, from-scratch EGNN models on MD17 consistently converge to a near-constant energy predictor, resulting in performance close to the mean baseline. This behavior is not attributable to implementation issues: gradients are non-zero, parameters update correctly, and the model can overfit a single batch, yet optimization reliably collapses to a degenerate solution across random seeds and alternative EGNN architectures. 

Although full fine-tuning remains optimal within GFM2024, the relative success of frozen approaches on MD17 (compared to their poor performance on QM9) indicates stronger alignment between the GFM2024 pretraining data and the molecular dynamics configurations in the uracil trajectories. In fact, both MD17 and the GFM2024 pretraining data use energy as the prediction target, allowing direct transfer of the pretrained energy head. This alignment provides a significant advantage to fine-tuning strategies over training from scratch, particularly for the frozen-backbone approach that can leverage pretrained geometric representations. Moreover, the consistent failure of Scratch-GNN to learn meaningful predictions provides evidence that fine-tuning is more robust than training large models from scratch under this controlled GFM2024 setup, as pretrained initialization appears less likely to collapse to trivial solutions such as predicting the average energy.

This domain-specific pattern highlights that, within GFM2024, the effectiveness of different fine-tuning strategies depends on the alignment between pretraining data characteristics and downstream task requirements.

\subsubsection{Fine-Tuning on Transition1x Dataset}
\begin{figure}[H]
  \centering
  \includegraphics[width=0.3\linewidth]{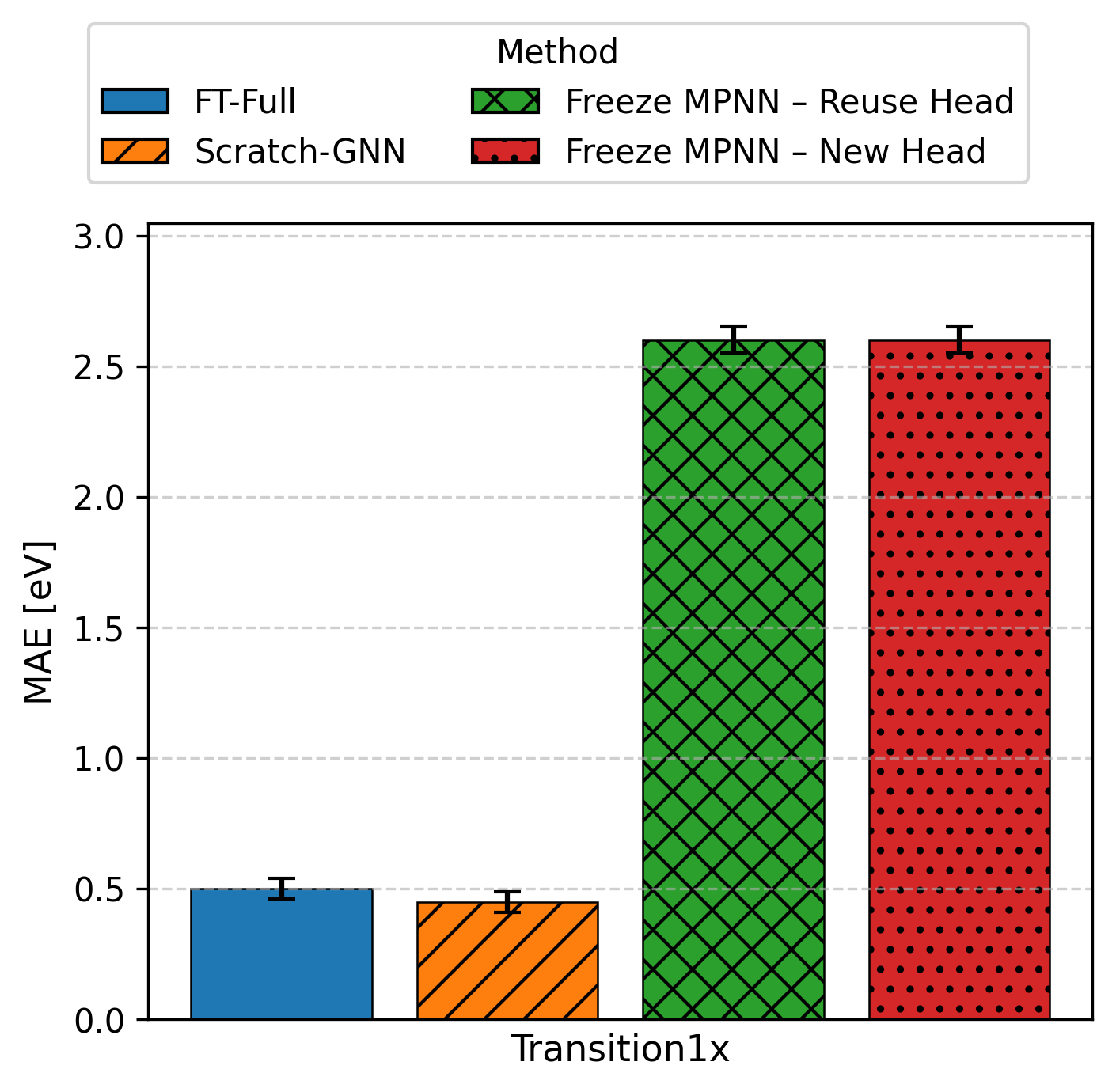}
  \caption{Transition1x energy prediction (test set): mean absolute error (MAE) in eV across GFM2024 fine-tuning strategies (100\% training; mean $\pm$ sd over 5 seeds).}
  \label{fig:transition1x_results}
\end{figure}

\editstart We finally evaluate GFM2024 fine-tuning on the Transition1x dataset. Figure~\ref{fig:transition1x_results} reports MAE for energy prediction on transition-state configurations.\editstop

Numerical results show similar performance between Scratch-GNN (MAE 0.414 $\pm$ 0.013) and FT-Full (MAE 0.402 $\pm$ 0.032), while frozen approaches perform substantially worse (MAE $\sim$2.0--2.2). \editstart These results suggest limited transfer from the pretrained GFM2024 to transition-state geometries. Although the GFM2024 pretraining corpus contains many non-equilibrium configurations, it is likely dominated by structural motifs and chemical environments that differ from the reactive, saddle-point regimes emphasized in Transition1x. In this setting, FT-Full provides only a modest improvement over Scratch-GNN, while frozen-backbone strategies fail because the backbone representations cannot be adapted to the transition-state distribution. Overall, these GFM2024 results highlight that effective transfer learning depends not only on dataset scale but also on adequate coverage of the target configuration space during pretraining.\editstop

\subsection{Targeted Cross-Model Validation}
\label{sec:crossmodel}

\editstart
To assess whether the trends observed in the controlled GFM2024 experiments extend to other pretrained atomistic models, we compare GFM2024 with HydraGNN GFM2026 and MACE-MP-0 using identical sample-level data splits. GFM2026 and MACE-MP-0 retain their model-specific training pipelines and are evaluated using single training runs; therefore, these results are interpreted as targeted pipeline-level comparisons rather than controlled architecture-only comparisons.

\begin{table}[h]
\centering
\small
\caption{Cross-model test MAE using 100\% of the downstream training data. GFM2024 values are means over five seeds, whereas GFM2026 and MACE-MP-0 values are from single runs. For GFM2026, paired values denote Keepdecoder/Freshhead; for MACE-MP-0, paired values denote FT-Full/LoRA. Bold indicates the lowest MAE for each target. GFM2026 is not evaluated on Transition1x because Transition1x was included in its pretraining data and therefore does not constitute an independent downstream transfer task for this model.}
\label{tab:cross_model}
\resizebox{\textwidth}{!}{
\begin{tabular}{lccc}
\hline
\textbf{Target} &
\textbf{GFM2024 FT-Full} &
\textbf{GFM2026 Branch-9} &
\textbf{MACE-MP-0} \\
& & \textbf{Keepdecoder / Freshhead} & \textbf{FT-Full / LoRA} \\
\hline
QM9 $\mu$ (Debye) & \textbf{0.077} & 0.218 / 0.192 & 0.113 / 0.182 \\
QM9 $\alpha$ ($a_0^3$) & \textbf{0.141} & 0.356 (Freshhead) & 0.149 / 0.228 \\
QM9 $c_v$ (cal/mol/K) & \textbf{0.0527} & 0.106 (Freshhead) & 0.058 / 0.078 \\
QM9 atomization energy (eV/atom) & \textbf{0.00126} & 0.00435 / 0.00555 & 0.00910 (FT-Full) \\
\hline
MD17 (eV) & 0.0790 & 0.0133 / 0.0202 & 0.0165 / \textbf{0.0109} \\
Transition1x (eV) & 0.402 & -- & \textbf{0.156} / 0.389 \\
\hline
\end{tabular}}
\end{table}

The cross-model comparison shows that model ranking is strongly task-dependent. GFM2024 FT-Full achieves the lowest MAE across the selected QM9 properties, including atomization energy. In contrast, GFM2026 and MACE-MP-0 achieve substantially lower MAE than GFM2024 on MD17, with the lowest MAE obtained by MACE-MP-0 with LoRA. On Transition1x, MACE-MP-0 with full fine-tuning achieves the best performance. These results show that neither a single pretrained model nor a single adaptation strategy is uniformly optimal across the evaluated downstream tasks.

Within GFM2026, we additionally examine whether reusing the pretrained branch-9 decoder benefits downstream adaptation. On QM9 dipole moment, Freshhead achieves an MAE of 0.192 compared with 0.218 for Keepdecoder, whereas the ordering reverses for MD17 and QM9 atomization energy, where Keepdecoder achieves lower MAE. Thus, the benefit of retaining the pretrained decoder is itself task-dependent.

As an additional control, increasing the GFM2026 fine-tuning learning rate from $1\times10^{-5}$ to the GFM2024 value of $1\times10^{-3}$ worsened atomization-energy performance for both configurations and caused the Keepdecoder configuration to collapse to a near-constant predictor, indicating that matching the GFM2024 learning rate does not close the observed performance gap.

For reference, the observed wall-clock training times for the 100\% QM9 dipole-moment experiment were 1~h~56~min for GFM2024, 10~h~43~min for GFM2026, and approximately 14.5~h for MACE-MP-0. Hardware configuration was not strictly controlled across these runs, and the three models differ in precision (FP32 vs.\ FP64) and optimization procedure; these timings are reported as practical computational context rather than as a controlled efficiency comparison.
\editstop

\subsection{Sample Efficiency of Fine-Tuning Strategies} \label{sec:results2}

In this set of numerical experiments, we study how fine-tuning affects performance under scenarios with limited training data, where pretrained models may provide particularly strong advantages. For the controlled GFM2024 study, all four model variants are trained and evaluated across significantly reduced training subsets (1\%, 5\%, 10\%, 25\%, 50\%), with performance curves (test MAE versus training set size) generated for comparative analysis. This systematic evaluation across data fractions enables us to identify when and where pretrained chemical knowledge provides the strongest benefits for molecular property prediction. 

\subsubsection{Sample Efficiency for Fine-Tuning on QM9 Dataset}

\begin{figure}[t]
  \centering

  \begin{subfigure}[t]{0.5\linewidth}
    \centering
    \includegraphics[width=\linewidth]{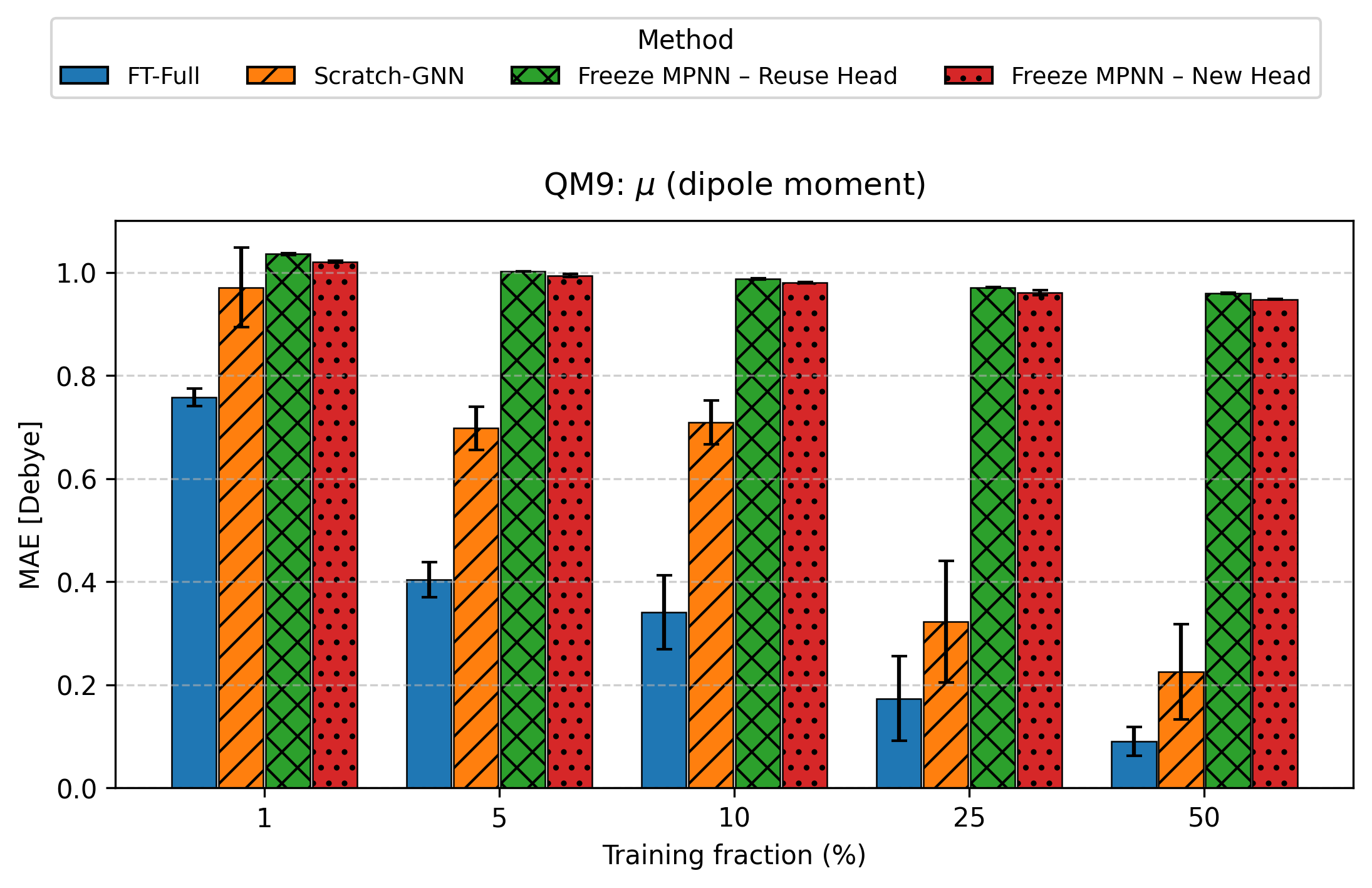}
    \caption{$\mu$ (dipole moment, Debye)}
    \label{fig:qm9_se_mu}
  \end{subfigure}\hfill
  \begin{subfigure}[t]{0.5\linewidth}
    \centering
    \includegraphics[width=\linewidth]{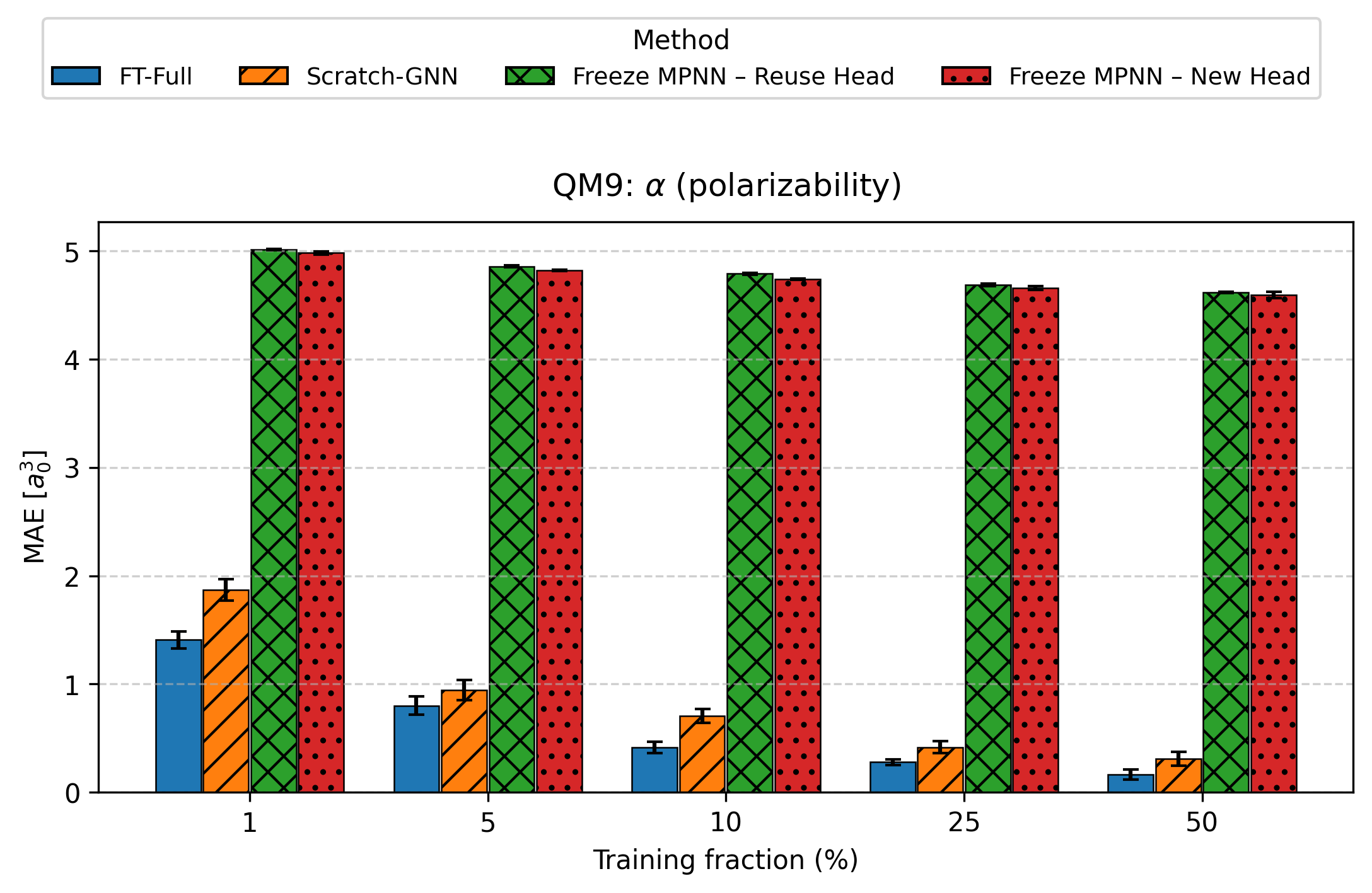}
    \caption{$\alpha$ (polarizability, $a_0^3$)}
    \label{fig:qm9_se_alpha}
  \end{subfigure}

  \vspace{0.4em}

  \begin{subfigure}[t]{0.5\linewidth}
    \centering
    \includegraphics[width=\linewidth]{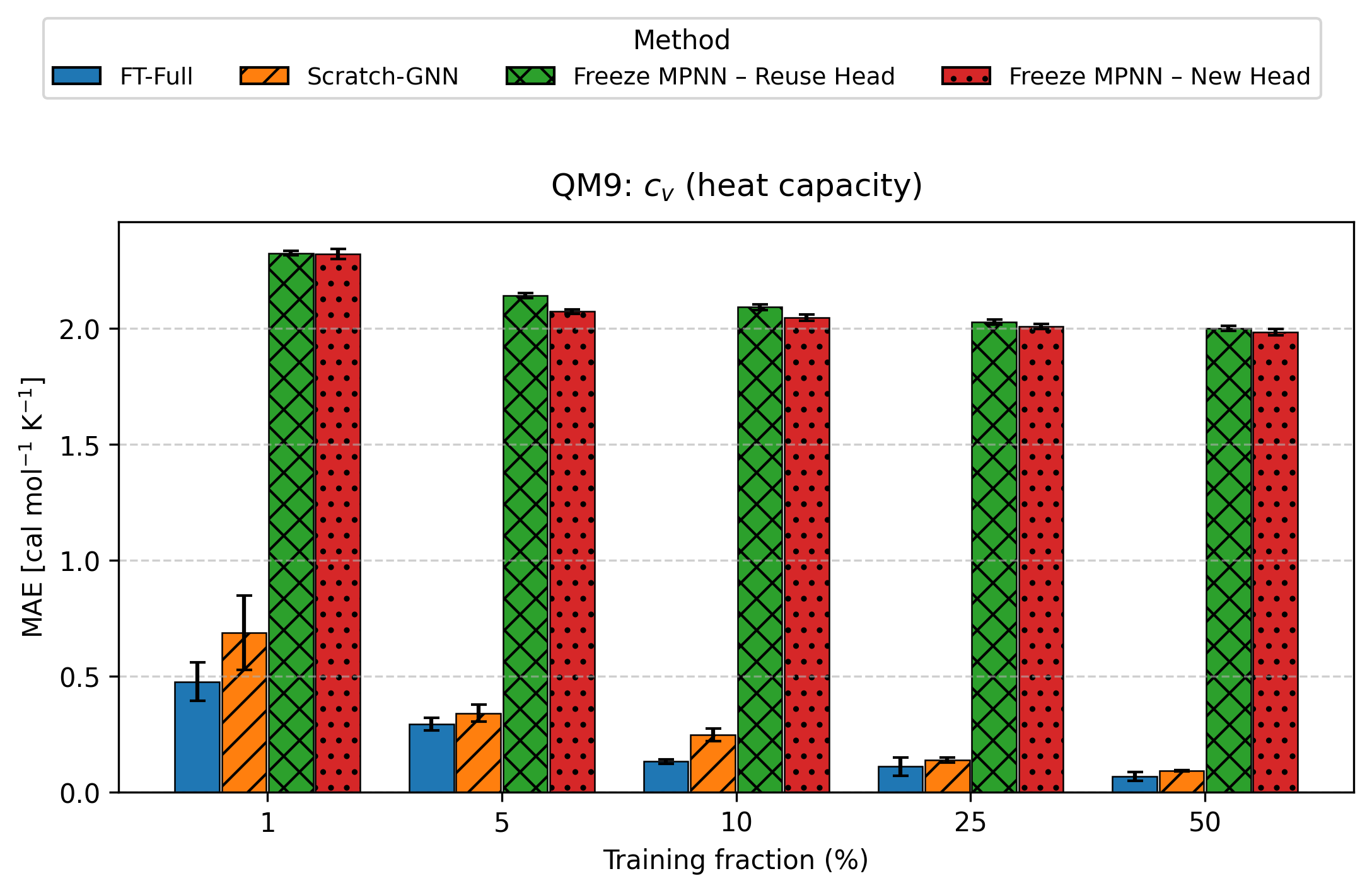}
    \caption{$c_v$ (heat capacity, cal mol$^{-1}$ K$^{-1}$)}
    \label{fig:qm9_se_cv}
  \end{subfigure}

  \caption{QM9 sample efficiency across training fractions (1\%, 5\%, 10\%, 25\%, 50\%) for three representative properties. Error bars show mean $\pm$ standard deviation over 5 random seeds.}
  \label{fig:qm9_sample_efficiency_mae}
\end{figure}

The QM9 results reveal compelling evidence for fine-tuning within GFM2024: when training data is scarce, full fine-tuning provides substantial advantages over training from scratch, with improvements that exceed those observed with full datasets. \editstart Figure~\ref{fig:qm9_sample_efficiency_mae} presents sample efficiency results for three representative QM9 properties: dipole moment ($\mu$, in Debye), polarizability ($\alpha$, in $a_0^3$), and heat capacity ($c_v$, in cal mol$^{-1}$ K$^{-1}$). Additional results for all 12 QM9 properties are provided in the supplementary information. \editstop The pattern that emerges is consistent: full fine-tuning delivers meaningful improvements over scratch training at every data fraction, with the largest advantages appearing in the most data-constrained scenarios.

At extremely low data fractions, the advantages of fine-tuning become substantial. \editstart As shown in Figure~\ref{fig:qm9_se_mu}, dipole moment ($\mu$) \editstop shows the power of pretrained chemical knowledge: with only 1\% training data, full fine-tuning achieves MAE 0.758 compared to scratch training's 0.971—a 22\% error reduction. At 5\% data, fine-tuning reaches MAE 0.404 versus scratch's 0.698, representing a 42\% improvement. \editstart Figure~\ref{fig:qm9_se_alpha} shows polarizability ($\alpha$) with \editstop consistent patterns with 25\% improvement at 1\% data and 15\% improvement at 5\% data. \editstart Figure~\ref{fig:qm9_se_cv} shows heat capacity ($c_v$) \editstop reveals notable low-data benefits with 31\% improvement at 1\% data, demonstrating how pretrained chemical knowledge enables effective learning even with minimal training data.

The sample efficiency benefits persist as training data increases, though relative improvements become smaller. At 25\% training data, fine-tuning continues to outperform scratch training across all three properties. At 50\% data fractions, fine-tuning maintains consistent advantages though gaps narrow as both approaches benefit from increased data availability. This pattern indicates that, within GFM2024, pretrained initialization provides its largest relative benefits in the more data-constrained regimes.

Moreover, the sample efficiency analysis reinforces the poor performance of frozen-backbone approaches observed in the full-data GFM2024 experiments. \editstart As evident across all three panels in Figure~\ref{fig:qm9_sample_efficiency_mae}, \editstop both frozen strategies consistently underperform across all data fractions and properties. For dipole moment, frozen approaches maintain MAE values around 0.96-1.04, showing limited learning regardless of data availability. Polarizability shows even more pronounced underperformance, with frozen approaches achieving MAE values around 4.6-5.0—substantially worse than both fine-tuning approaches. Heat capacity shows similar patterns with frozen approaches achieving MAE values in the 2.0-2.3 range that remain essentially constant across data fractions. These results indicate that, for the evaluated GFM2024 QM9 tasks, the frozen approaches show limited ability to exploit additional downstream training data.

\subsubsection{Sample Efficiency for Fine-Tuning on MD17 (Uracil) Dataset}

\begin{figure}[H]
  \centering
  \includegraphics[width=0.5\linewidth]{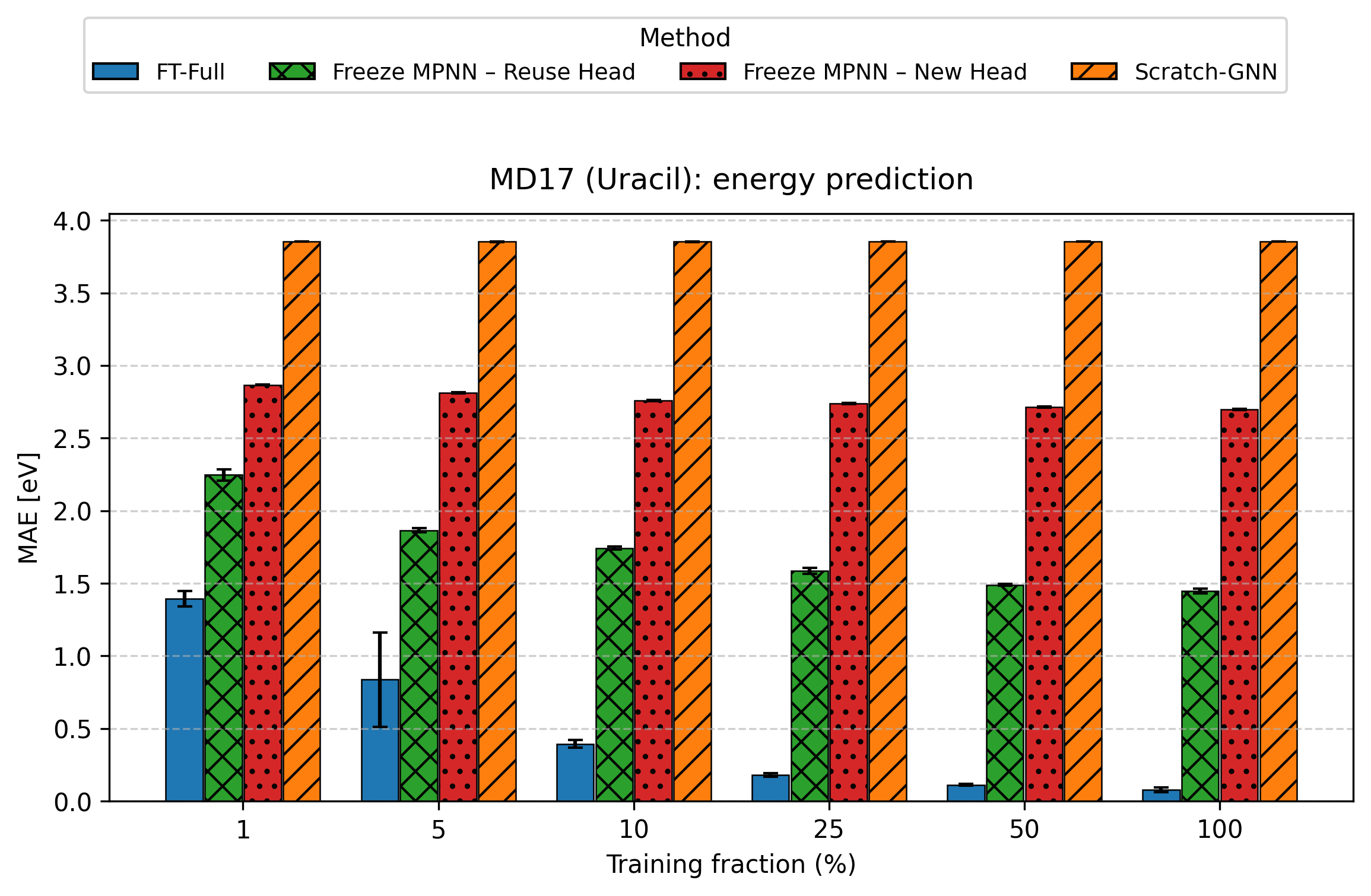}
  \caption{MD17 (Uracil) sample efficiency across training fractions (1\%, 5\%, 10\%, 25\%, 50\%, 100\%) for energy prediction (eV). Error bars show mean $\pm$ standard deviation over 5 random seeds.}
  \label{fig:md17_sample_efficiency_mae}
\end{figure}

Figure~\ref{fig:md17_sample_efficiency_mae} presents sample efficiency results for MD17 (Uracil) energy prediction across training fractions. Within GFM2024, the results show even larger sample-efficiency gains than QM9, consistent with the stronger alignment between the energy-prediction objective and the GFM2024 pretraining tasks.

As shown in Figure~\ref{fig:md17_sample_efficiency_mae}, scratch training collapsed to mean prediction across all data fractions (MAE 3.852), while fine-tuning approaches successfully learned meaningful predictions. At 1\% training data, full fine-tuning achieves MAE 1.408, and at 5\% data reaches MAE 0.638, demonstrating substantial error reductions of 60-80\% compared to the mean baseline.
Notably, even the Freeze MPNN – Reuse Head approach successfully leverages pretrained representations at low data fractions (MAE 2.240 at 1\% data), demonstrating a key advantage of frozen-backbone strategies. When fine-tuning data are limited, freezing the backbone while reusing the pretrained head reduces the number of trainable parameters, which can mitigate overfitting while still leveraging pretrained knowledge. This benefit is particularly pronounced in the GFM2024 MD17 experiments, where the pretrained and downstream tasks are more closely aligned. Nevertheless, full fine-tuning achieves superior performance across all GFM2024 data fractions.

\subsubsection{Sample Efficiency for Fine-Tuning on Transition1x Dataset}

\begin{figure}[H]
  \centering
  \includegraphics[width=0.5\linewidth]{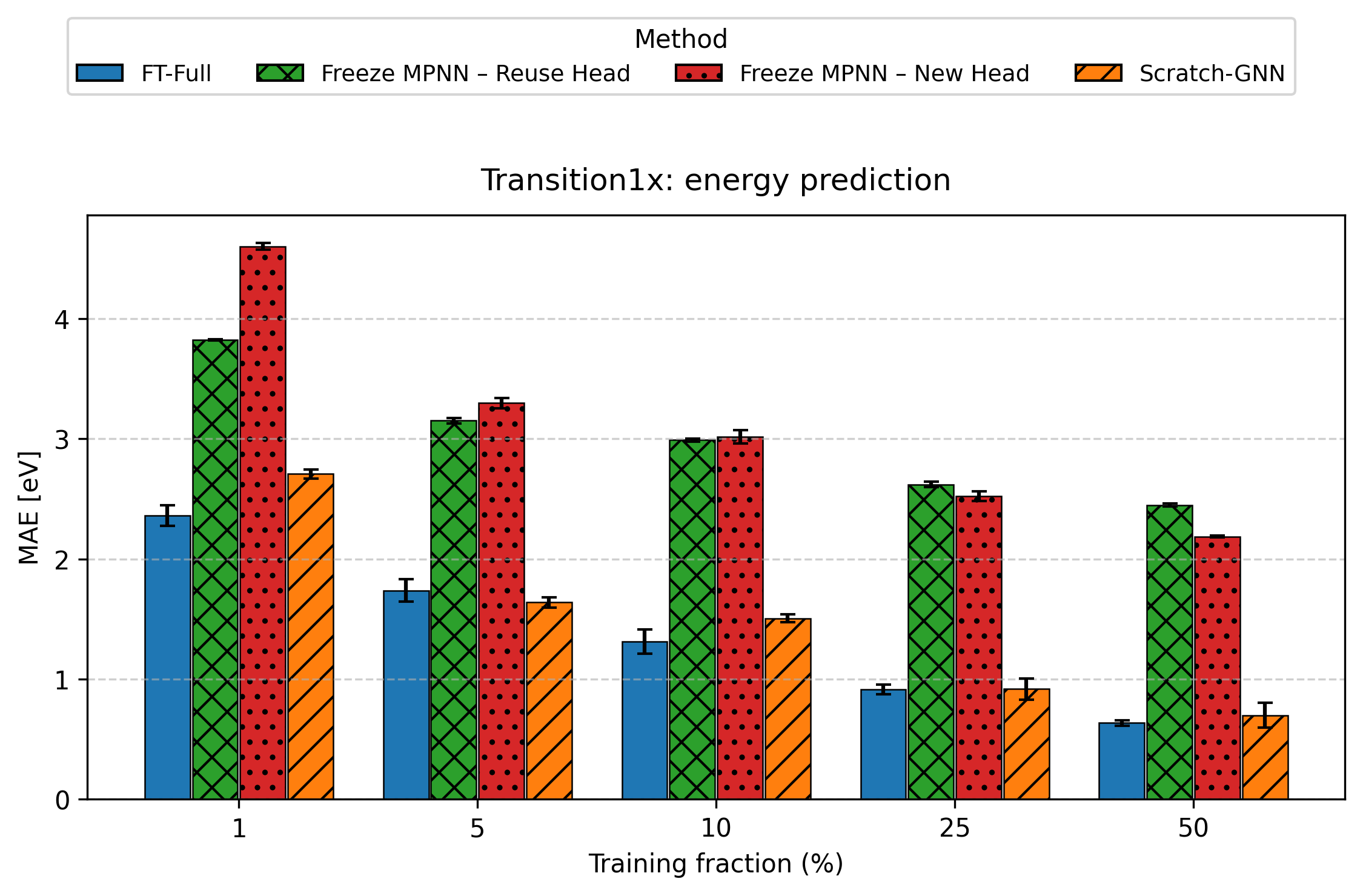}
  \caption{Transition1x sample efficiency across training fractions (1\%, 5\%, 10\%, 25\%, 50\%) for energy prediction (eV). Error bars show mean $\pm$ standard deviation over 5 random seeds.}
  \label{fig:t1x_sample_efficiency_mae}
\end{figure}

Figure~\ref{fig:t1x_sample_efficiency_mae} presents sample efficiency results for Transition1x energy prediction across training fractions. The results on Transition1x show more nuanced sample efficiency patterns compared to QM9 and MD17.

As shown in Figure~\ref{fig:t1x_sample_efficiency_mae}, at 1\% training data, full fine-tuning achieves MAE 2.334 versus scratch's 2.704—a modest 14\% improvement. Notably, at 5\% data, scratch training slightly outperforms fine-tuning (MAE 1.618 vs 1.829), representing the only instance within the controlled GFM2024 sample-efficiency experiments where scratch training achieves lower mean error than fine-tuning. However, as shown in the figure, the error bars substantially overlap, indicating that the observed difference is small relative to the variability across seeds. At higher data fractions, fine-tuning recovers its advantage: at 10\% data FT-Full achieves MAE 1.320 versus scratch's 1.476, at 25\% data MAE 0.909 versus scratch's 0.941, and at 50\% data, fine-tuning shows clear superiority with MAE 0.624 versus scratch's 0.863—a 28\% error reduction.

Frozen approaches perform poorly across all data fractions (MAE 2.0-4.6), indicating that for transition states, both backbone adaptation and sufficient training data are necessary for good performance. These results suggest that when downstream configurations differ substantially from those emphasized during GFM2024 pretraining, the benefits of fine-tuning become more apparent as additional downstream training data become available.
\subsubsection{Sample Efficiency of MACE-MP-0 Adaptation}

To evaluate parameter-efficient adaptation across data regimes, we additionally compare full fine-tuning and LoRA for MACE-MP-0 using 100\%, 50\%, and 10\% of the downstream training data.

\begin{figure}[H]
  \centering
  \includegraphics[width=\linewidth]{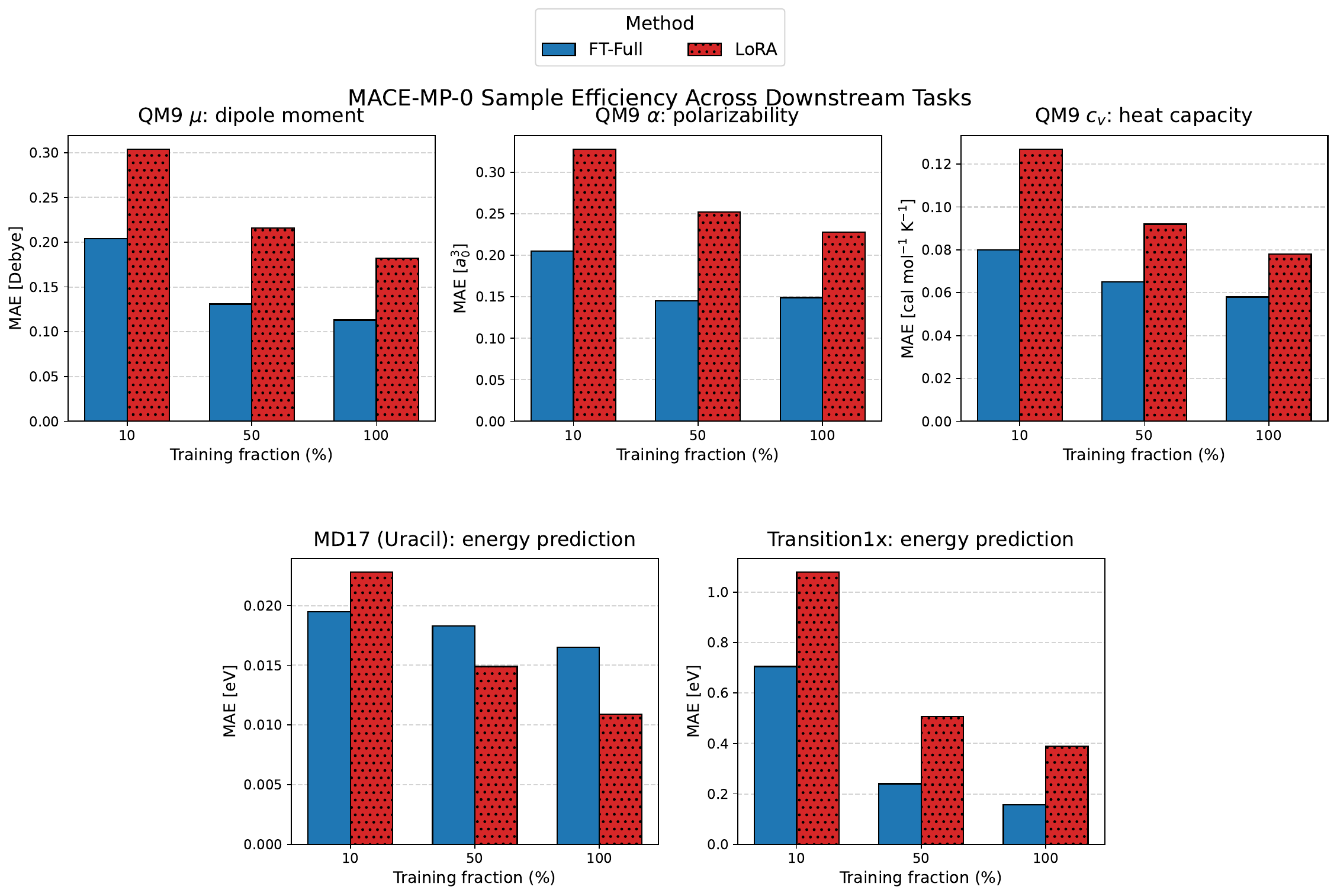}
  \caption{Sample efficiency of MACE-MP-0 full fine-tuning and LoRA using
  10\%, 50\%, and 100\% of the downstream training data for selected QM9
  properties, MD17, and Transition1x. Lower MAE indicates better performance.}
  \label{fig:mace_sample_efficiency}
\end{figure}

As shown in Figure~\ref{fig:mace_sample_efficiency}, full fine-tuning outperforms LoRA across the selected QM9 properties at all three evaluated data fractions. The same pattern is observed for Transition1x. MD17 exhibits a different trend: LoRA outperforms full fine-tuning at 100\% data
(0.0109 vs.\ 0.0165~eV) and 50\% data (0.0149 vs.\ 0.0183~eV), whereas full fine-tuning performs better at 10\% data (0.0195 vs.\ 0.0228~eV). These results further demonstrate that the effectiveness of parameter-efficient adaptation depends on both the downstream task and the available training data.

\subsection{Stability of GFM2024 Fine-Tuning Performance Across Random Seeds} \label{sec:results4}

We quantify run-to-run stability using variance ratios (VR), defined as
$$
\mathrm{Var}(\text{FT-Full})/\mathrm{Var}(\text{Scratch-GNN})
= (\mathrm{sd}_{\text{FT}})^2 / (\mathrm{sd}_{\text{Scratch}})^2
$$
\editstart where values below 1 indicate that FT-Full is more stable (lower variance) than Scratch-GNN.\editstop

On \textbf{QM9}, FT-Full is consistently more stable at both low and moderate data\editstart fractions\editstop:
\editstart for dipole moment ($\mu$), FT-Full has only 5\% of Scratch-GNN's variance at 1\% data (VR = 0.05) and 9\% at 50\% data (VR = 0.09). Similarly, polarizability ($\alpha$) shows VR = 0.57 at 1\% and 0.54 at 50\%, while heat capacity ($c_v$) achieves VR = 0.27 at 1\% data. \editstop

For \textbf{Transition1x}, FT-Full shows higher variance at 1\% \editstart data \editstop
(VR = 5.84\editstart, indicating nearly six times more variance than Scratch-GNN\editstop)
but becomes far more stable by 50\% \editstart data \editstop
(VR = 0.048\editstart, corresponding to roughly 5\% of Scratch-GNN's variance\editstop),
mirroring the performance crossover.

On \textbf{MD17}, Scratch-GNN exhibits near-zero run-to-run variance across most data fractions, causing the variance ratio to be numerically unstable and therefore not informative for stability comparison.

\subsection{Convergence Speed of GFM2024 Fine-Tuning Strategies} \label{sec:results3}
These numerical experiments assess the rate of convergence between GFM2024 fine-tuning and scratch training across all datasets. During each run, we monitor the validation mean absolute error (MAE) at each epoch and document the number of epochs required to achieve a validation MAE that is within 2\% of the best observed value. \editstart MAE is used as the loss function during training. \editstop This metric reflects both optimization stability and early-stage sample efficiency.

To provide visual intuition for these convergence dynamics, Figure~\ref{fig:convergence_curves} presents learning curves across all datasets, plotting validation MAE against equivalent 1\%-epochs. The x-axis is normalized by data fraction to reflect total samples seen during training, enabling fair comparison of sample efficiency across different training configurations. The convergence analysis reveals distinct patterns across different molecular prediction tasks, providing insight into how pretrained initialization affects optimization dynamics for various chemical systems. These patterns show that convergence speed varies significantly depending on both the fine-tuning strategy employed and the specific molecular domain being studied. For transition state property prediction (Figure~\ref{fig:convergence_curves}, bottom row), full fine-tuning shows variable convergence speeds that generally increase with data availability, suggesting that learning complex molecular configurations introduces additional challenges in the fine-tuning of GFM2024. Interestingly, partial fine-tuning approaches often achieve faster convergence than full fine-tuning on transition state properties, with frozen strategies frequently showing the fastest convergence times. However, this faster convergence is \editstart primarily \editstop due to \editstart the reduced parameter space: with most parameters frozen, the optimizer has fewer degrees of freedom to explore, leading to rapid convergence. While optimization proceeds efficiently within this constrained space, the frozen backbone prevents the model from adapting to transition state configurations, resulting in \editstop poor final performance \editstart as observed \editstop in previous experiments. Scratch training consistently shows the slowest convergence for transition state prediction, particularly at higher data fractions, suggesting that learning complex molecular properties from random initialization requires substantial optimization effort. Within GFM2024, this pattern shows that pretrained initialization can affect
convergence behavior even when gains in final predictive performance are limited. 

Convergence patterns reveal additional complexity for quantum mechanical property prediction (Figure~\ref{fig:convergence_curves}, middle row). The learning curves show that partial fine-tuning approaches exhibit consistently faster convergence compared to both full fine-tuning and scratch training. Frozen backbone strategies typically reach near-optimal validation MAE within fewer equivalent epochs, while full fine-tuning requires more training time and scratch training exhibits the slowest convergence across different data fractions. The faster convergence of partial fine-tuning approaches on equilibrium molecular properties, combined with their poor final performance illustrated in previous experiments, reveals an important insight: fast convergence does not necessarily indicate superior learning. \editstart Rather, frozen approaches converge quickly because they have far fewer trainable parameters—only the task head is optimized while the backbone remains fixed. This restricted parameter space enables rapid convergence but prevents the model from adapting pretrained representations to the downstream task, limiting final performance.\editstop
\begin{figure}[H]
    \centering

    \includegraphics[width=0.85\textwidth]{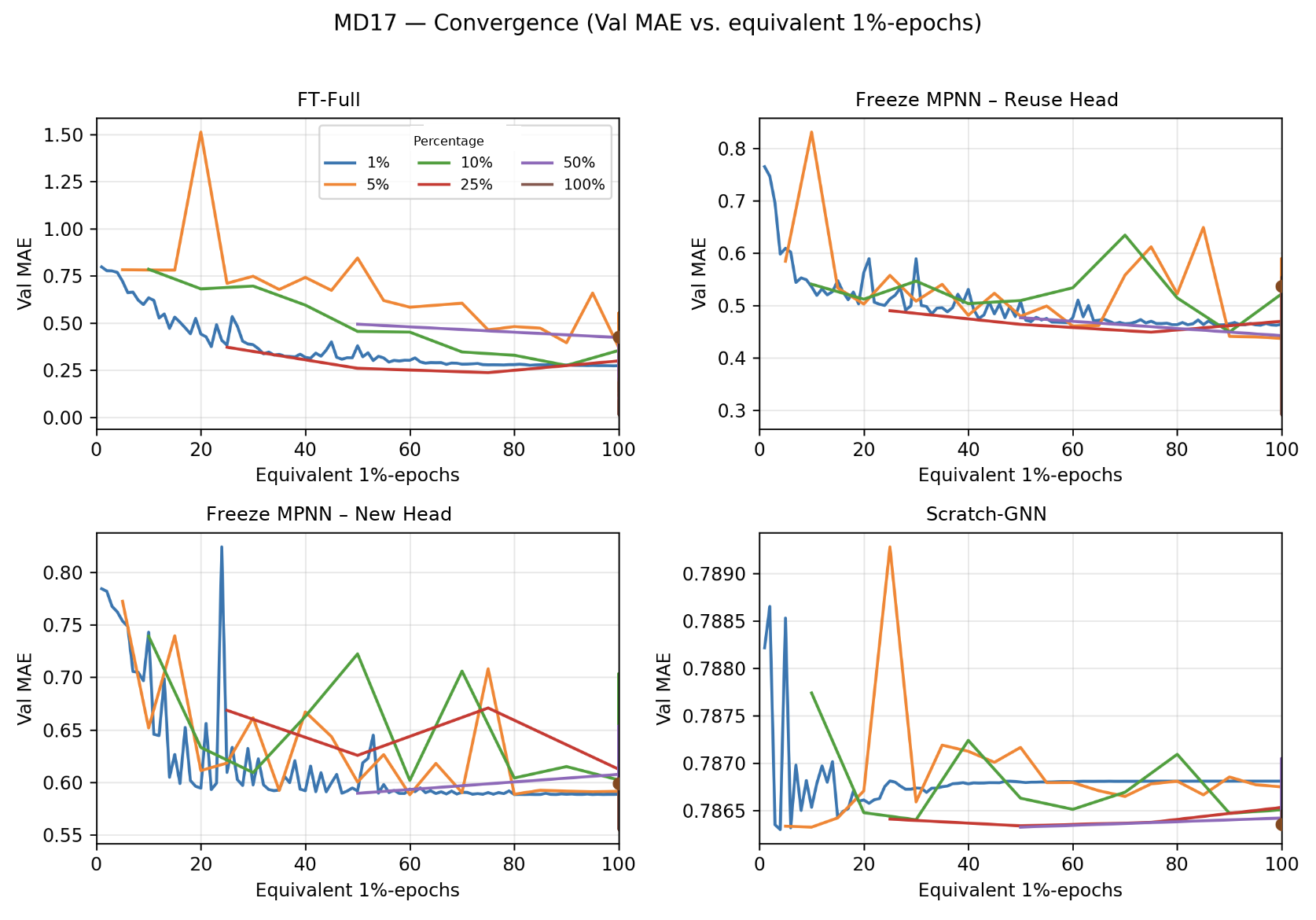}

    \vspace{1.0em}

    \includegraphics[width=0.85\textwidth]{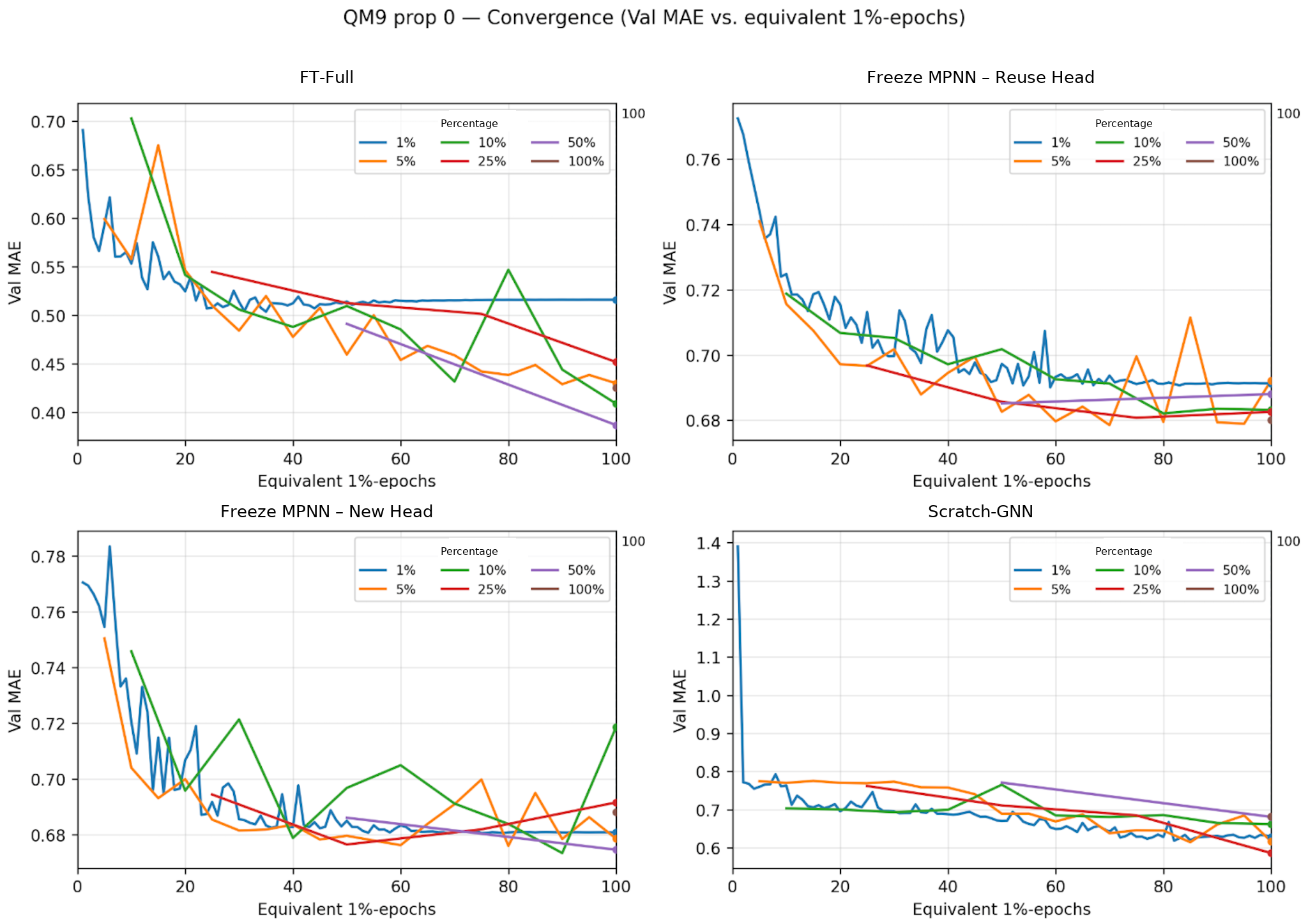}

    \caption*{Validation MAE convergence curves on MD17 (top) and QM9 (middle). 
    Overall caption and interpretation are given in Fig.~\ref{fig:convergence_curves}.}
\end{figure}

\clearpage  

\begin{figure}[H]
    \centering

    \includegraphics[width=0.85\textwidth]{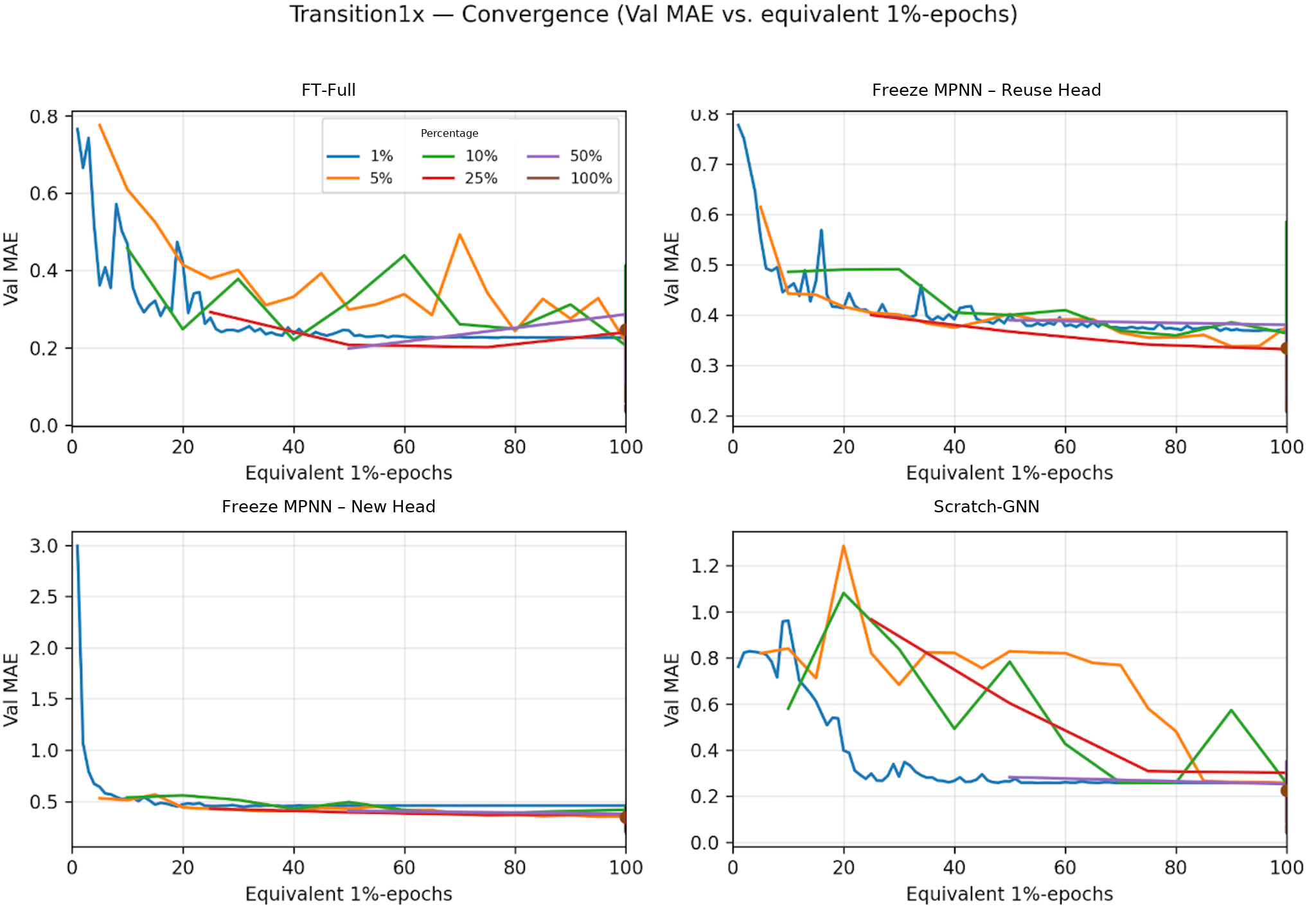}

    \caption{
   Validation MAE convergence curves across datasets and GFM2024 fine-tuning strategies.
The x-axis shows \editstart effective epochs (epochs $\times$ training data percentage) \editstop, normalized by data fraction to reflect total samples seen, enabling fair comparison of sample efficiency.
Each subplot corresponds to one dataset (MD17, QM9, Transition1x) and shows the four fine-tuning methods:
FT-Full, Freeze MPNN – Reuse Head, Freeze MPNN – New Head, and Scratch-GNN, each with colored lines for different data fractions.
Freeze MPNN – New Head converges rapidly but plateaus at poor performance, FT-Full converges more slowly but achieves the best final accuracy, and Scratch-GNN exhibits the weakest sample efficiency. The brown dot marks the 100\% fraction performance at effective epoch 100.}
    \label{fig:convergence_curves}
\end{figure}

\subsection{Analysis of GFM2024 Learned Representations} \label{sec:results5}

To understand the differences between GFM2024 fine-tuning strategies, we analyze the learned molecular representations by extracting embeddings from the graph encoder and the penultimate task-head layer. We visualize up to 4,000--5,000 test graphs using UMAP~\cite{mcinnes2018umap}, with color indicating target property values, providing qualitative insight into how different training strategies organize molecular representations. UMAP is preferred over t-SNE due to its superior preservation of global structure, enabling more reliable interpretation of inter-cluster relationships. All visualizations use identical random seeds (seed 42) across datasets to ensure fair comparison. 

To complement qualitative observations, we compute quantitative clustering metrics to rigorously assess representation quality. The \textbf{Silhouette Score} (range: $[-1,1]$, higher is better) measures cluster separation and internal cohesion. The \textbf{Calinski--Harabasz Index} (higher is better) quantifies the ratio of between- to within-cluster variance, while the \textbf{Davies--Bouldin Index} (lower is better) measures the average similarity between each cluster and its most similar one. We also compute \textbf{Intra-class and Inter-class Variance} to directly evaluate compactness and separation, and \textbf{Energy Smoothness} (lower is better), which quantifies how smoothly property values vary across the embedding space, normalized by dataset-specific energy scales. K-means clustering ($k=6$) is applied to embeddings to compute these metrics.

\subsubsection{Graph Embedding Representations}

The UMAP visualizations reveal that representational organization varies substantially across datasets and fine-tuning strategies. For QM9, full fine-tuning often produces structured manifolds in head embeddings, with clear color gradients indicating smooth energy transitions. However, the strength and geometry of these manifolds differ between molecular properties.

\begin{figure}[H]
  \centering
  \setlength{\textfloatsep}{6pt}
  \setlength{\floatsep}{6pt}
  \setlength{\intextsep}{6pt}
  \setlength{\tabcolsep}{1pt}
  \renewcommand{\arraystretch}{0.9}

  \begin{adjustbox}{max width=\linewidth}
  \begin{minipage}{\linewidth}

  \begin{subfigure}[t]{\textwidth}
    \centering
    \resizebox{\linewidth}{!}{%
      \begin{tabular}{cccc}
        \includegraphics[width=.23\linewidth]{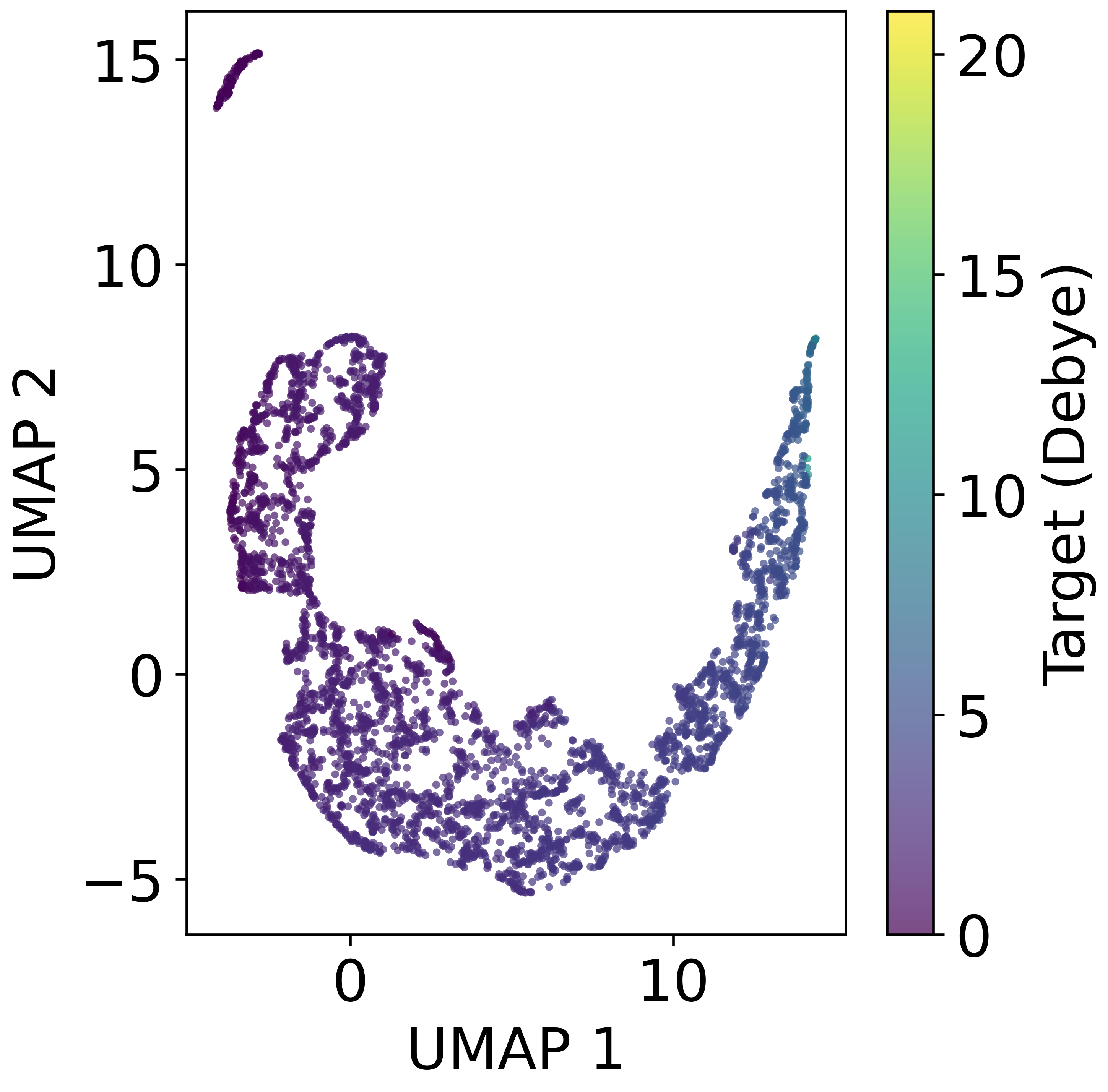} &
        \includegraphics[width=.23\linewidth]{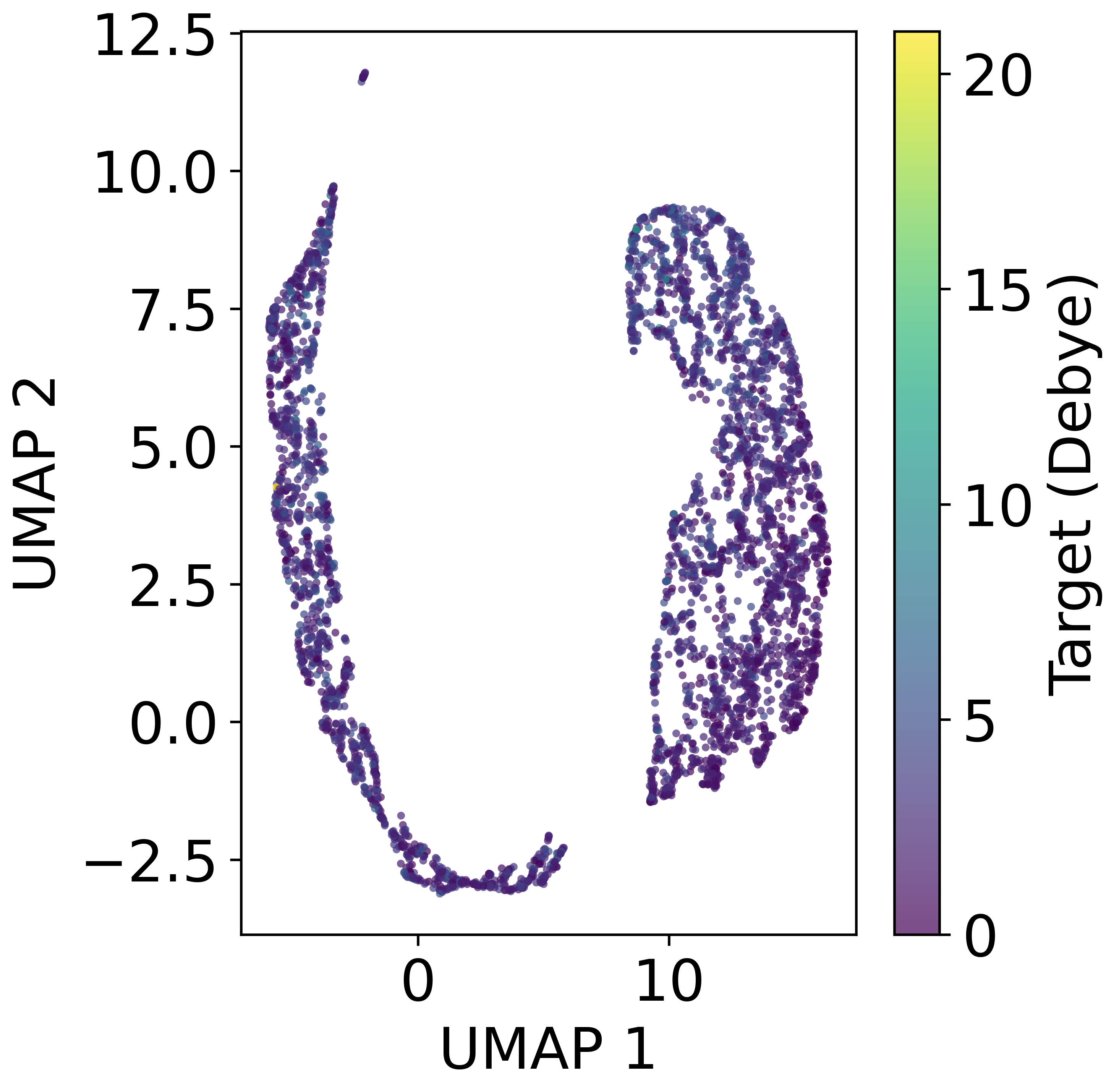} &
        \includegraphics[width=.23\linewidth]{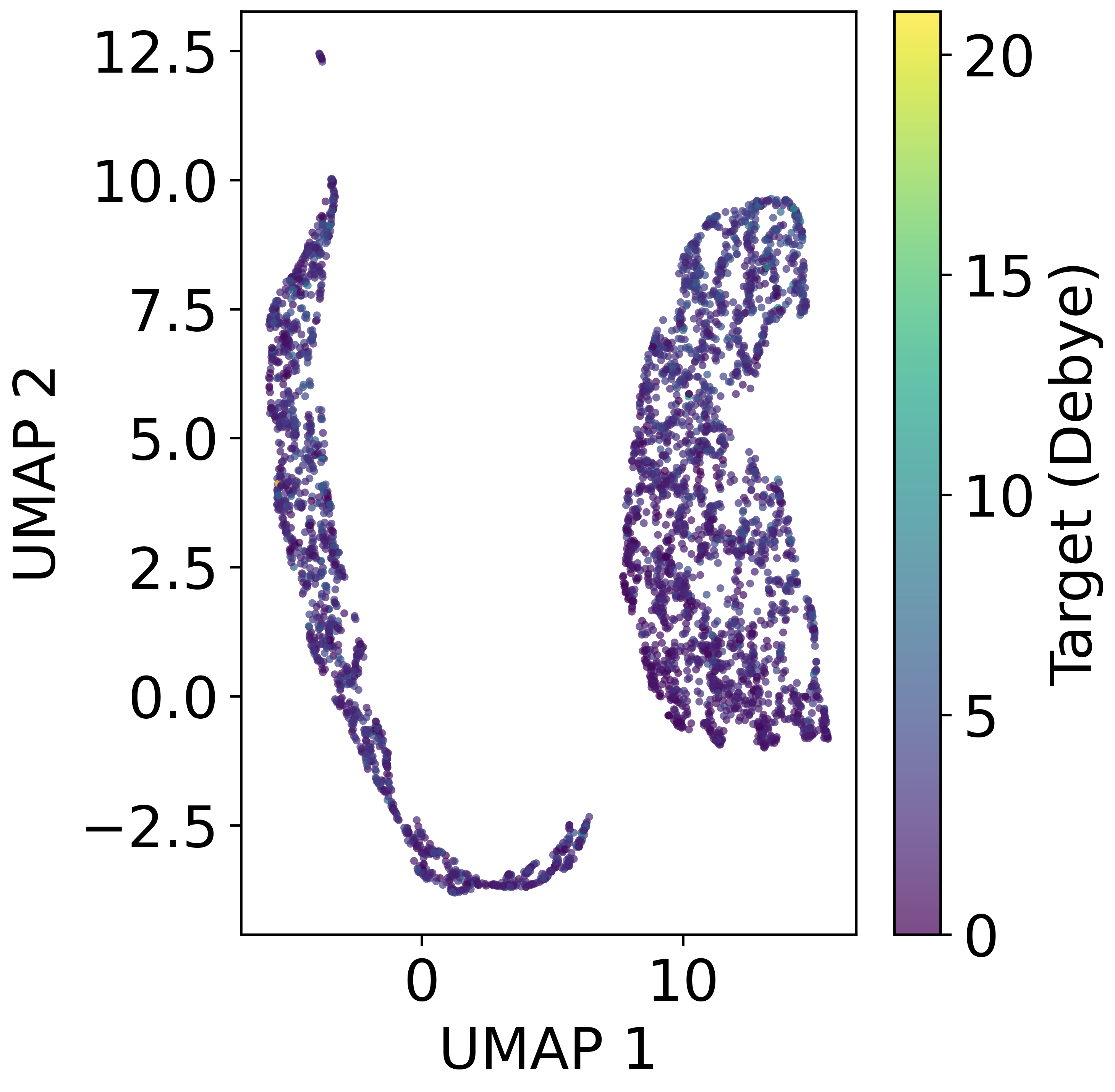} &
        \includegraphics[width=.23\linewidth]{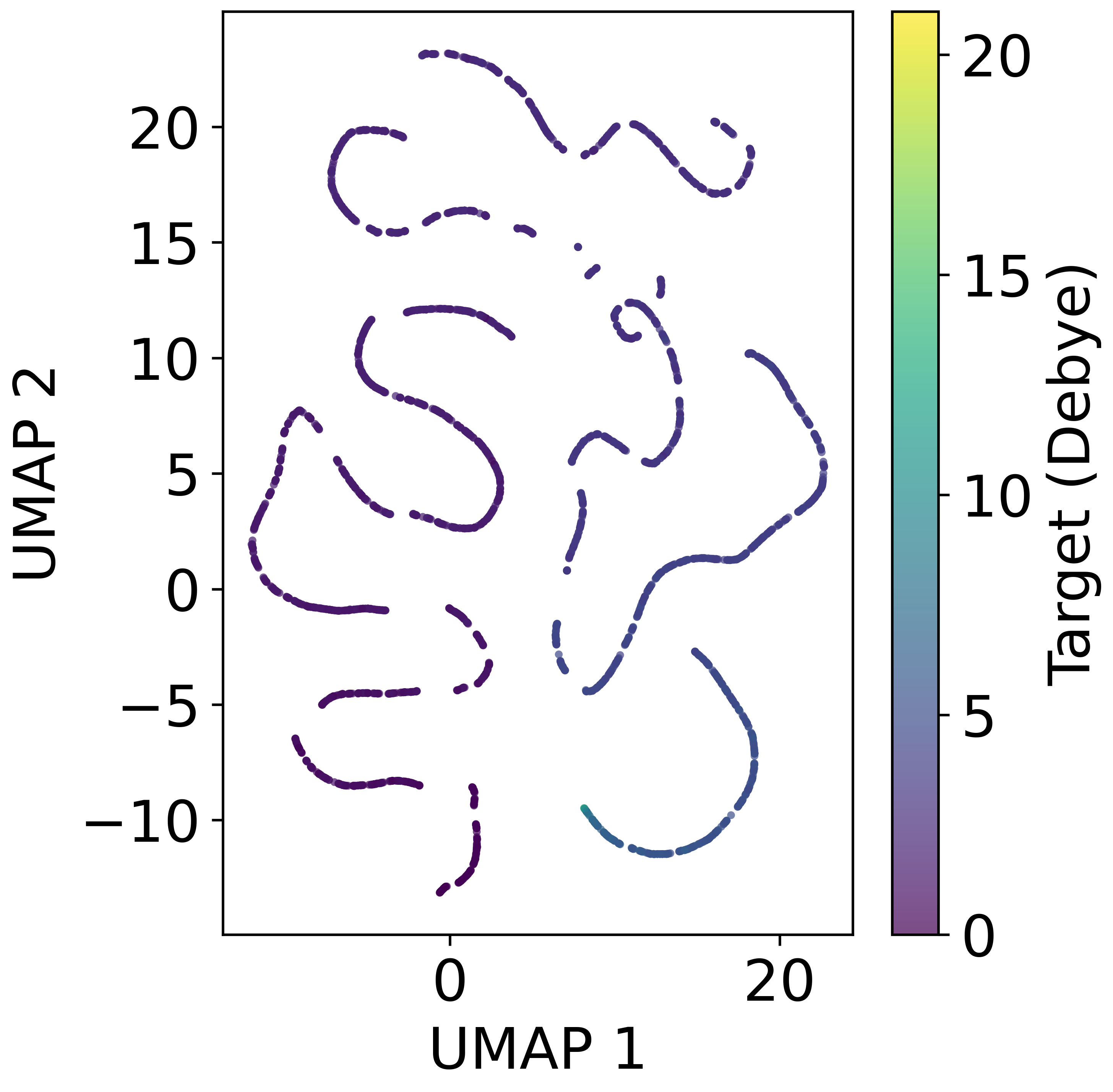} \\
        \includegraphics[width=.23\linewidth]{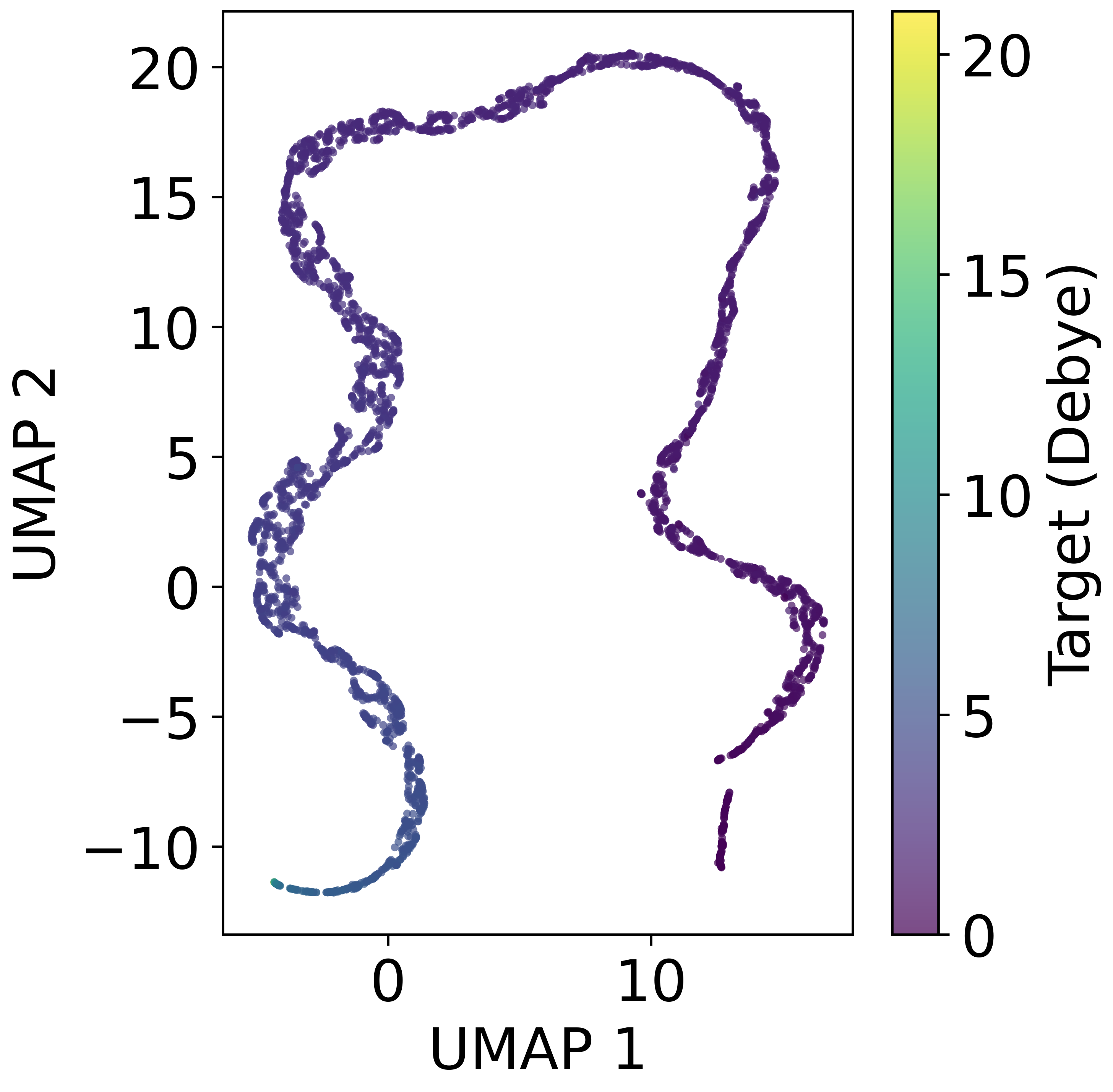} &
        \includegraphics[width=.23\linewidth]{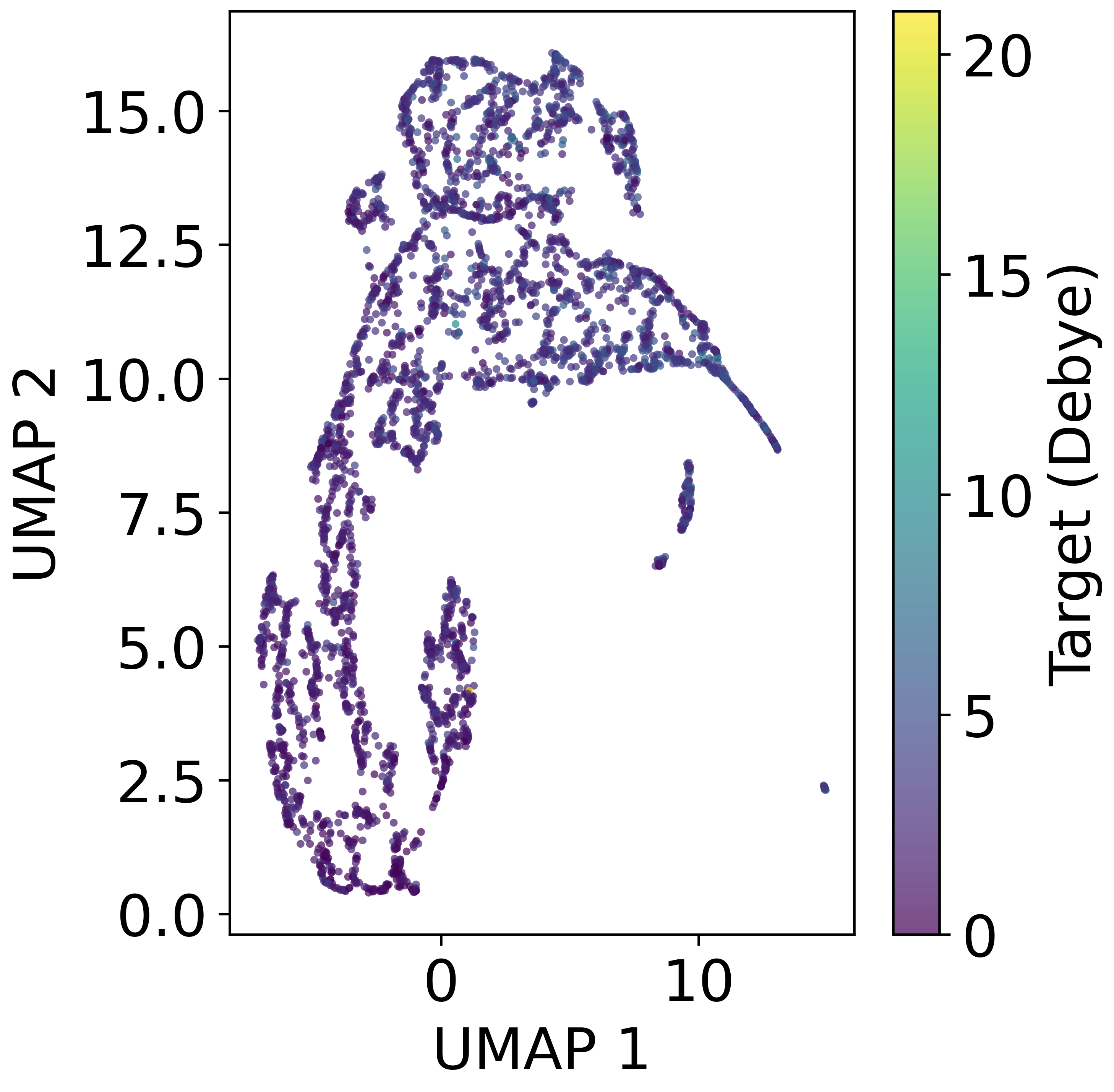} &
        \includegraphics[width=.23\linewidth]{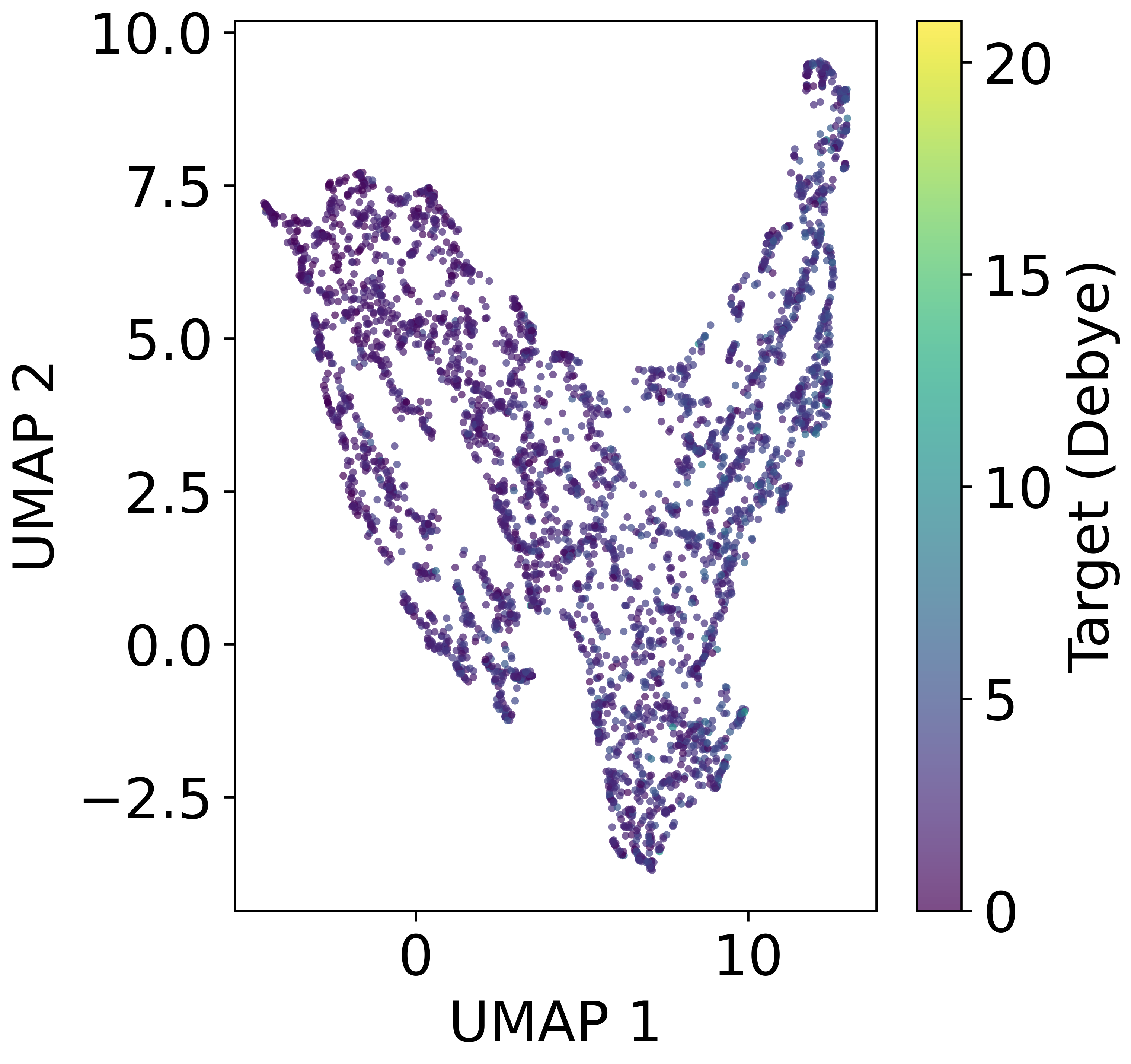} &
        \includegraphics[width=.23\linewidth]{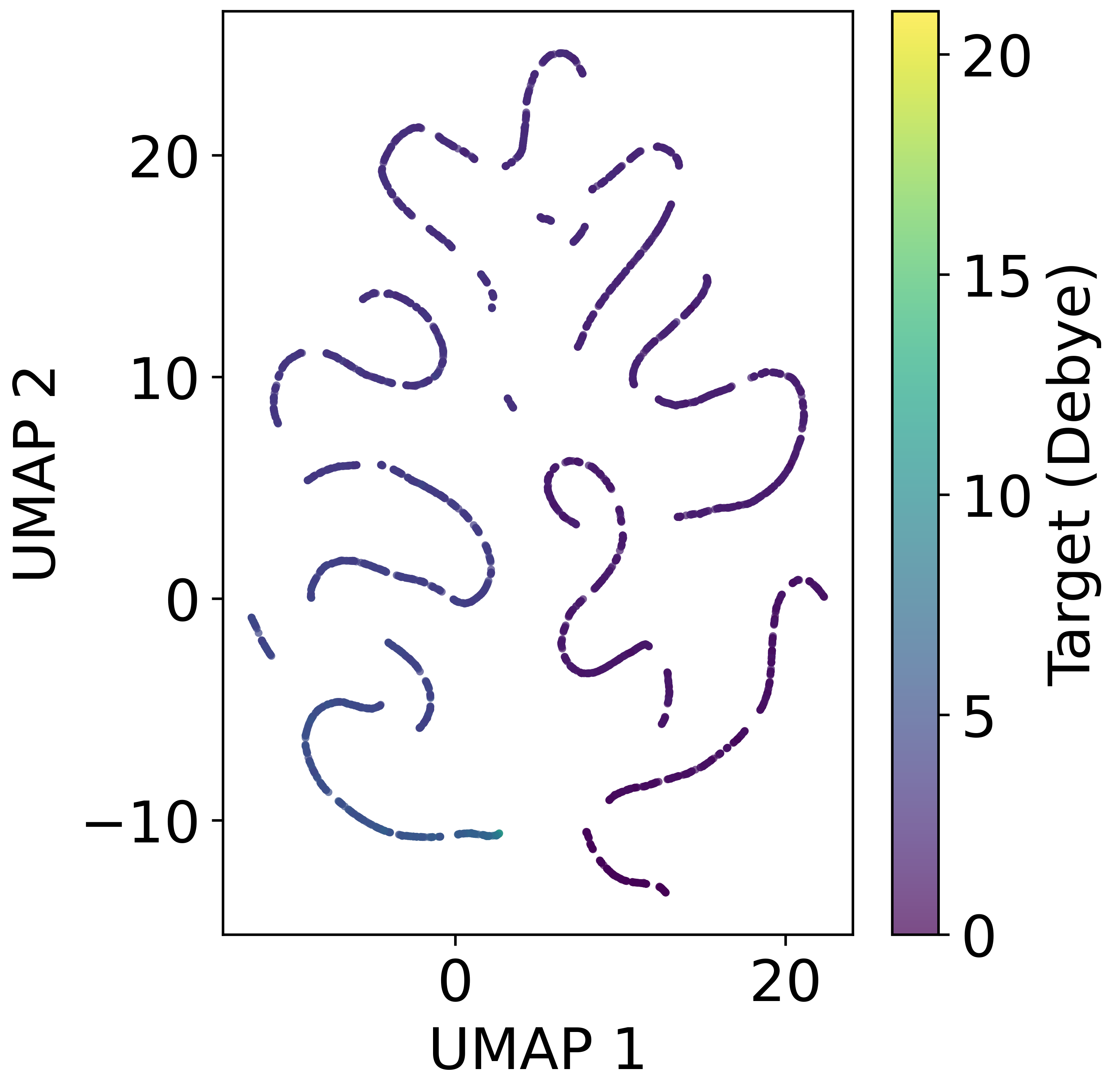} \\
      \end{tabular}
    }
    \caption{QM9, \textbf{prop 0}, \textbf{100\%} training, \textbf{seed 0}. UMAP; color = target. Top: Encoder; Bottom: Head. Columns: \SFull, \SReuse, \SNew, \SScratch.}
    \label{fig:qm9-prop0}
  \end{subfigure}

  \vspace{0.5em}

  \begin{subfigure}[t]{\textwidth}
    \centering
    \resizebox{\linewidth}{!}{%
      \begin{tabular}{cccc}
        \includegraphics[width=.23\linewidth]{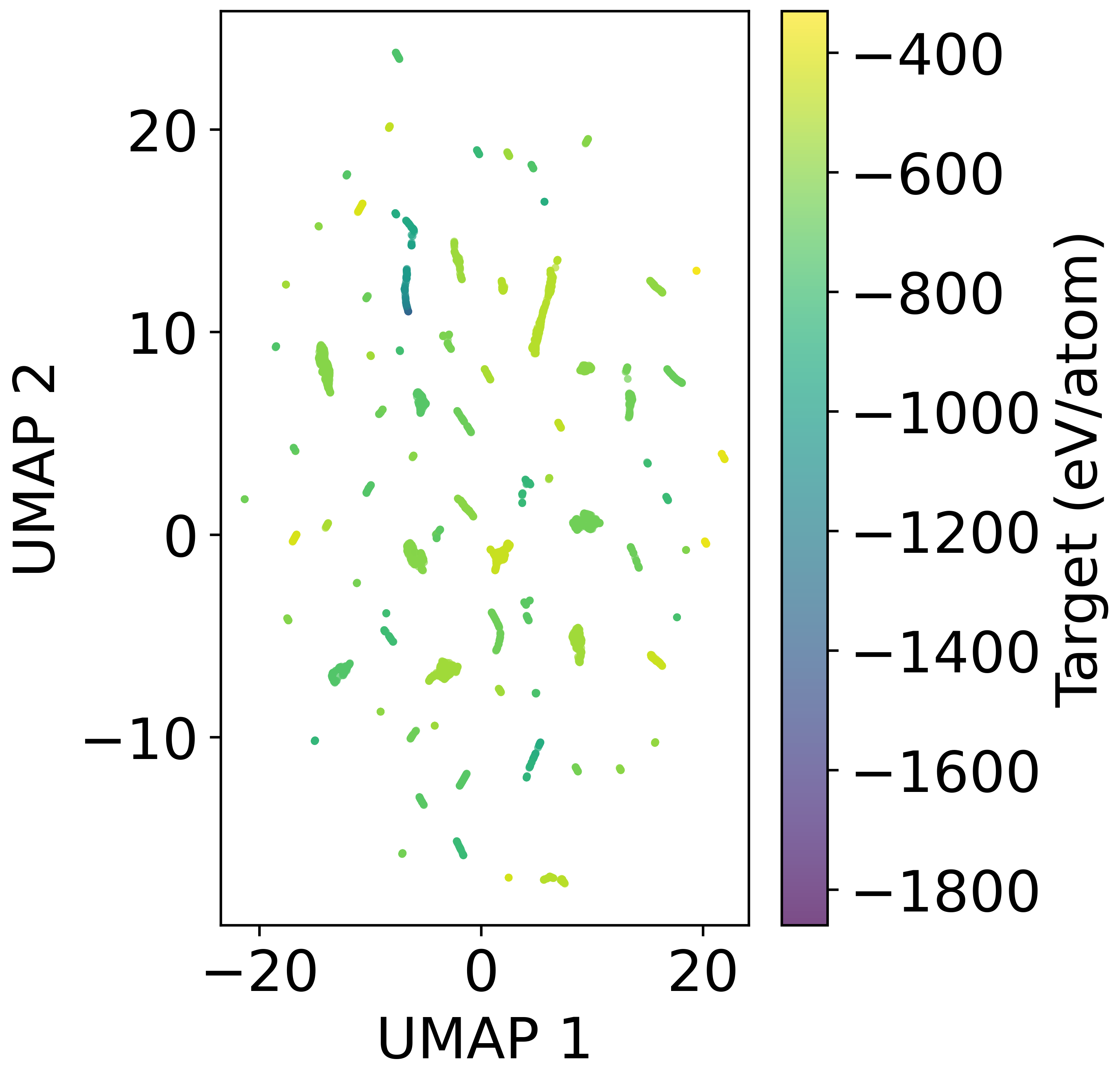} &
        \includegraphics[width=.23\linewidth]{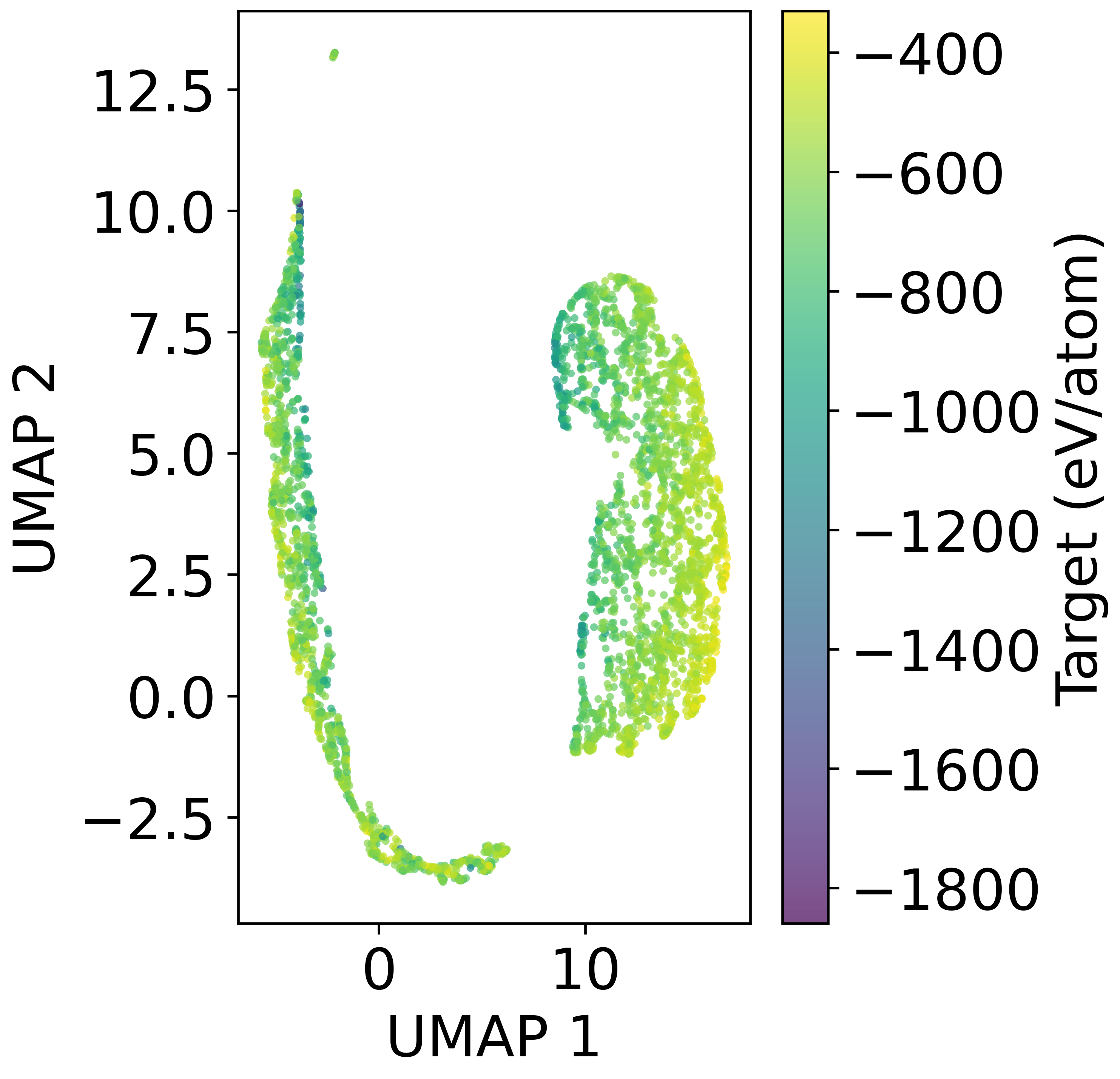} &
        \includegraphics[width=.23\linewidth]{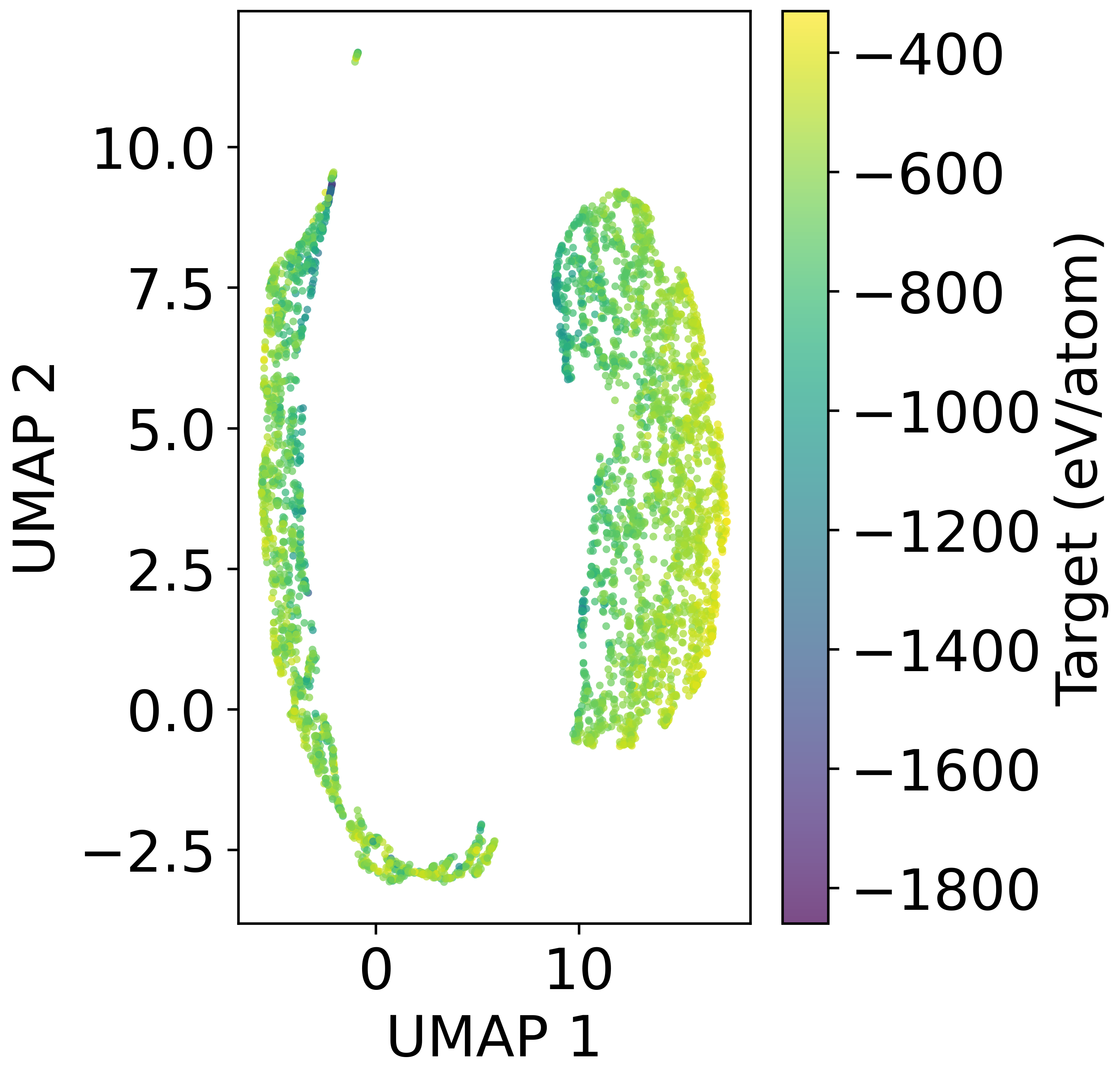} &
        \includegraphics[width=.23\linewidth]{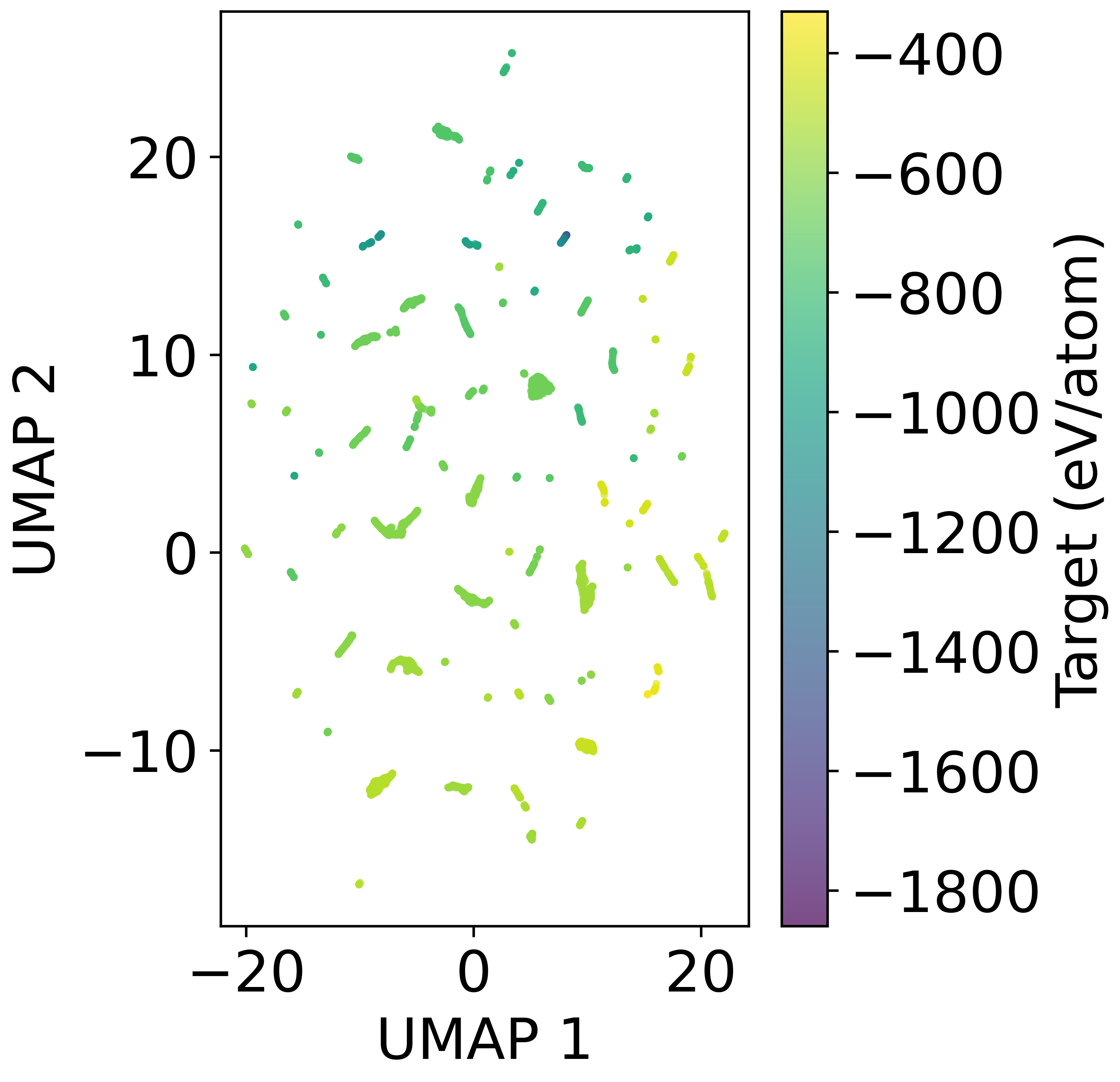} \\
        \includegraphics[width=.23\linewidth]{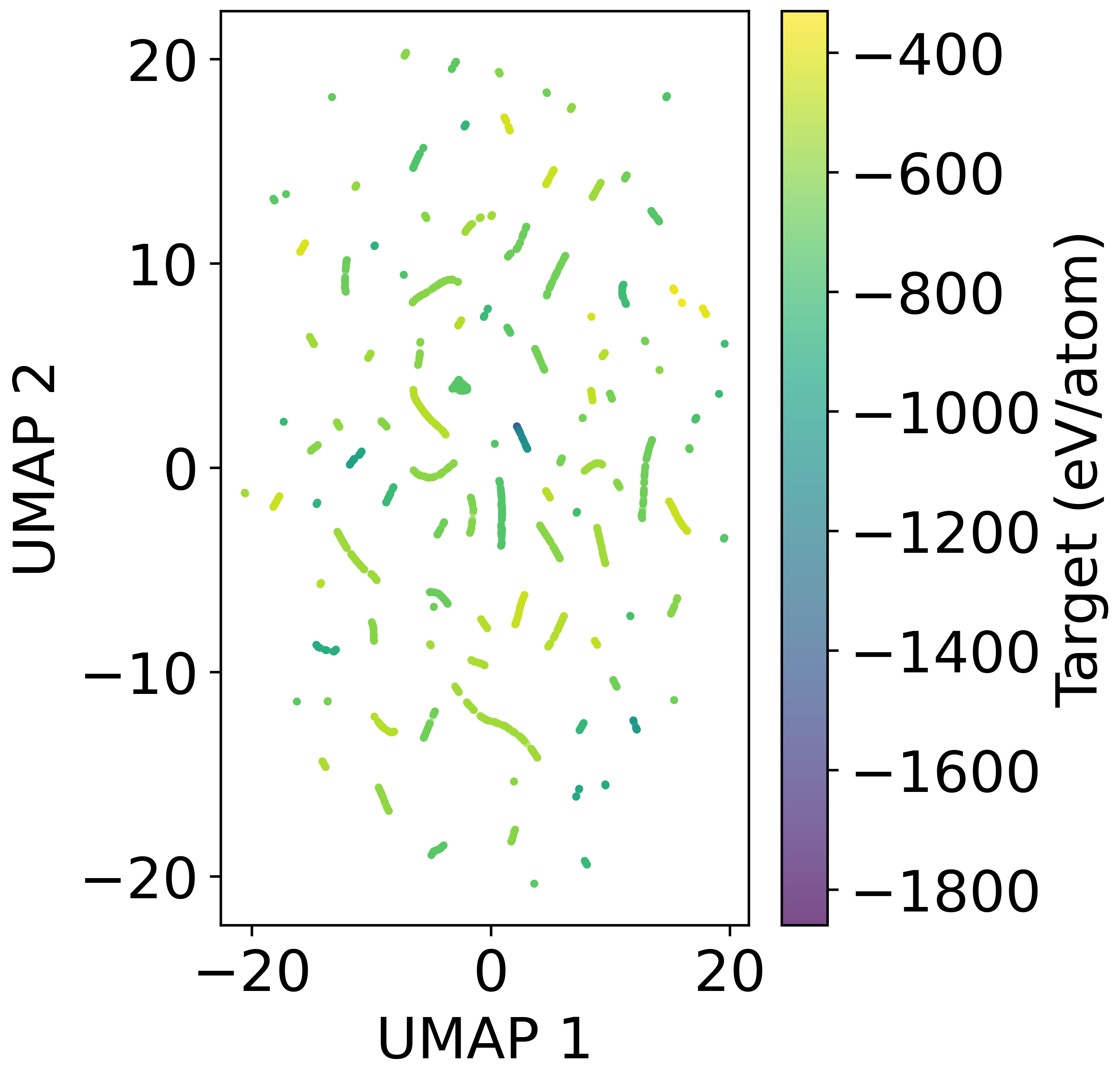} &
        \includegraphics[width=.23\linewidth]{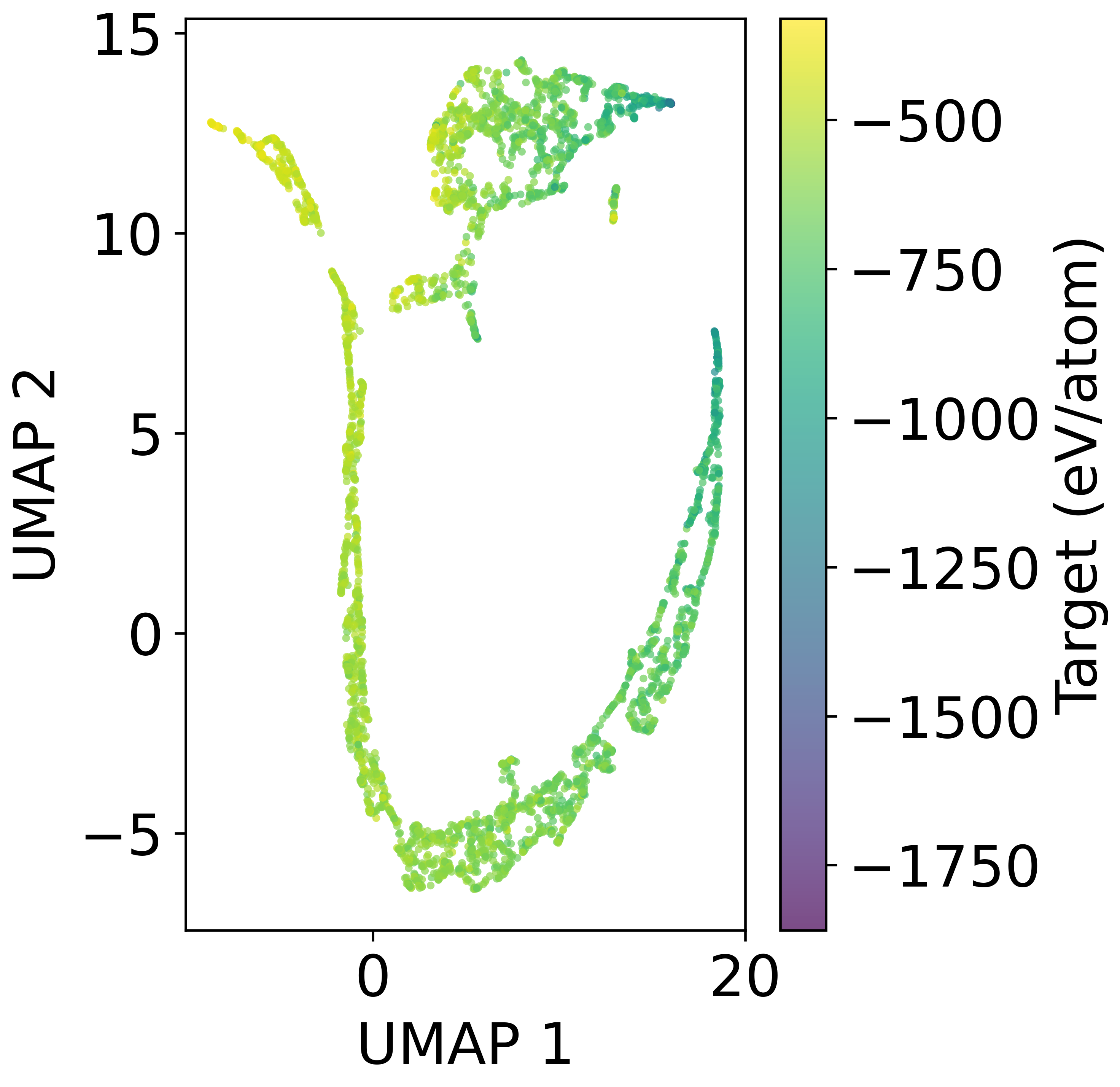} &
        \includegraphics[width=.23\linewidth]{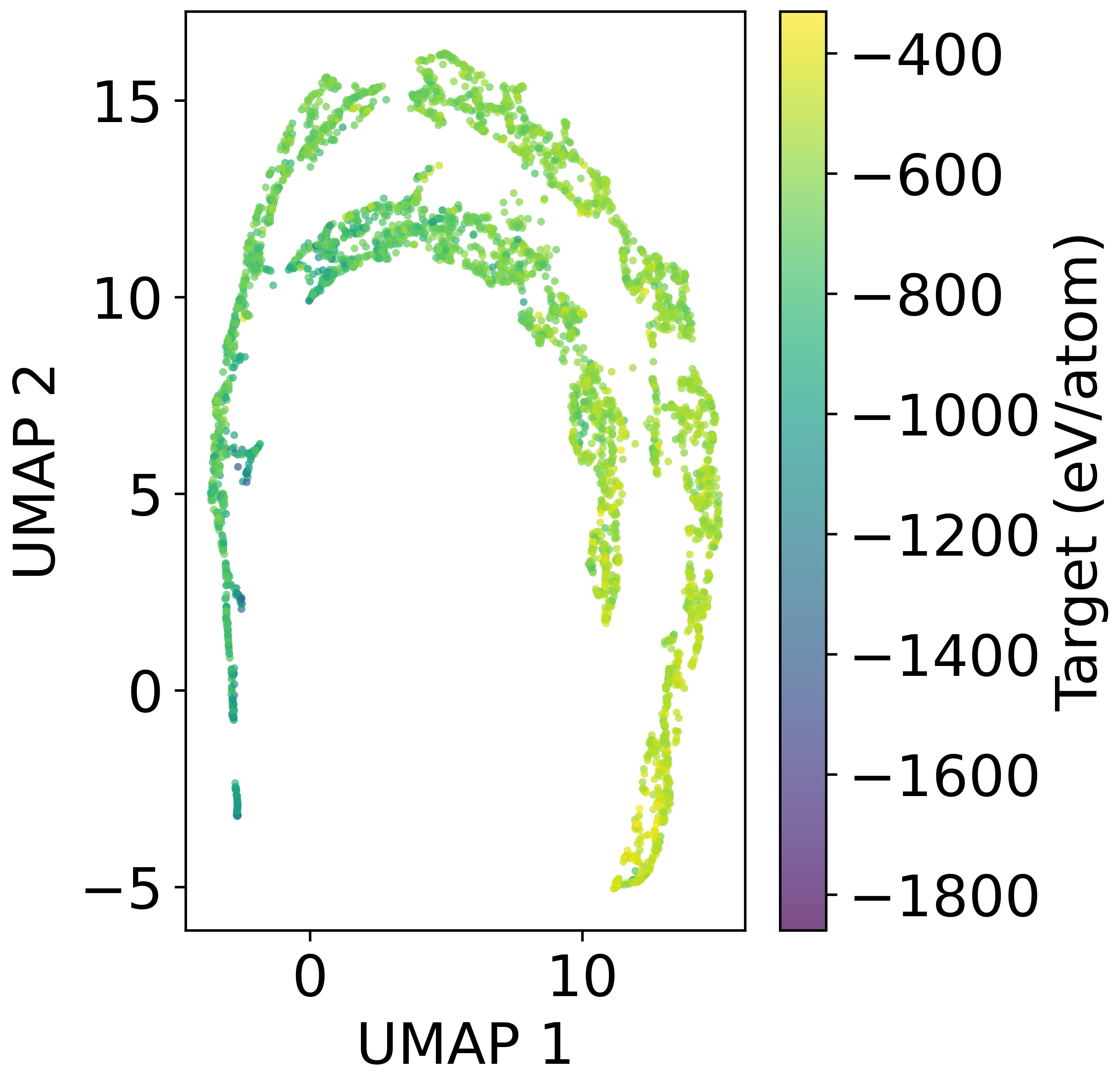} &
        \includegraphics[width=.23\linewidth]{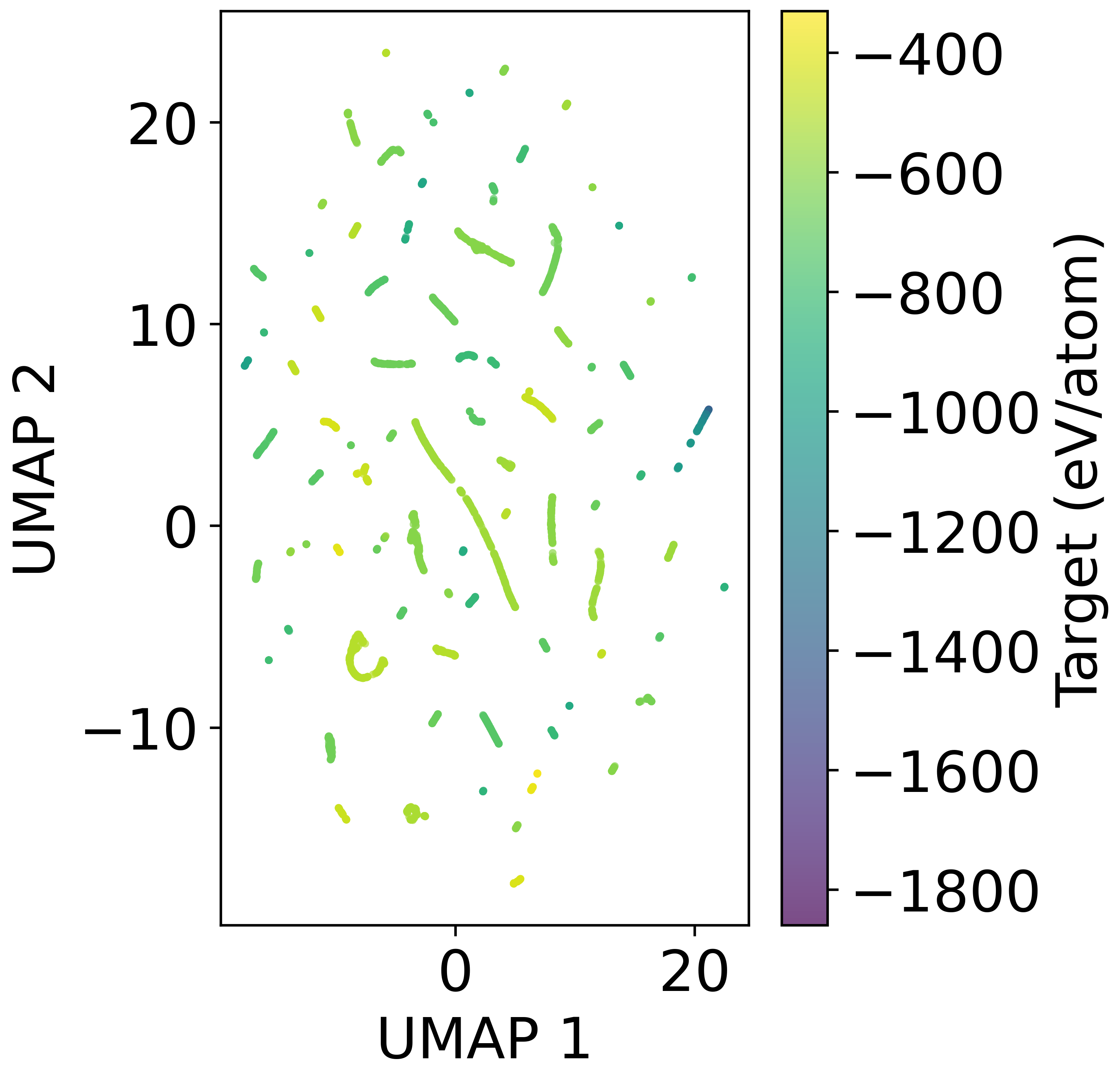} \\
      \end{tabular}
    }
    \caption{QM9, \textbf{prop 7}, \textbf{100\%} training, \textbf{seed 0}. UMAP; color = energy (eV). Top/Bottom = Encoder/Head; Columns = \SFull, \SReuse, \SNew, \SScratch.}
    \label{fig:qm9-prop7}
  \end{subfigure}

  \end{minipage}
  \end{adjustbox}

  \caption{UMAP embeddings for encoder and head on QM9 under four GFM2024 fine-tuning regimes. Each block is a 2×4 grid: top = encoder, bottom = head; columns = \SFull, \SReuse, \SNew, \SScratch.}
  \label{fig:mega-embeddings-qm9}
\end{figure}

For dipole moment prediction (property 0, in Debye), frozen-backbone approaches unexpectedly yield higher encoder silhouette scores than full
fine-tuning. Freeze MPNN – Reuse Head, Freeze MPNN – New Head, and Scratch-GNN all achieve silhouette scores around 0.612--0.618, compared to FT-Full’s 0.403, suggesting that the pretrained encoder already encodes relevant electrostatic features. The encoder UMAP visualizations (Figure~\ref{fig:qm9-prop0}) show that FT-Full produces a more diffuse structure, whereas frozen approaches exhibit tighter, more compact manifolds. Head embeddings, however, display the opposite trend: FT-Full achieves a high head silhouette score (0.530), comparable to Scratch-GNN (0.551), and higher than Freeze MPNN – New Head (0.433) or Freeze MPNN – Reuse Head (0.391). The head UMAPs (Figure~\ref{fig:qm9-prop0}) reveal that FT-Full forms organized loop-like structures, while frozen approaches yield more irregular yet coherent patterns, suggesting that multiple representational geometries can yield comparable predictive performance.

For atomization energy prediction (property 7, in eV/atom), full fine-tuning produces the highest encoder silhouette score, reaching 0.789 versus Freeze MPNN – Reuse Head (0.612), Freeze MPNN – New Head(0.612), and Scratch-GNN (0.432). The encoder UMAP (Figure~\ref{fig:qm9-prop7}) shows FT-Full forming well-separated energy-based clusters with continuous color gradients, reflecting strong alignment between geometric structure and target property. Scratch-GNN exhibits a scattered, less interpretable topology, while frozen approaches display partial organization. Head embeddings follow similar trends: FT-Full (0.665) and Scratch-GNN (0.549) outperform frozen variants (Freeze MPNN – Reuse Head: 0.488; Freeze MPNN – New Head: 0.431). The head UMAPs (Figure~\ref{fig:qm9-prop7}) show that FT-Full yields smooth, continuous energy contours, while frozen strategies fragment the color landscape.

\begin{figure}[H]
  \centering
  \setlength{\textfloatsep}{6pt}
  \setlength{\floatsep}{6pt}
  \setlength{\intextsep}{6pt}
  \setlength{\tabcolsep}{1pt}
  \renewcommand{\arraystretch}{0.9}

  \begin{adjustbox}{max width=\linewidth}
  \begin{minipage}{\linewidth}

  \begin{subfigure}[t]{\textwidth}
    \centering
    \resizebox{\linewidth}{!}{%
      \begin{tabular}{cccc}
        \includegraphics[width=.23\linewidth]{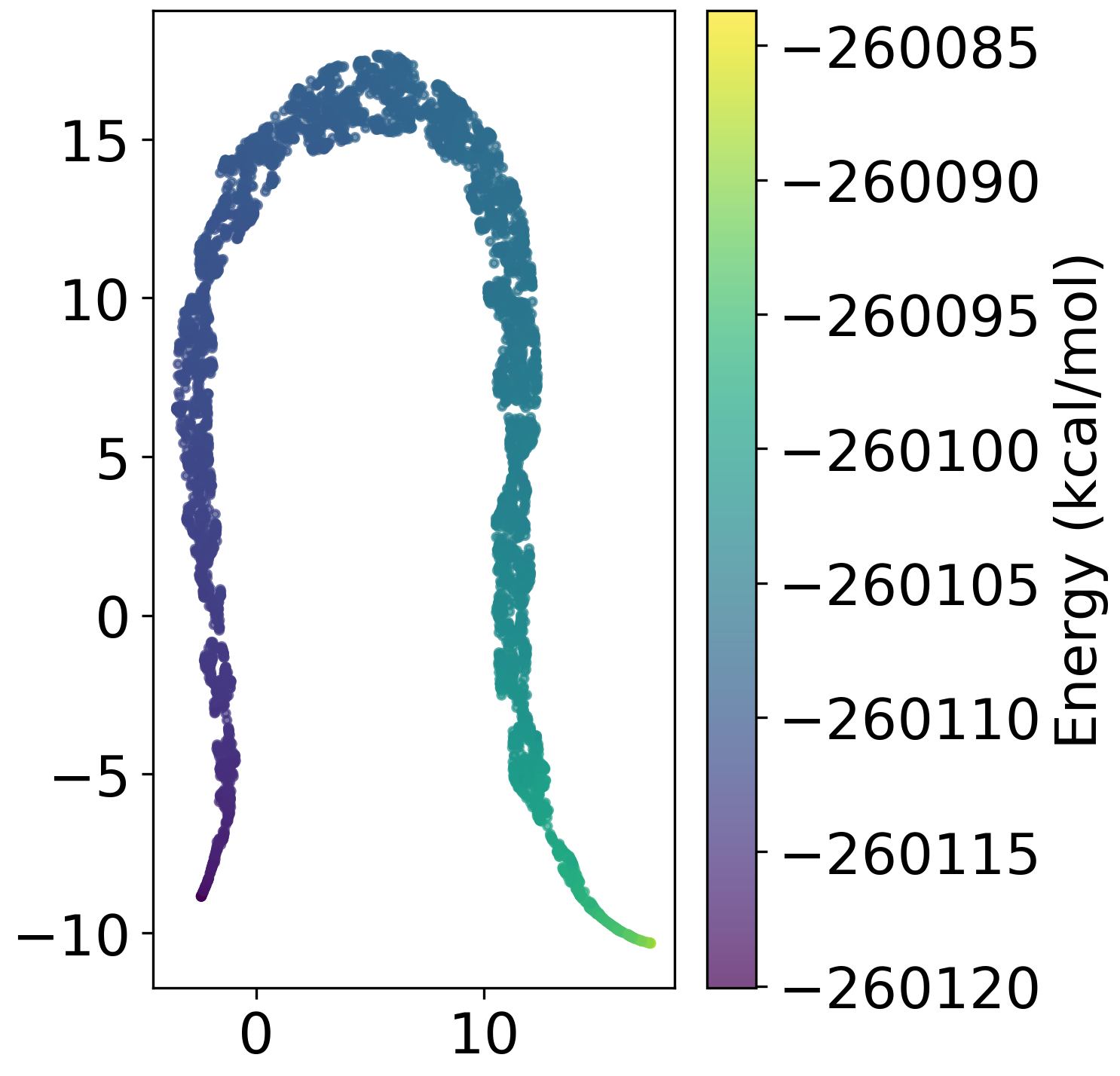} &
        \includegraphics[width=.23\linewidth]{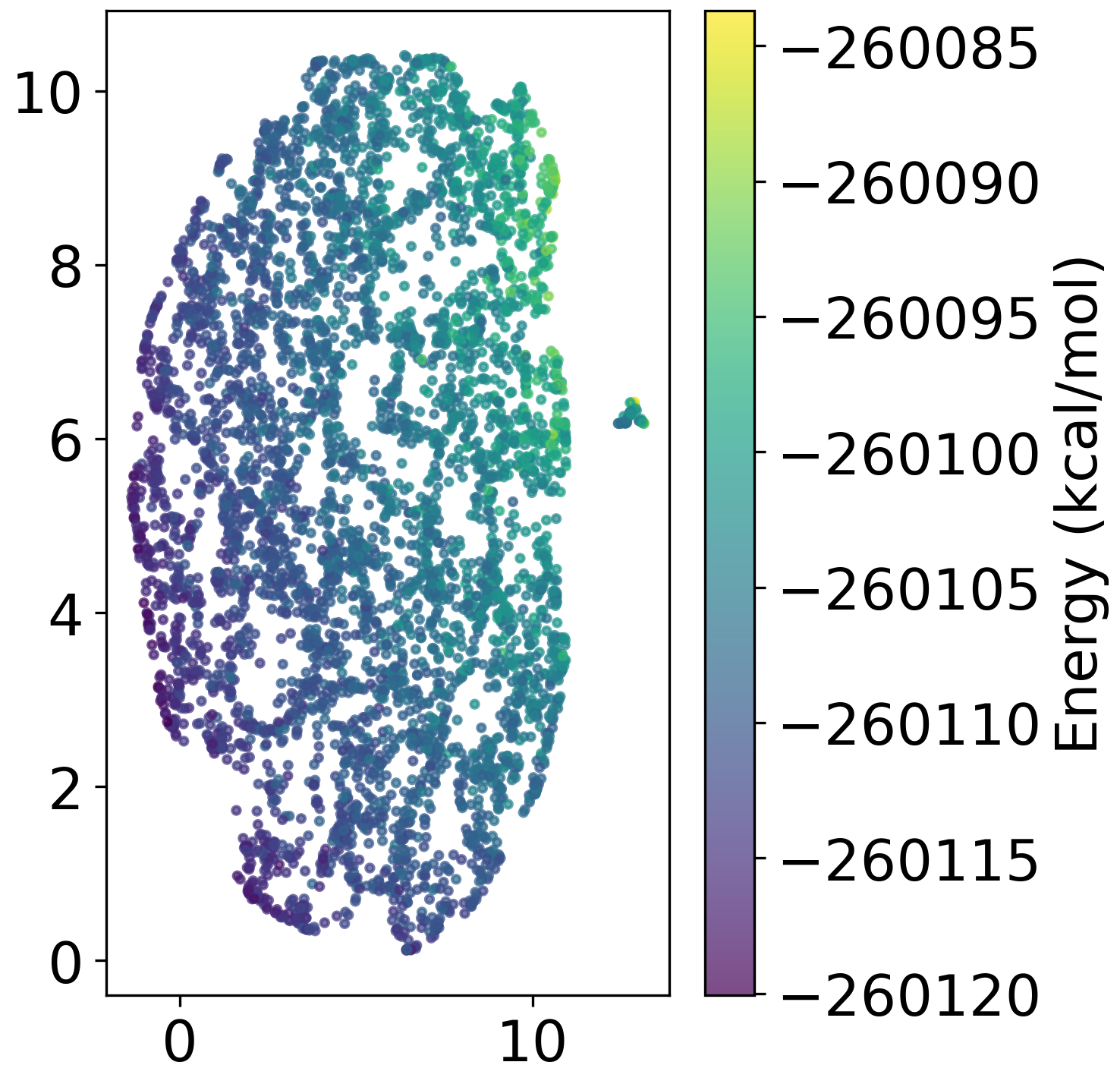} &
        \includegraphics[width=.23\linewidth]{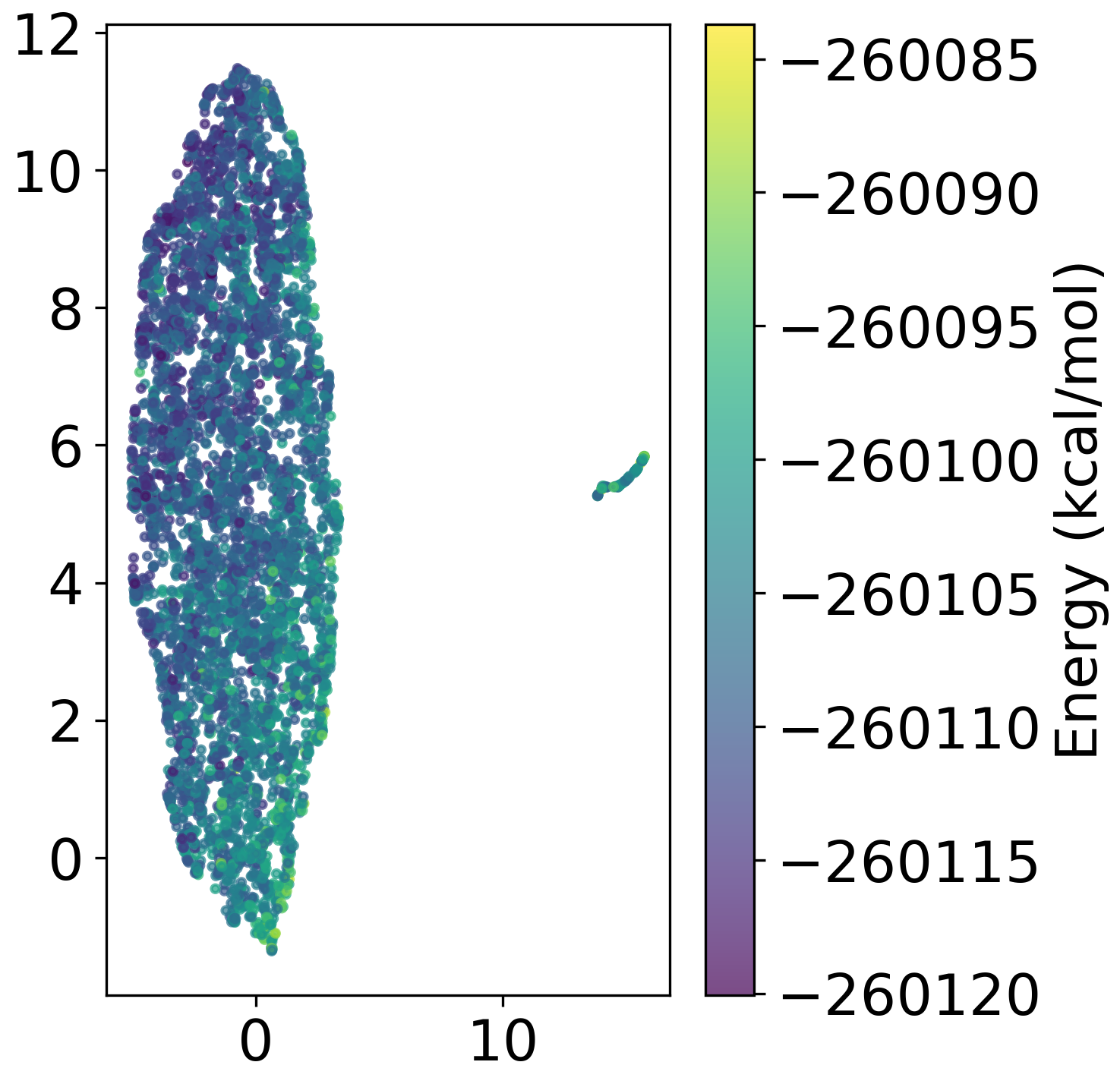} &
        \includegraphics[width=.23\linewidth]{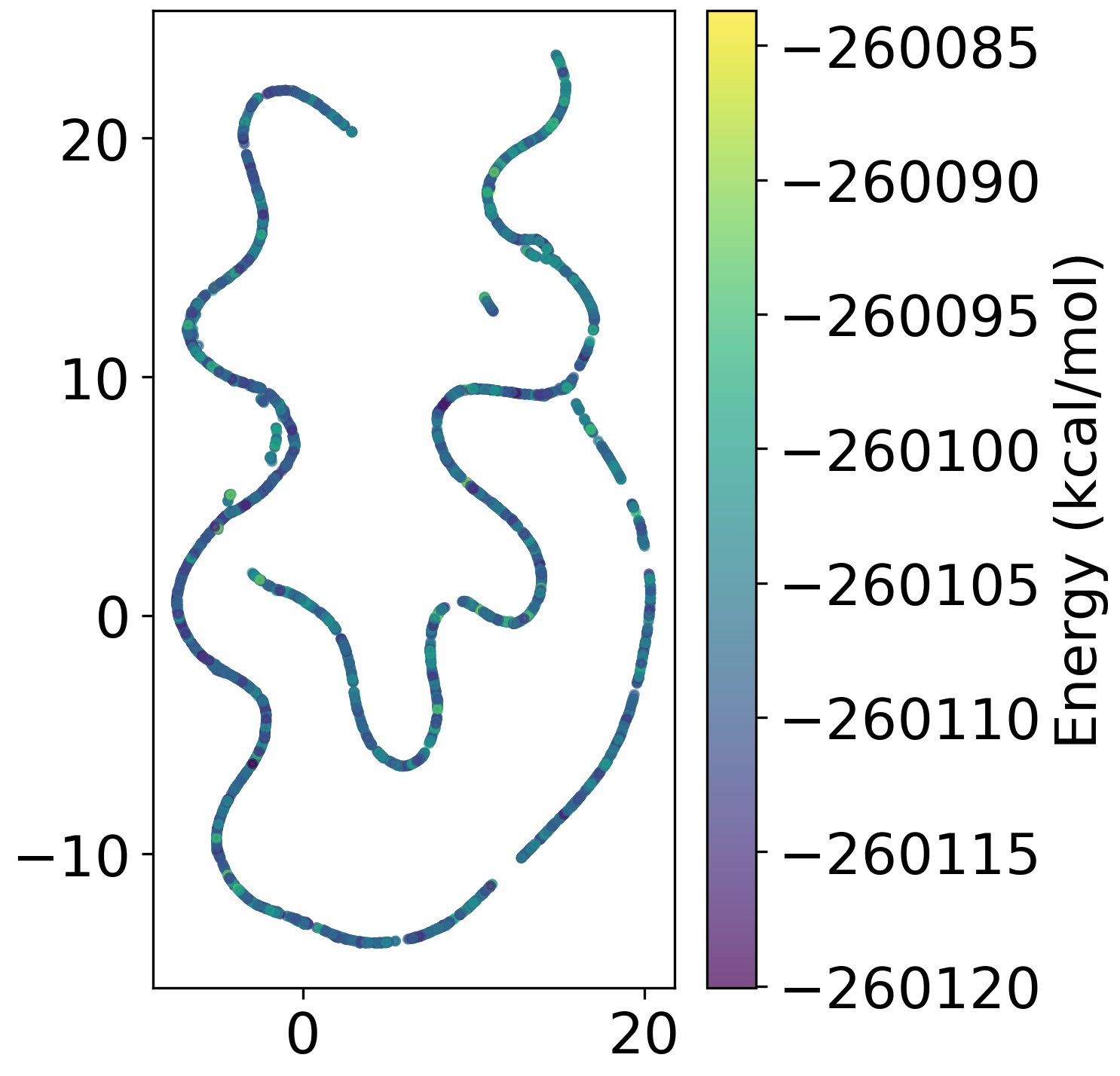} \\
        \includegraphics[width=.23\linewidth]{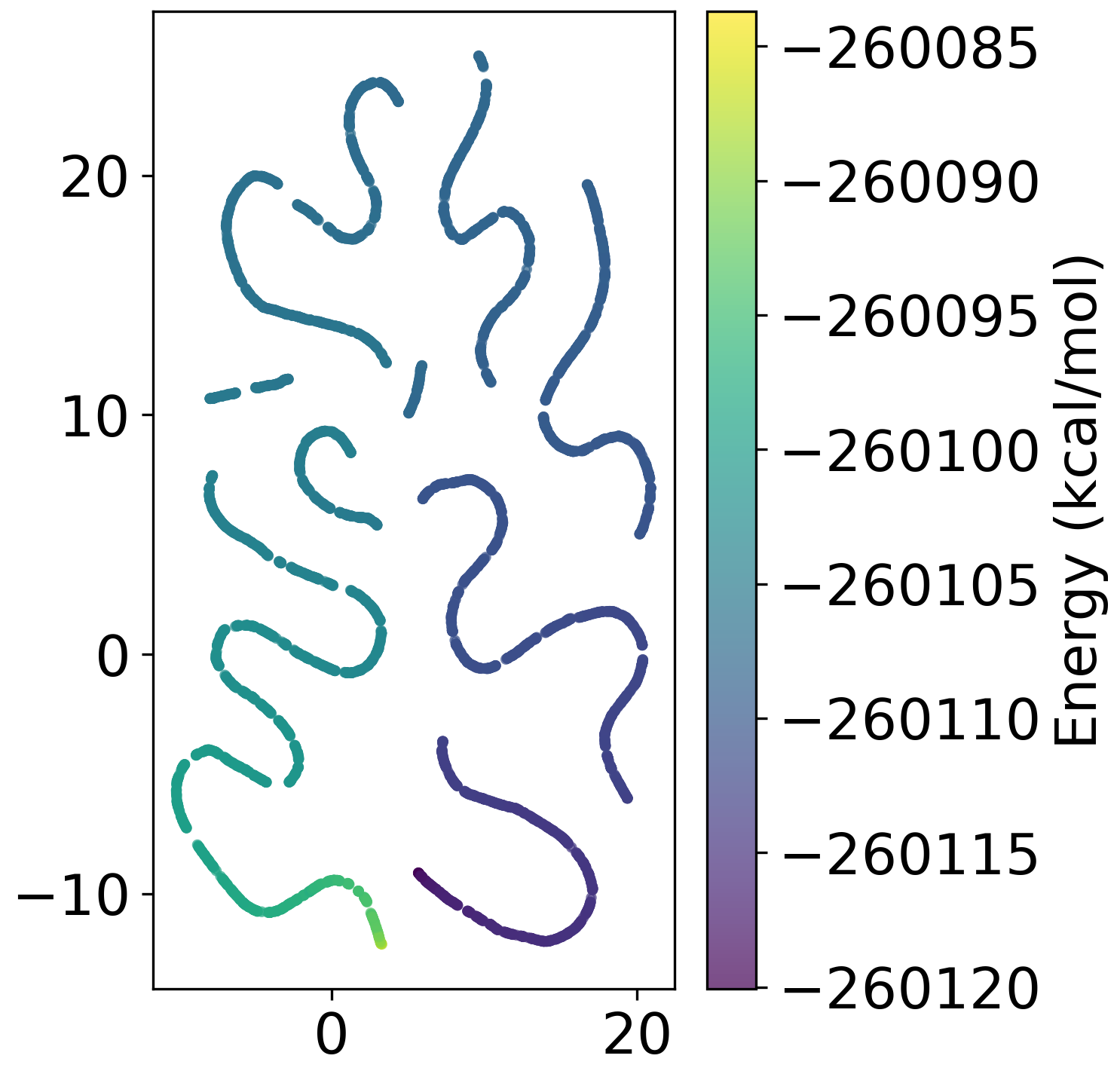} &
        \includegraphics[width=.23\linewidth]{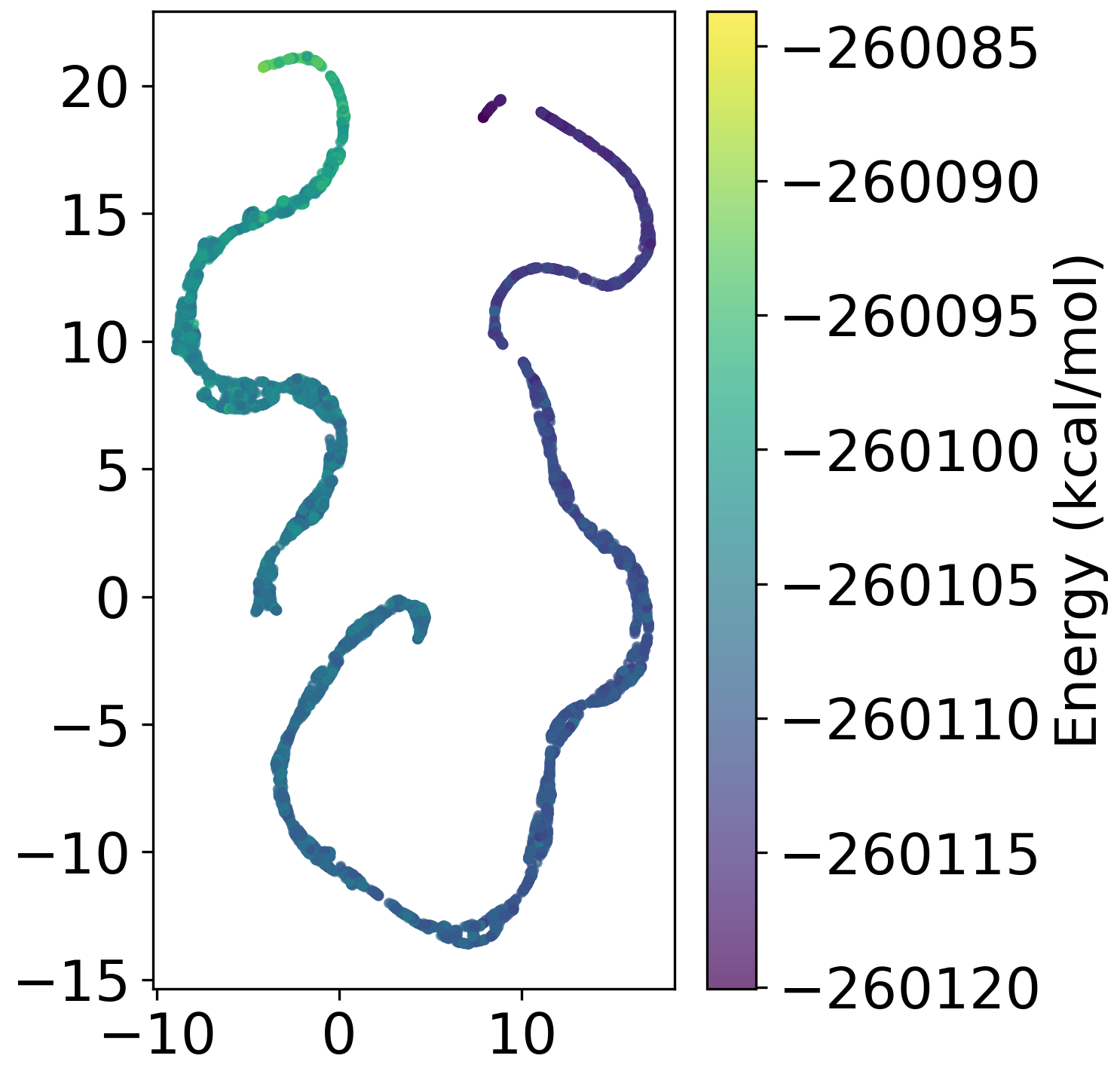} &
        \includegraphics[width=.23\linewidth]{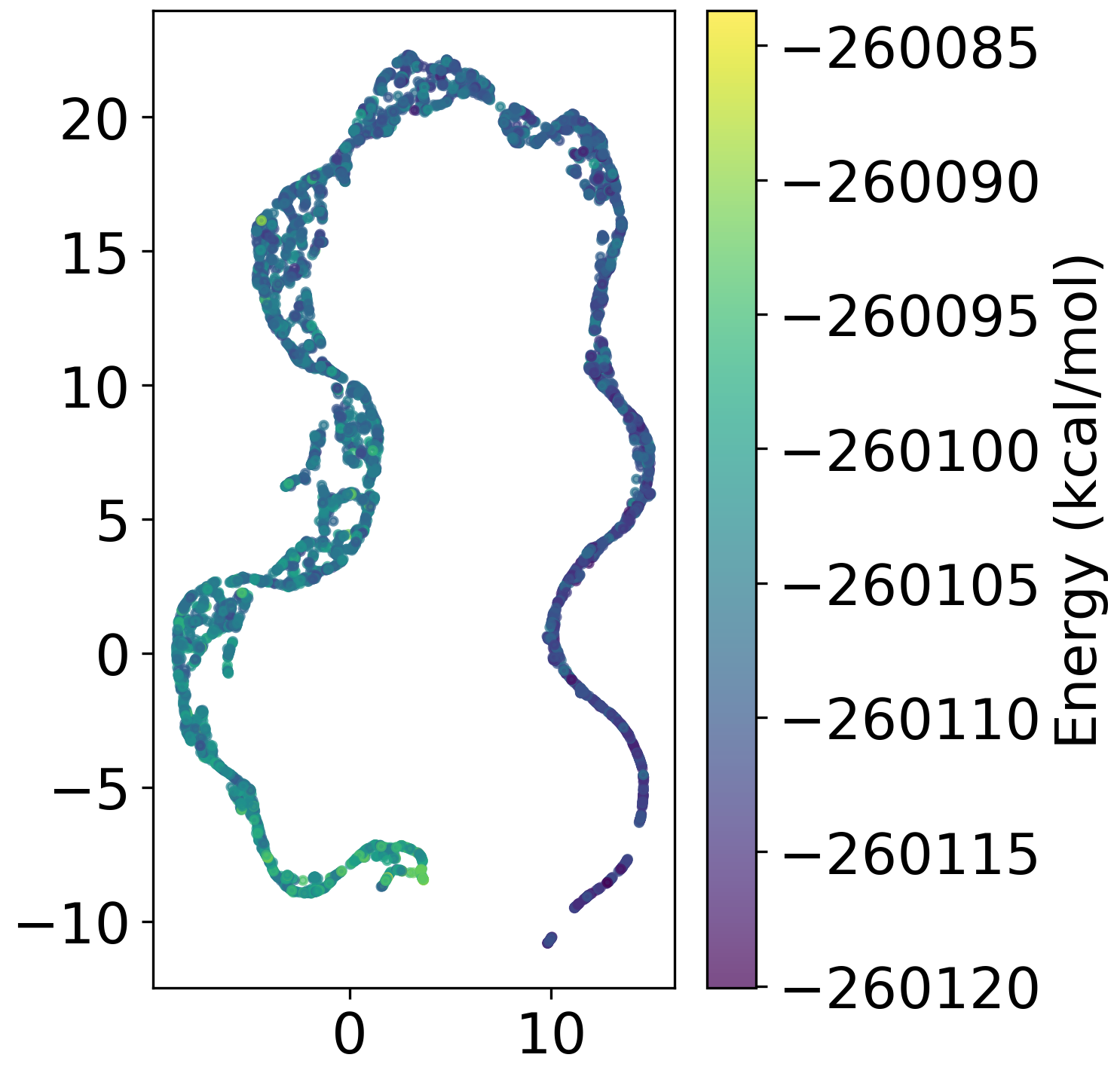} &
        \includegraphics[width=.23\linewidth]{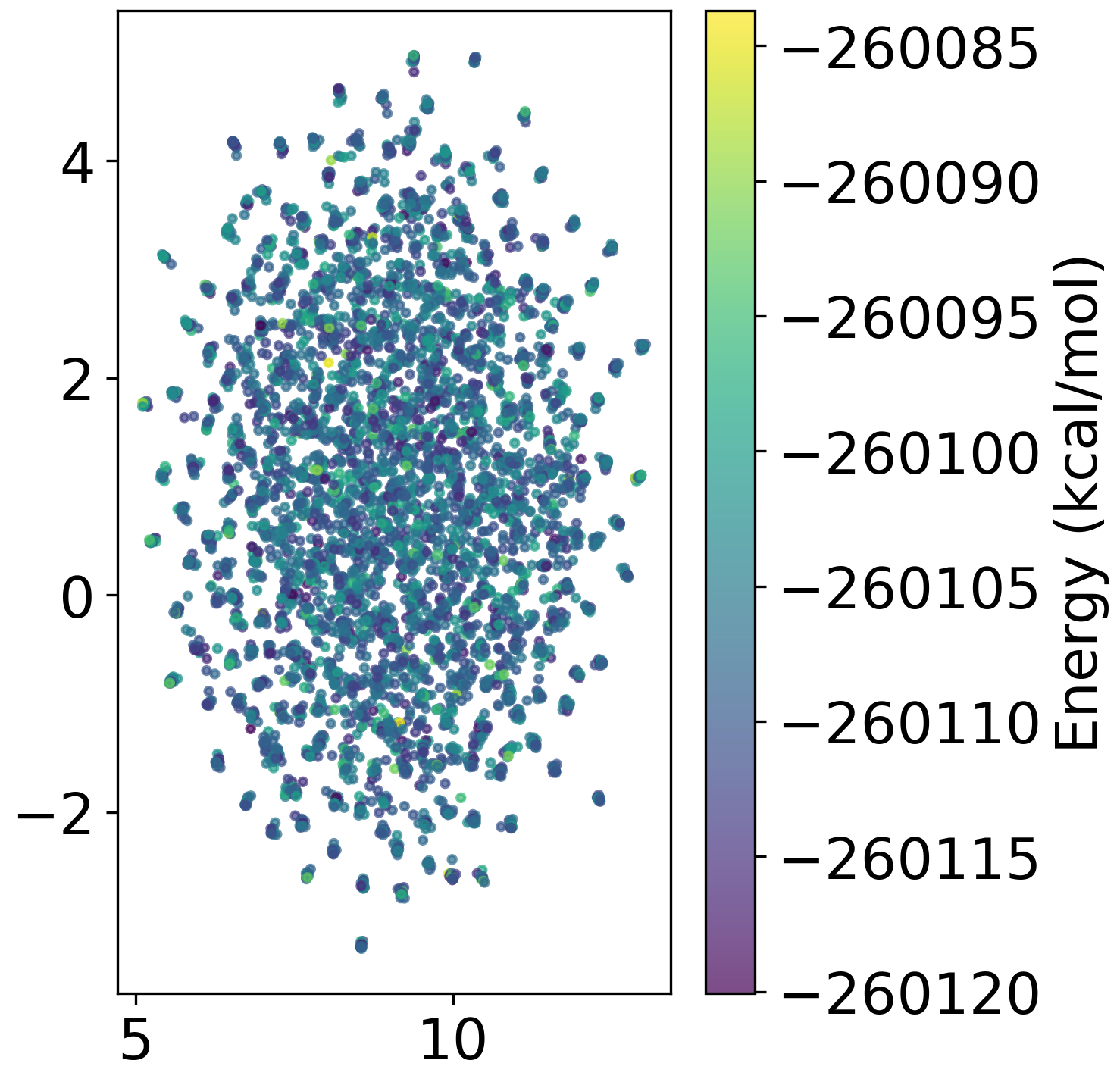} \\
      \end{tabular}
    }
    \caption{MD17 (Uracil), \textbf{100\%} training, \textbf{seed 4}. UMAP; color = energy (kcal/mol). Top/Bottom = Encoder/Head; Columns = \SFull, \SReuse, \SNew, \SScratch.}
    \label{fig:md17-1he}
  \end{subfigure}

  \vspace{0.5em}

  \begin{subfigure}[t]{\textwidth}
    \centering
    \resizebox{\linewidth}{!}{%
      \begin{tabular}{cccc}
        \includegraphics[width=.23\linewidth]{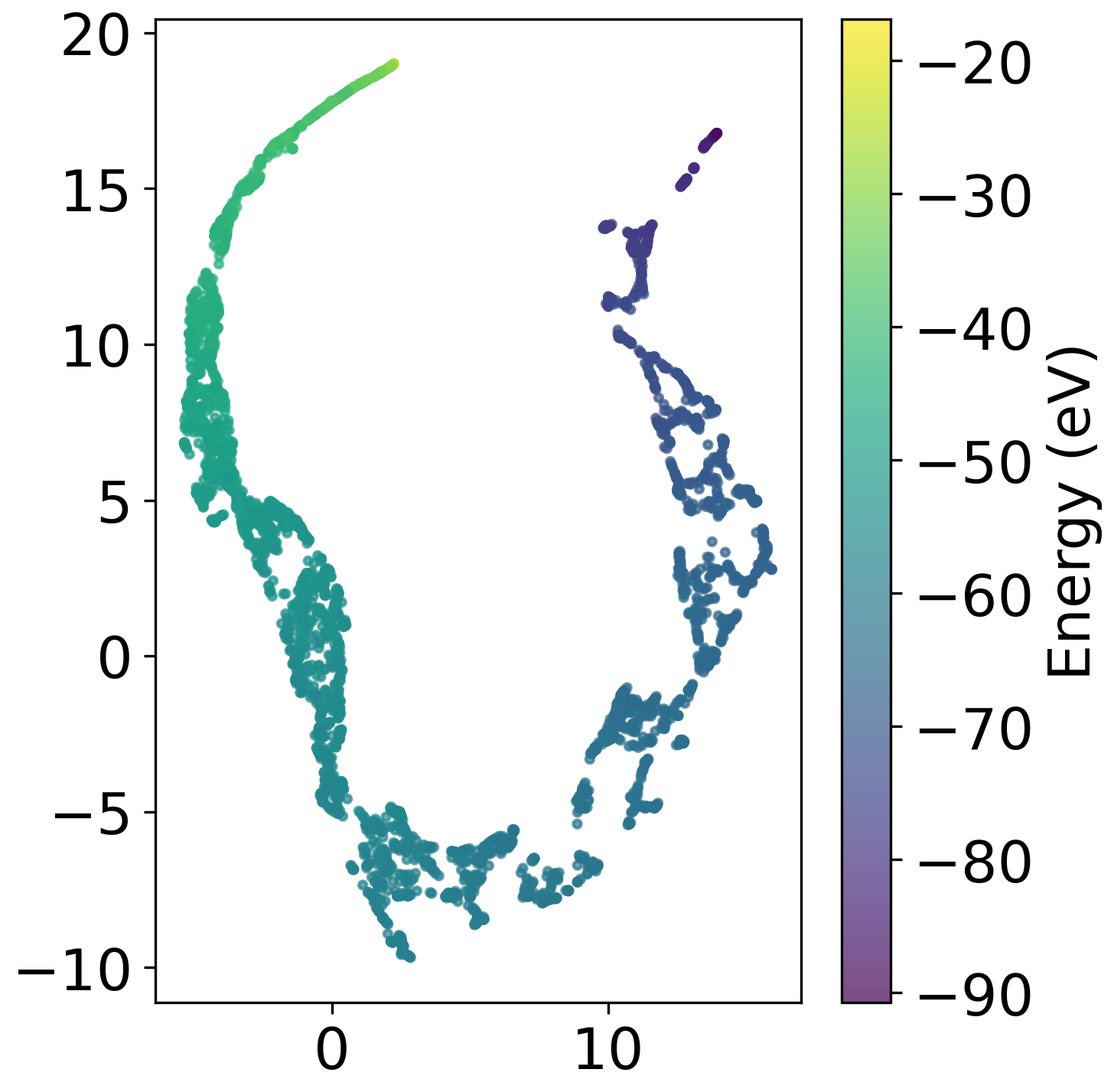} &
        \includegraphics[width=.23\linewidth]{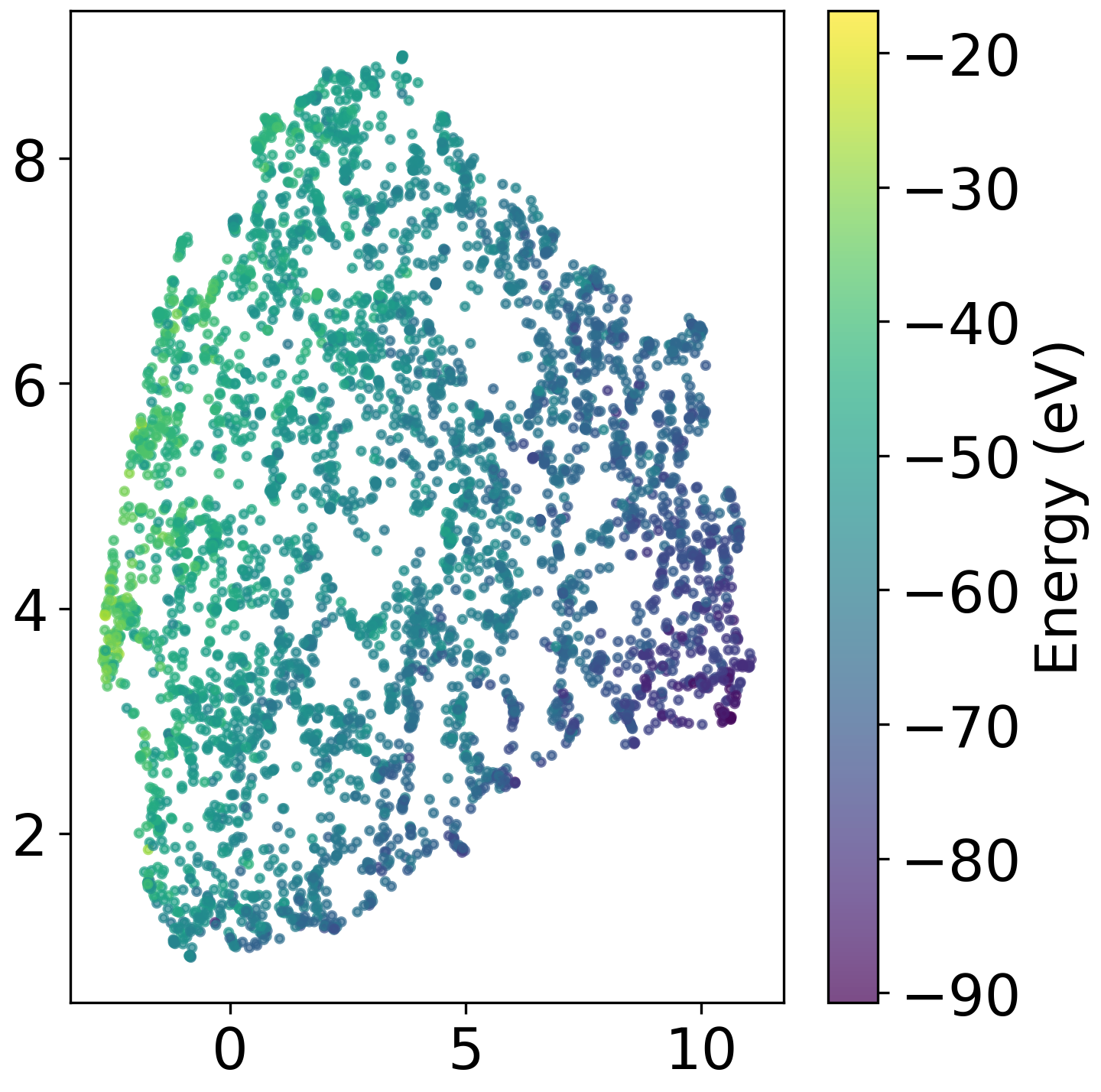} &
        \includegraphics[width=.23\linewidth]{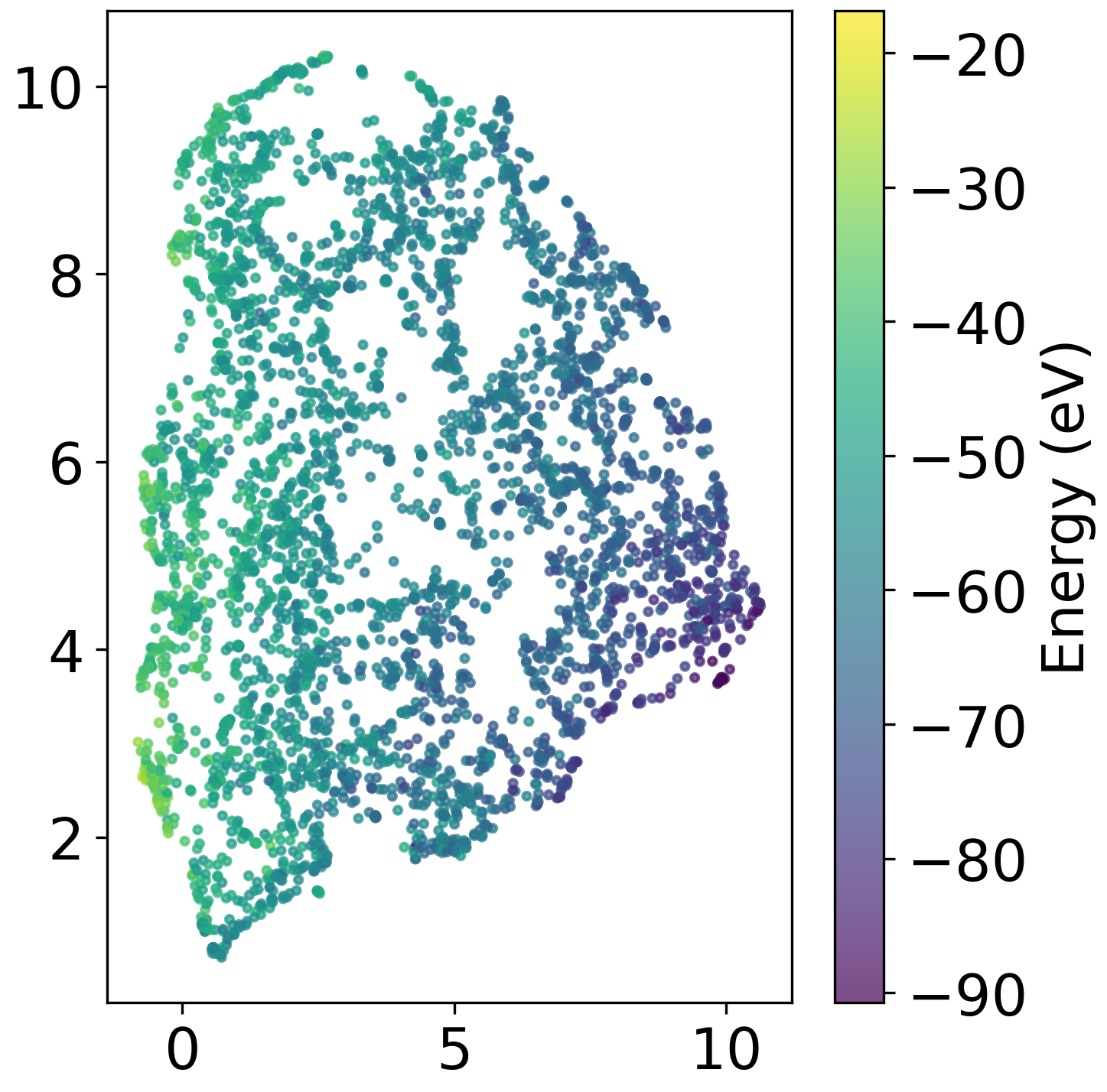} &
        \includegraphics[width=.23\linewidth]{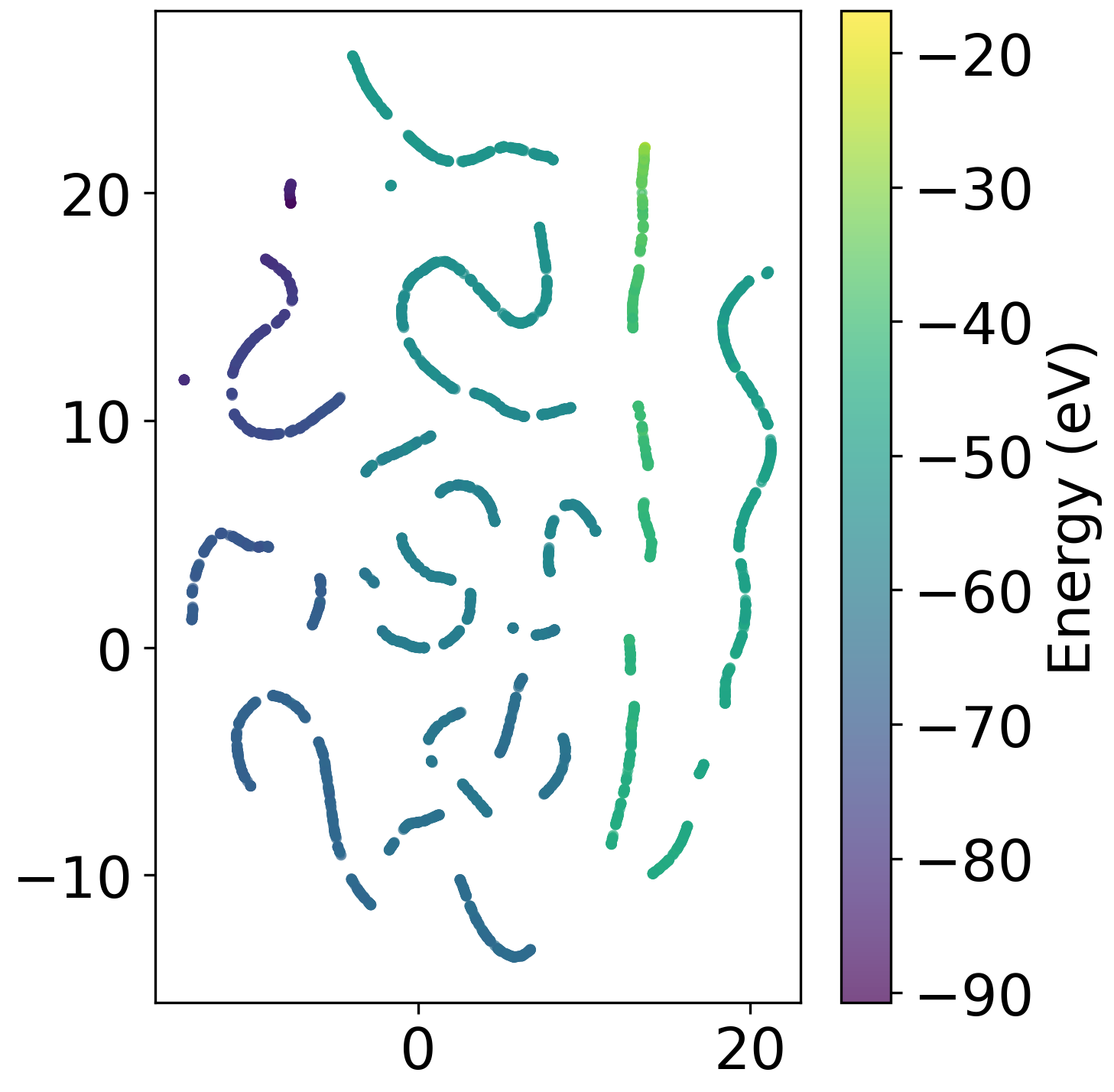} \\
        \includegraphics[width=.23\linewidth]{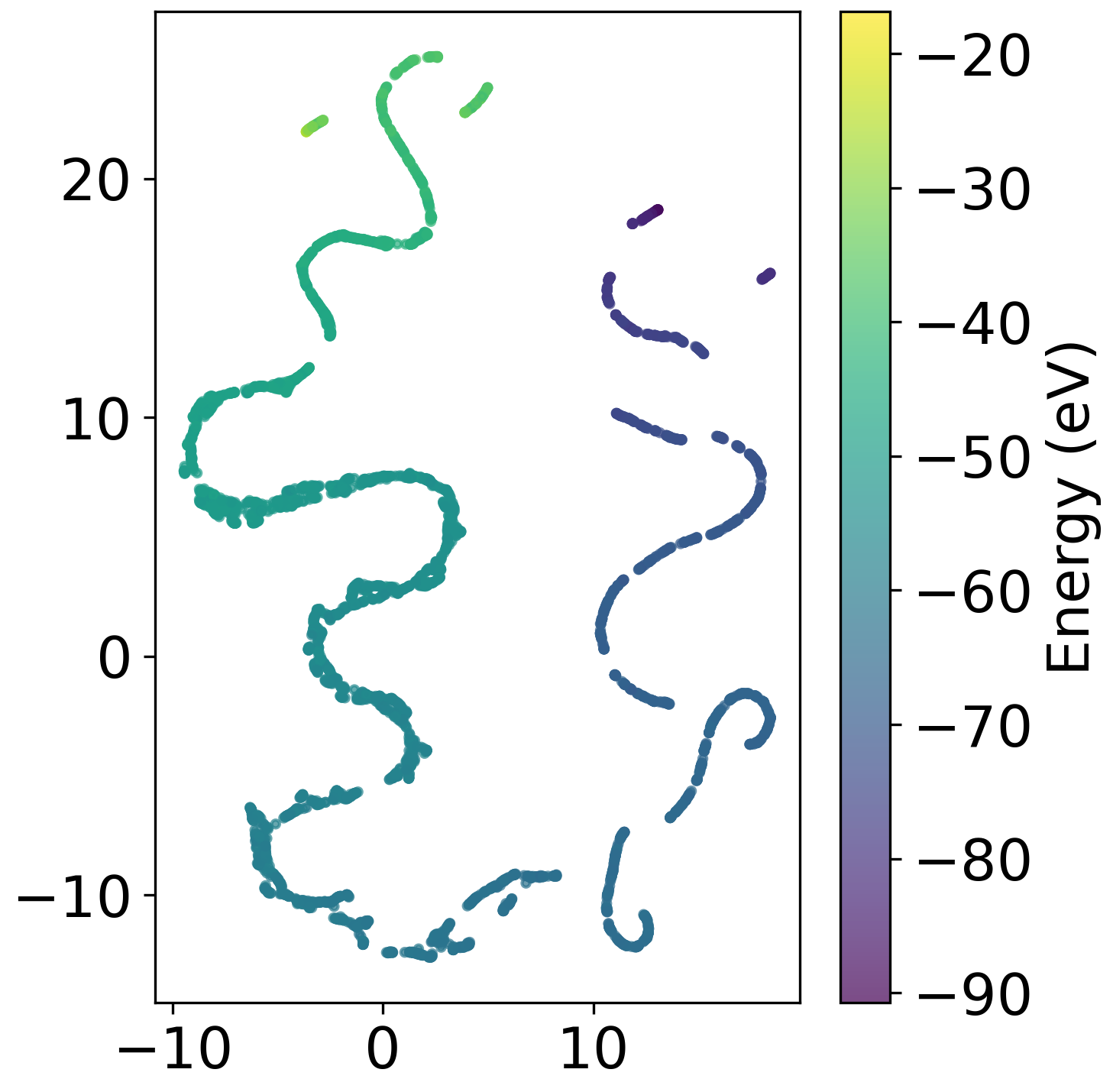} &
        \includegraphics[width=.23\linewidth]{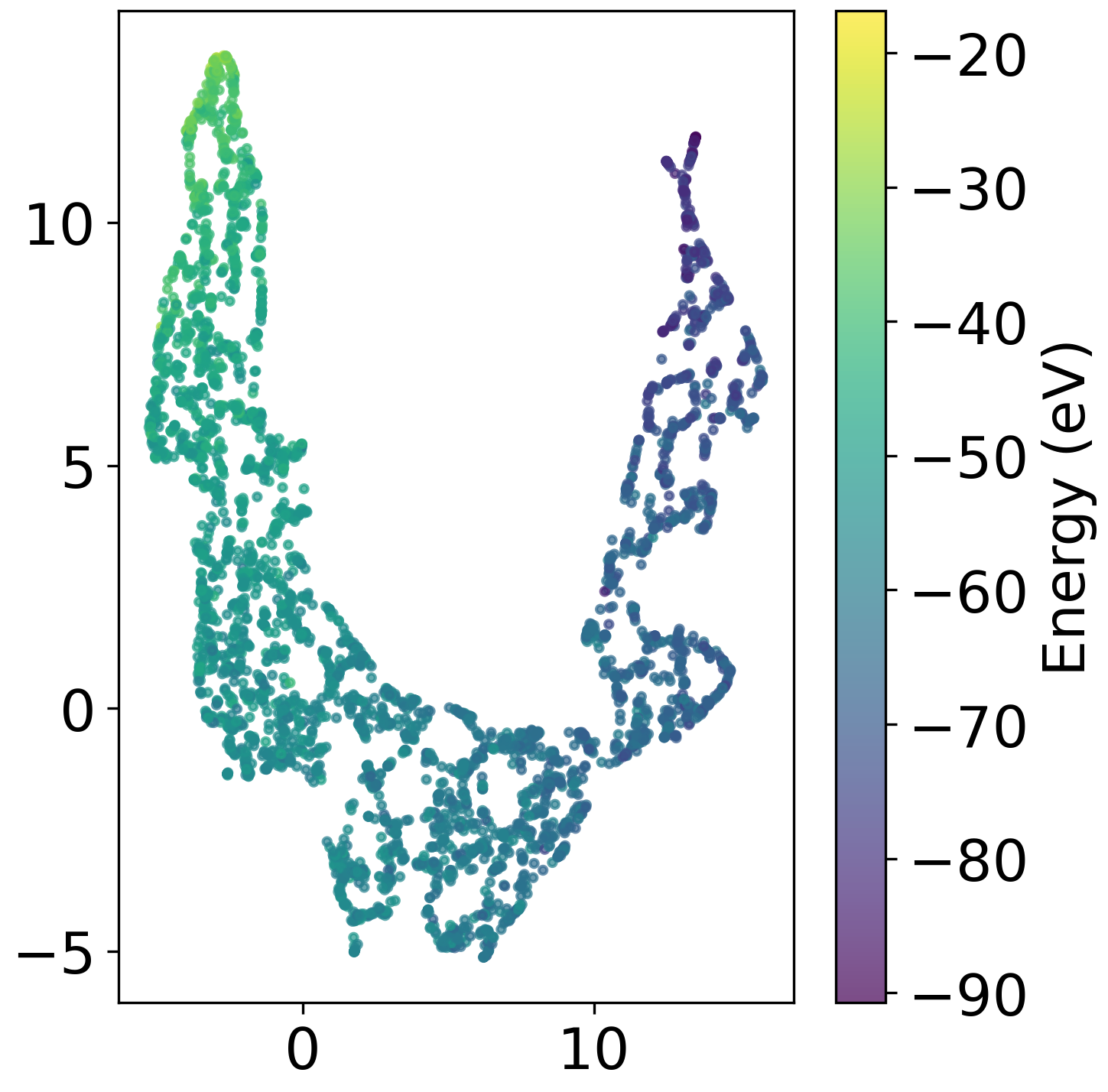} &
        \includegraphics[width=.23\linewidth]{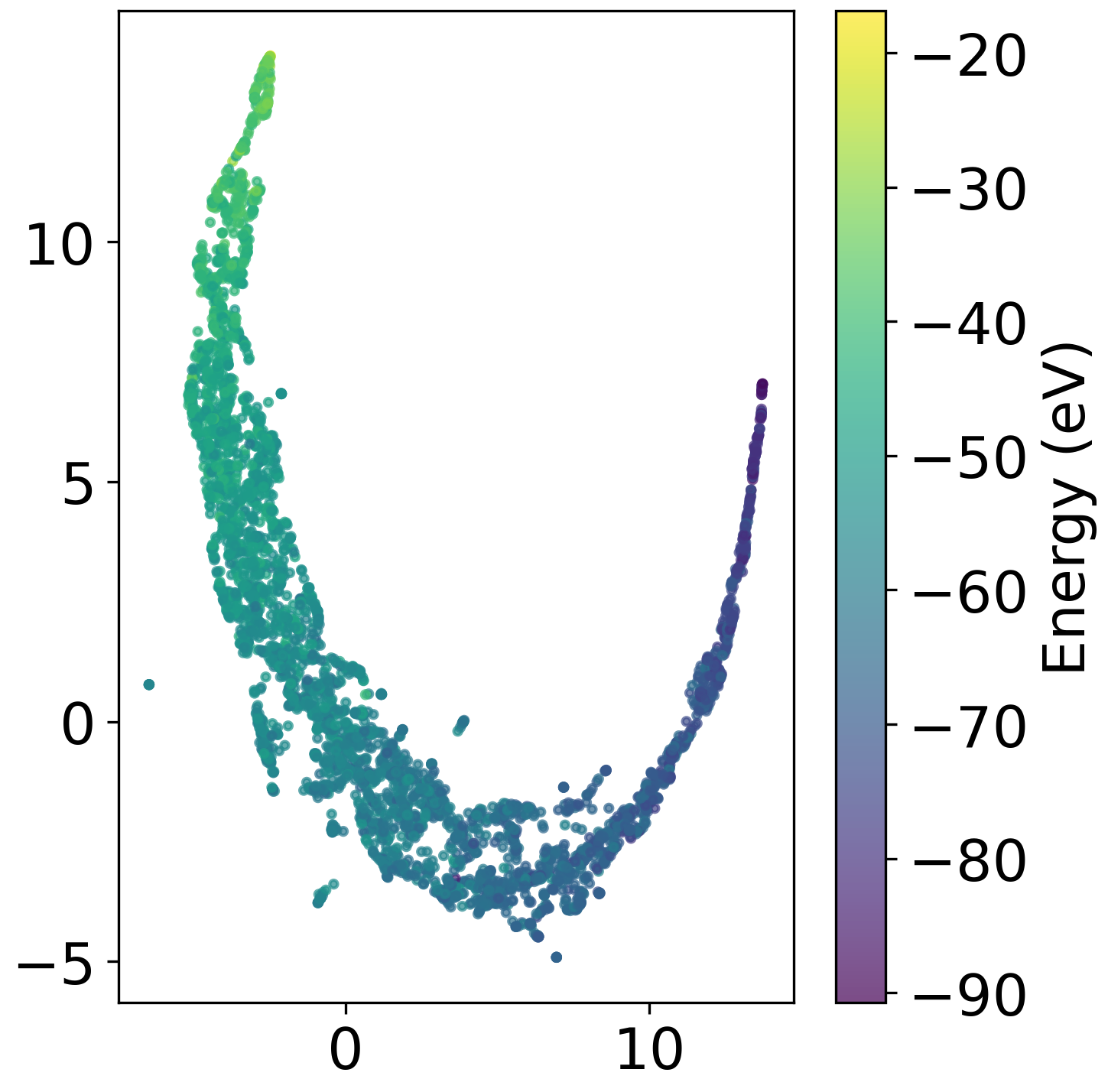} &
        \includegraphics[width=.23\linewidth]{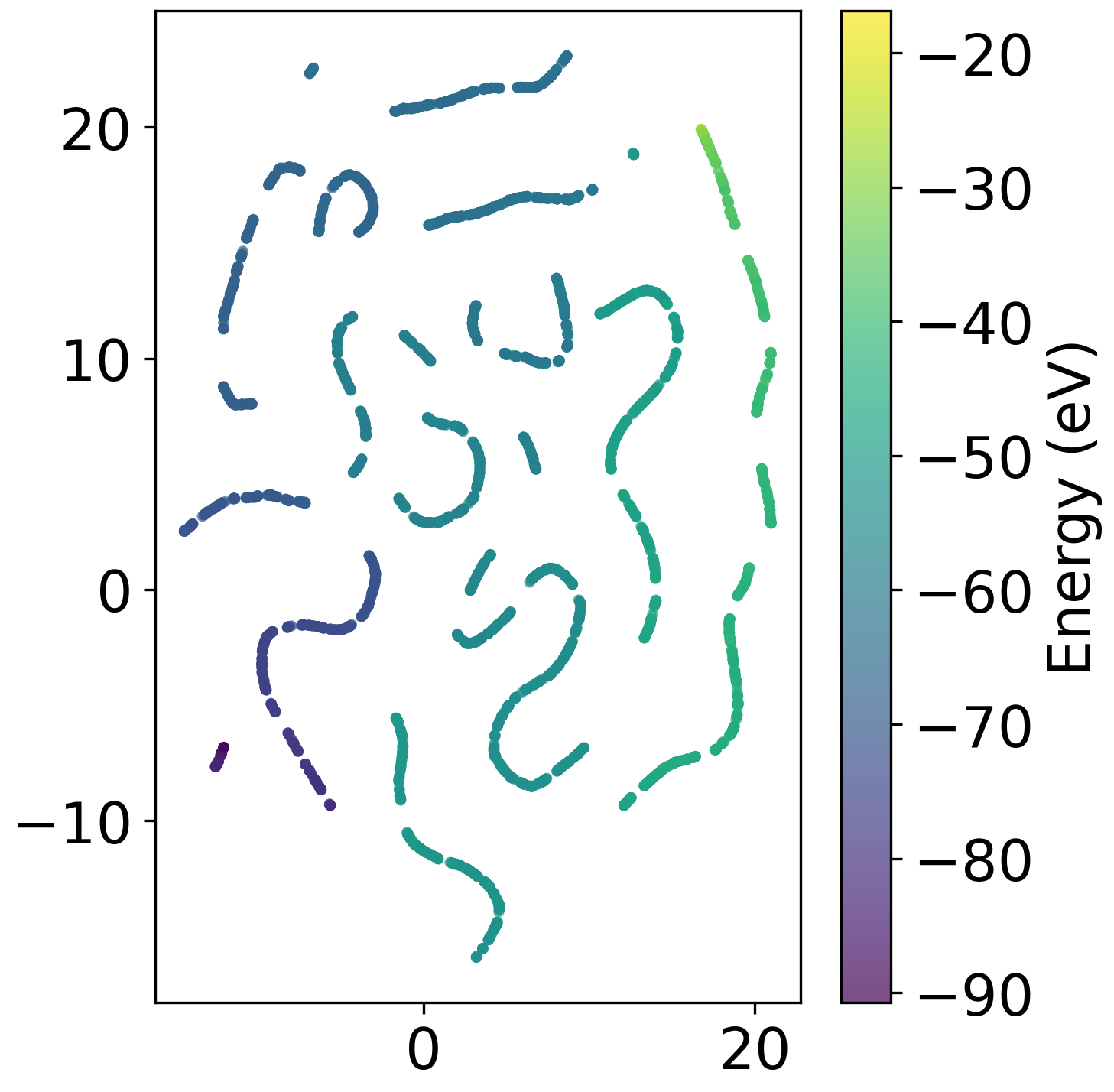} \\
      \end{tabular}
    }
    \caption{Transition1x, \textbf{100\%} training, \textbf{seed 0}. UMAP; color = energy (eV). Top/Bottom = Encoder/Head; Columns = \SFull, \SReuse, \SNew, \SScratch.}
    \label{fig:t1x}
  \end{subfigure}

  \end{minipage}
  \end{adjustbox}

  \caption{UMAP embeddings for encoder and head on MD17 and Transition1x under four GFM2024 fine-tuning regimes. Each block is a 2×4 grid: top = encoder, bottom = head; columns = \SFull, \SReuse, \SNew, \SScratch.}
  \label{fig:mega-embeddings-md17-t1x}
\end{figure}

MD17 (uracil, energy in kcal/mol) exhibits more subtle differences between strategies. FT-Full achieves the highest encoder silhouette score (0.474), compared with Freeze MPNN – Reuse Head (0.264) and Freeze MPNN – New Head (0.253). The Calinski--Harabasz index shows a less consistent ordering (FT-Full: 12 243; Freeze MPNN – Reuse Head:2 308; Freeze MPNN – New Head:15 440), indicating that the clustering metrics do not uniformly favor a single representation. The encoder UMAPs (Figure~\ref{fig:md17-1he}) show FT-Full forming an elongated manifold with smooth energy gradients, while frozen approaches produce overlapping clusters. Head embeddings show similar behavior: FT-Full (0.524) and Freeze MPNN – Reuse Head (0.521) perform comparably, while Freeze MPNN – New Head lags (0.498). FT-Full also achieves the lowest energy smoothness (0.160 kcal/mol, normalized 0.033), indicating superior correspondence between geometry and energy landscape. The head UMAPs (Figure~\ref{fig:md17-1he}) reveal coherent organization across strategies, but with varying gradient smoothness.

Transition1x (energy in eV) shows more pronounced differences among strategies. FT-Full produces structured manifolds in encoder embeddings with organized color gradients (Figure~\ref{fig:t1x}). Quantitatively, FT-Full attains a silhouette score of 0.512, outperforming Freeze MPNN – Reuse Head (0.167) and Freeze MPNN – New Head (0.204), while Scratch-GNN (0.545) remains competitive. The Calinski--Harabasz index follows the same hierarchy (FT-Full: 13 913; SCRATCH: 14 787; Freeze MPNN – Reuse Head: 1 376; Freeze MPNN – New Head: 996), and the Davies--Bouldin index of 0.639 further indicates well-separated FT-Full clusters. Interestingly, Scratch-GNN occasionally forms comparably organized manifolds (Figure~\ref{fig:t1x}), illustrating that distinct embedding structures can still yield strong predictive alignment. In contrast, frozen-backbone methods produce scattered, poorly separated embeddings with high Davies--Bouldin scores (Freeze MPNN – Reuse Head: 1.645; Freeze MPNN – New Head: 1.535), reflecting the difficulty of adapting fixed features to transition-state prediction tasks.

\newpage
\subsubsection{Output Decoding Head Representations}

Across the evaluated GFM2024 datasets, task-head embeddings consistently exhibit greater organization than encoder embeddings, reflecting their specialized role in property prediction. For Transition1x, Scratch-GNN achieves the highest head silhouette score (0.517), closely followed by FT-Full (0.502), while Freeze MPNN – Reuse Head (0.364) and Freeze MPNN – New Head(0.331) trail behind. Encoder spaces are generally more diffuse, consistent with their function as general-purpose feature extractors.

Energy smoothness metrics further clarify the meaning of the color gradients in the UMAP plots. For Transition1x, FT-Full exhibits the smoothest energy transitions (0.606 eV, normalized 0.059), followed by Scratch-GNN (0.668 eV, normalized 0.065). Frozen approaches show far less coherent structure (Freeze MPNN – Reuse Head: 3.956 eV; Freeze MPNN – New Head: 4.211 eV), corresponding to fragmented color distributions. Smooth color transitions indicate that nearby points in embedding space correspond to molecules with similar energies, demonstrating successful alignment between geometry and property. This behavior is most evident in FT-Full and Scratch-GNN for Transition1x and in certain QM9 tasks, where continuous gradients reflect coherent structure–property mappings. In contrast, frozen approaches often exhibit noisy or abrupt transitions, suggesting weaker alignment between embedding geometry and target values. The scattered representations observed in these cases highlight the challenges of adapting fixed pretrained features to new domains.

\section{Discussion} \label{sec:discussion}

Our systematic evaluation provides detailed evidence about fine-tuning behavior within GFM2024, together with targeted validation using GFM2026 and MACE-MP-0. Within the controlled GFM2024 experiments, full fine-tuning generally achieves the strongest predictive performance, while frozen-backbone
approaches often underperform and scratch training remains competitive in selected regimes. The cross-model experiments, however, show that these trends are not universal: performance depends on the pretrained model, adaptation strategy, downstream task, and available training data.

Within GFM2024, different molecular prediction tasks show varying responses to fine-tuning strategies. QM9 and MD17 generally benefit from full fine-tuning, while Transition1x shows more complex patterns, with benefits emerging primarily at higher data fractions. 

Within the controlled GFM2024 study, the largest relative benefits of pretrained initialization often emerge in data-scarce scenarios. QM9 properties show substantial error reductions across low-data regimes, while MD17 shows particularly large gains, with 60--80\% error reduction at low data fractions. Notably, Scratch-GNN collapses to mean prediction on MD17,
while pretrained GFM2024 variants successfully learn meaningful predictions. Transition1x shows more modest and variable benefits, with improvements becoming clearer as additional downstream data are available. These results
show that, within GFM2024, sample-efficiency gains depend strongly on the downstream task and its relationship to the pretrained representation.

The GFM2024 results obtained using all the downstream task data available for fine-tuning reveal distinct patterns of transfer learning effectiveness across molecular domains. For QM9 quantum properties, FT-Full generally outperforms Scratch-GNN, with frozen approaches performing poorly. This suggests that quantum mechanical properties may benefit from backbone adaptation to effectively leverage pretrained chemical knowledge. For MD17 molecular dynamics, Frozen-Reuse substantially outperforms Scratch-GNN, although it remains less accurate than FT-Full, indicating that pretrained geometric representations provide useful transfer even without full backbone adaptation. For Transition1x reaction properties, FT-Full and Scratch-GNN perform similarly, while frozen approaches underperform, suggesting variable transfer learning benefits for transition state prediction tasks. These domain-specific patterns show that, within GFM2024, transfer effectiveness depends strongly on the relationship between pretrained representations and downstream task requirements. Understanding these patterns will provide a clear context when interpreting performance in low data scenarios, where transfer learning benefits are expected to be most evident.

\editstart
The targeted cross-model experiments further show that the trends observed within GFM2024 do not define a universal ranking across pretrained atomistic models. GFM2024 achieves the lowest MAE on the selected QM9 properties, including atomization energy, whereas GFM2026 and MACE-MP-0 achieve substantially lower error on MD17. On Transition1x, MACE-MP-0 with full fine-tuning provides the strongest performance. The adaptation strategy is also task-dependent: MACE-MP-0 LoRA achieves the best MD17 result at 100\% training data, but full fine-tuning performs better for the selected QM9 properties and Transition1x. Similarly, retaining the pretrained GFM2026 decoder improves MD17 and atomization-energy prediction but not QM9 dipole moment. Together, these results indicate that pretrained architecture, pretraining configuration, downstream property, and adaptation strategy all influence transfer effectiveness.
\editstop

Within GFM2024, sample-efficiency gains are generally larger for downstream configurations that are more closely aligned with the pretraining regime. QM9 and MD17 show substantial benefits at low data fractions, whereas Transition1x shows more limited benefits in the most data-constrained regimes, with stronger gains emerging as additional downstream data become available.
These sample-efficiency advantages are relevant to scientific machine-learning settings in which labeled molecular data are expensive to generate. Achieving useful predictive performance with less downstream training data can reduce the computational or experimental burden associated with adapting pretrained models to specialized molecular tasks.

The GFM2024 convergence analysis provides insight into why the controlled fine-tuning strategies exhibit distinct performance characteristics. Frozen backbone strategies converge faster because they optimize over a dramatically reduced parameter space—only the task head weights are trainable while the backbone remains fixed. This restricted optimization problem has fewer degrees of freedom, creating a simpler loss landscape that gradient descent can navigate more quickly. However, this computational advantage comes at a fundamental cost: the reduced parameter space severely constrains the set of reachable solutions. When the frozen pretrained features do not align well with the target task, the optimal solution within the restricted parameter space may be far from the global optimum in the full parameter space. The frozen backbone cannot adapt its representations to capture task-specific patterns, forcing the task head to compensate with suboptimal linear combinations of misaligned features. This explains why frozen approaches converge quickly yet achieve poor final performance—they efficiently find the best solution within a fundamentally limited solution space. Full fine-tuning, conversely, must optimize over the entire parameter space (backbone plus task head), requiring more epochs to converge due to the higher-dimensional optimization landscape and the need to coordinate updates across many interdependent parameters. Yet this broader search space enables the model to adapt pretrained representations to task-specific requirements, ultimately reaching superior solutions. The slower convergence reflects genuine learning: the backbone gradually refines its features to better support the downstream task while the task head simultaneously learns appropriate mappings from these evolving representations. Scratch training exhibits the slowest convergence because it must both discover useful feature representations and learn task mappings simultaneously, with no initialization guidance. The contrast between frozen (fast but poor), full fine-tuning (moderate speed, best performance), and scratch (slow but eventually competitive) illustrates the trade-off between optimization efficiency and solution quality within the controlled GFM2024 experiments.

The GFM2024 representation analysis provides complementary insight into the effectiveness of transfer learning. Full fine-tuning often creates well-structured molecular embeddings with organized energy gradients, indicating successful integration of pretrained chemical knowledge with downstream task requirements. Full fine-tuning excels for complex conformational (Transition1x) and thermochemical (QM9 property 7) tasks, producing the most coherent manifolds and lowest energy smoothness values.
Interestingly, frozen-backbone strategies can retain organized encoder representations even when their predictive accuracy remains limited, as observed for QM9 dipole moment prediction. These findings indicate that high-quality representations can arise from distinct embedding geometries and that predictive success does not always correspond to a single form of organization. Quantitative metrics consistently validate qualitative UMAP observations: high silhouette scores correspond to visually distinct clusters, low Davies--Bouldin indices align with strong separation, and low energy-smoothness values coincide with smooth color gradients.
Our analysis suggests that frozen approaches prevent essential co-adaptation between backbone representations and task heads, creating representational misalignment that limits predictive capability. Even when task heads learn reasonable mappings, they operate on fixed features that cannot fully capture the structure-property relationships required for accurate molecular prediction.

\section{Conclusions and Future Directions}
\label{sec:conclusions}

This work provides guidance for the adaptation of molecular GFMs to downstream property prediction tasks. Within the controlled GFM2024 study, full fine-tuning generally provides the strongest predictive performance and substantial sample-efficiency gains, while frozen-backbone approaches are less effective for many of the evaluated tasks. However, the targeted cross-model validation with GFM2026 and MACE-MP-0 shows that these trends are not universal across pretrained atomistic models.
For practitioners adapting pretrained molecular models to new tasks, our results suggest that the pretrained model and adaptation strategy should be selected jointly with the downstream task and available training data. GFM2024 achieves the lowest MAE on the selected QM9 properties, including atomization energy, whereas GFM2026 and MACE-MP-0 achieve substantially lower error on MD17, and MACE-MP-0 provides the strongest performance on Transition1x. Parameter-efficient adaptation is similarly task-dependent: LoRA performs particularly well for MACE-MP-0 on MD17, while full fine-tuning performs better for the selected QM9 properties and Transition1x. Within GFM2024, sample-efficiency gains are generally strongest in data-constrained regimes and vary with the relationship between the downstream task and the pretraining regime.

Although the controlled analysis focuses on GFM2024, our targeted cross-model validation includes GFM2026 and MACE-MP-0. Several dimensions of a fully comprehensive evaluation remain outside the scope of this revision. First, we do not evaluate weight-based (e.g., WiSE-FT, L$^2$-SP) or representation-based fine-tuning mechanisms; our parameter-efficient comparison is limited to LoRA for MACE-MP-0. Second, none of the three pretrained models evaluated here support in-context property prediction without gradient-based fine-tuning, so an in-context-learning comparison across models was not possible with the pretrained models currently available to us. Third, a controlled parameter-scale sweep analogous to the 1B--70B range common in large language model studies was not feasible within our current computational allocation, as it would require pretraining multiple GFM checkpoints from scratch rather than fine-tuning existing ones. In terms of parameter count, GFM2024 contains 9{,}643{,}257 trainable parameters, while GFM2026 contains approximately 12.1M parameters~\cite{lupopasini2026exascale}. Both are substantially smaller than the parameter counts typical of large language model scaling studies, and a systematic evaluation across model scales analogous to that literature remains an important direction for future work. Fourth, we do not evaluate parameter-efficient methods developed after LoRA (e.g., DoRA, VeRA). Fifth, our evaluation is limited to selected atomistic molecular regimes (QM9, MD17, and Transition1x); we do not evaluate macromolecules such as proteins or polymers, assay-based bioactivity tasks such as ChEMBL, or broader biology-domain targets. Addressing these dimensions is an important direction for future work.

Moreover, the sample efficiency gains observed in this study motivate future integration of fine-tuned GFMs into active-learning and autonomous-discovery workflows. Pretrained models could serve as surrogate predictors while new downstream data are acquired iteratively, potentially reducing the amount of labeled data required for specialized molecular prediction tasks. Future work should investigate whether the task-dependent adaptation trends identified here persist in such closed-loop settings and across broader chemical and materials domains.

\section{Acknowledgements}
L.~U and M.~L.~P. thank Dr. Richard Messerly for the valuable feedback provided during the drafting of the manuscript. 
This work is supported by the U.S. Department of Energy, Office of Science, Office of Advanced Scientific Computing Research and Office of Basic Energy Sciences, Scientific Discovery through Advanced Computing (SciDAC) program under the FORUM-AI project.
This research used resources of the Oak Ridge Leadership Computing Facility, which is supported by the Office of Science of the U.S. Department of Energy under Contract No. DE-AC05-00OR22725, under ASCR Leadership Computing Challenge (ALCC) award LRN070. In addition, this research also used resources of the National Energy Research Scientific Computing Center (NERSC), a Department of Energy User Facility using NERSC award ASCR-ERCAP 0034735.

\clearpage      

\bibliographystyle{ACM-Reference-Format}
\bibliography{references}
\clearpage
\appendix
\section{Additional Results}

\begin{table}[H]
\centering
\caption{QM9 Results (100\% training data, mean $\pm$ sd over 5 seeds)}
\label{tab:qm9_results}
\begin{scriptsize}
\setlength{\tabcolsep}{1pt}
\begin{tabular}{@{}rlrrr@{\hspace{8pt}}rlrrr@{}}
\toprule
\multicolumn{5}{c}{Properties 0-5} & \multicolumn{5}{c}{Properties 6-11} \\
\cmidrule(lr){1-5} \cmidrule(lr){6-10}
Prop & Method & MAE & RMSE & $R^2$ & Prop & Method & MAE & RMSE & $R^2$ \\
\midrule

\multicolumn{5}{l}{\textbf{$\mu$ (dipole moment)}} & \multicolumn{5}{l}{\textbf{ZPVE}}\\
$\mu$ & \textbf{FT-Full}        & \textbf{0.077 $\pm$ 0.009} & \textbf{0.127 $\pm$ 0.015} & \textbf{0.9926 $\pm$ 0.0018} & ZPVE & \textbf{FT-Full}        & \textbf{0.0002 $\pm$ 0.0001} & \textbf{0.0003 $\pm$ 0.0002} & \textbf{0.9998 $\pm$ 0.0006} \\
$\mu$ & Freeze MPNN – Reuse Head       & 0.964 $\pm$ 0.016 & 1.299 $\pm$ 0.019 & 0.2382 $\pm$ 0.0224 & ZPVE & Freeze MPNN – Reuse Head       & 0.0050 $\pm$ 0.0003 & 0.0069 $\pm$ 0.0004 & 0.8108 $\pm$ 0.0191 \\
$\mu$ & Freeze MPNN – New Head& 0.958 $\pm$ 0.020 & 1.292 $\pm$ 0.023 & 0.2454 $\pm$ 0.0269 & ZPVE & Freeze MPNN – New Head & 0.0051 $\pm$ 0.0004 & 0.0068 $\pm$ 0.0004 & 0.8054 $\pm$ 0.0252 \\
$\mu$ & Scratch-GNN     & 0.142 $\pm$ 0.038 & 0.223 $\pm$ 0.070 & 0.9758 $\pm$ 0.0160 & ZPVE & Scratch-GNN     & 0.0002 $\pm$ 0.0000 & 0.0003 $\pm$ 0.0001 & 0.9997 $\pm$ 0.0001 \\[1pt]

\multicolumn{5}{l}{\textbf{$\alpha$ (polarizability)}} & \multicolumn{5}{l}{\textbf{$U_0$ (internal energy 0K)}}\\
$\alpha$ & \textbf{FT-Full}        & \textbf{0.141 $\pm$ 0.008} & \textbf{0.248 $\pm$ 0.011} & \textbf{0.9991 $\pm$ 0.0001} & $U_0$ & \textbf{FT-Full}        & \textbf{0.415 $\pm$ 0.398} & \textbf{1.164 $\pm$ 0.850} & \textbf{0.9999 $\pm$ 0.0000} \\
$\alpha$ & Freeze MPNN – Reuse Head       & 4.600 $\pm$ 0.018 & 6.323 $\pm$ 0.024 & 0.3949 $\pm$ 0.0047 & $U_0$ & Freeze MPNN – Reuse Head       & 45.9 $\pm$ 0.2    & 61.9 $\pm$ 0.2    & 0.8104 $\pm$ 0.0024 \\
$\alpha$ & Freeze MPNN – New Head & 4.598 $\pm$ 0.084 & 6.331 $\pm$ 0.119 & 0.3934 $\pm$ 0.0231 & $U_0$ & Freeze MPNN – New Head & 45.6 $\pm$ 0.6    & 62.6 $\pm$ 0.9    & 0.8085 $\pm$ 0.0060 \\
$\alpha$ & Scratch-GNN     & 0.201 $\pm$ 0.043 & 0.315 $\pm$ 0.062 & 0.9985 $\pm$ 0.0005 & $U_0$ & Scratch-GNN     & 0.193 $\pm$ 0.029 & 1.483 $\pm$ 0.310 & 0.9999 $\pm$ 0.0000 \\[1pt]

\multicolumn{5}{l}{\textbf{$\epsilon_{\text{HOMO}}$}} & \multicolumn{5}{l}{\textbf{$U$ (internal energy 298K)}}\\
$\epsilon_{\text{HOMO}}$ & \textbf{FT-Full}        & \textbf{0.0035 $\pm$ 0.0003} & \textbf{0.0105 $\pm$ 0.0010} & \textbf{0.9857 $\pm$ 0.0027} & $U$ & \textbf{FT-Full}        & \textbf{0.266 $\pm$ 0.283} & \textbf{0.700 $\pm$ 0.487} & \textbf{1.0000 $\pm$ 0.0000} \\
$\epsilon_{\text{HOMO}}$ & Freeze MPNN – Reuse Head       & 0.0375 $\pm$ 0.0006 & 0.0598 $\pm$ 0.0010 & 0.5388 $\pm$ 0.0148 & $U$ & Freeze MPNN – Reuse Head       & 45.8 $\pm$ 0.3    & 61.7 $\pm$ 0.3    & 0.8111 $\pm$ 0.0019 \\
$\epsilon_{\text{HOMO}}$ & Freeze MPNN – New Head & 0.0464 $\pm$ 0.0123 & 0.0691 $\pm$ 0.0129 & 0.3671 $\pm$ 0.2369 & $U$ & Freeze MPNN – New Head      & 45.0 $\pm$ 0.3    & 61.2 $\pm$ 0.8    & 0.8149 $\pm$ 0.0061 \\
$\epsilon_{\text{HOMO}}$ & Scratch-GNN     & 0.0041 $\pm$ 0.0009 & 0.0075 $\pm$ 0.0021 & 0.9922 $\pm$ 0.0037 & $U$ & Scratch-GNN     & 0.155 $\pm$ 0.033 & 0.948 $\pm$ 0.419 & 0.9999 $\pm$ 0.0000 \\[1pt]

\multicolumn{5}{l}{\textbf{$\epsilon_{\text{LUMO}}$}} & \multicolumn{5}{l}{\textbf{$H$ (enthalpy 298K)}}\\
$\epsilon_{\text{LUMO}}$ & \textbf{FT-Full}        & \textbf{0.0046 $\pm$ 0.0037} & \textbf{0.0075 $\pm$ 0.0054} & \textbf{0.9861 $\pm$ 0.0198} & $H$ & \textbf{FT-Full}        & \textbf{0.700 $\pm$ 0.763} & \textbf{1.660 $\pm$ 1.659} & \textbf{0.9998 $\pm$ 0.0003} \\
$\epsilon_{\text{LUMO}}$ & Freeze MPNN – Reuse Head       & 0.0413 $\pm$ 0.0009 & 0.0543 $\pm$ 0.0009 & 0.4788 $\pm$ 0.0171 & $H$ & Freeze MPNN – Reuse Head       & 45.9 $\pm$ 0.4    & 61.9 $\pm$ 0.5    & 0.8096 $\pm$ 0.0029 \\
$\epsilon_{\text{LUMO}}$ & Freeze MPNN – New Head & 0.0408 $\pm$ 0.0008 & 0.0540 $\pm$ 0.0007 & 0.4859 $\pm$ 0.0132 & $H$ & Freeze MPNN – New Head & 45.2 $\pm$ 0.8    & 61.8 $\pm$ 1.3    & 0.8104 $\pm$ 0.0079 \\
$\epsilon_{\text{LUMO}}$ & Scratch-GNN     & 0.0050 $\pm$ 0.0037 & 0.0075 $\pm$ 0.0054 & 0.9859 $\pm$ 0.0202 & $H$ & Scratch-GNN     & 0.651 $\pm$ 0.957 & 2.227 $\pm$ 1.540 & 0.9997 $\pm$ 0.0005 \\[1pt]

\multicolumn{5}{l}{\textbf{$\Delta\epsilon$ (HOMO-LUMO gap)}} & \multicolumn{5}{l}{\textbf{$G$ (free energy 298K)}}\\
$\Delta\epsilon$ & \textbf{FT-Full}        & \textbf{0.0058 $\pm$ 0.0020} & \textbf{0.0124 $\pm$ 0.0063} & \textbf{0.9663 $\pm$ 0.0289} & $G$ & \textbf{FT-Full}        & \textbf{0.112 $\pm$ 0.089} & \textbf{0.433 $\pm$ 0.332} & \textbf{1.0000 $\pm$ 0.0000} \\
$\Delta\epsilon$ & Freeze MPNN – Reuse Head       & 0.0473 $\pm$ 0.0003 & 0.0678 $\pm$ 0.0004 & 0.1445 $\pm$ 0.0089 & $G$ & Freeze MPNN – Reuse Head       & 45.9 $\pm$ 0.4    & 61.9 $\pm$ 0.5    & 0.8097 $\pm$ 0.0032 \\
$\Delta\epsilon$ & Freeze MPNN – New Head & 0.0469 $\pm$ 0.0001 & 0.0672 $\pm$ 0.0009 & 0.1574 $\pm$ 0.0141 & $G$ & Freeze MPNN – New Head & 45.5 $\pm$ 0.8    & 62.1 $\pm$ 1.2    & 0.8086 $\pm$ 0.0077 \\
$\Delta\epsilon$ & Scratch-GNN     & 0.0062 $\pm$ 0.0017 & 0.0101 $\pm$ 0.0034 & 0.9793 $\pm$ 0.0125 & $G$ & Scratch-GNN     & 0.200 $\pm$ 0.034 & 1.475 $\pm$ 0.294 & 0.9999 $\pm$ 0.0000 \\[1pt]

\multicolumn{5}{l}{\textbf{$\langle R^2 \rangle$ (spatial extent)}} & \multicolumn{5}{l}{\textbf{$c_v$ (heat capacity)}}\\
$\langle R^2 \rangle$ & \textbf{FT-Full}        & \textbf{3.026 $\pm$ 2.475} & \textbf{8.306 $\pm$ 8.018} & \textbf{0.9985 $\pm$ 0.0023} & $c_v$ & \textbf{FT-Full}        & \textbf{0.0527 $\pm$ 0.0126} & \textbf{0.0792 $\pm$ 0.0183} & \textbf{0.9996 $\pm$ 0.0002} \\
$\langle R^2 \rangle$ & Freeze MPNN – Reuse Head       & 139.9 $\pm$ 0.5   & 194.7 $\pm$ 0.6   & 0.5199 $\pm$ 0.0029 & $c_v$ & Freeze MPNN – Reuse Head       & 1.996 $\pm$ 0.018  & 2.677 $\pm$ 0.012  & 0.5655 $\pm$ 0.0037 \\
$\langle R^2 \rangle$ & Freeze MPNN – New Head & 139.7 $\pm$ 4.0   & 194.7 $\pm$ 5.1   & 0.5195 $\pm$ 0.0281 & $c_v$ & Freeze MPNN – New Head & 1.976 $\pm$ 0.014  & 2.655 $\pm$ 0.004  & 0.5725 $\pm$ 0.0014 \\
$\langle R^2 \rangle$ & Scratch-GNN     & 2.174 $\pm$ 0.586 & 4.622 $\pm$ 1.280 & 0.9995 $\pm$ 0.0002 & $c_v$ & Scratch-GNN     & 0.1005 $\pm$ 0.0205 & 0.1410 $\pm$ 0.0270 & 0.9988 $\pm$ 0.0005 \\

\bottomrule
\end{tabular}
\end{scriptsize}
\end{table}

\begin{table}[H]
\centering
\caption{QM9 results by property and training fraction (single seed). Columns show MAE, RMSE, and $R^2$ for each fraction.}
\label{tab:qm9_all_methods_seed_multicol}

\setlength{\tabcolsep}{1pt}
\resizebox{0.85\textwidth}{!}{%
\begin{tabular}{@{}rl*{5}{ccc}@{}}
\toprule
 & & \multicolumn{3}{c}{\textbf{1\%}} & \multicolumn{3}{c}{\textbf{5\%}} & \multicolumn{3}{c}{\textbf{10\%}} & \multicolumn{3}{c}{\textbf{25\%}} & \multicolumn{3}{c}{\textbf{50\%}} \\
\cmidrule(lr){3-5}\cmidrule(lr){6-8}\cmidrule(lr){9-11}\cmidrule(lr){12-14}\cmidrule(lr){15-17}
\textbf{Prop} & \textbf{Method} & \textbf{MAE} & \textbf{RMSE} & $\mathbf{R^2}$ & \textbf{MAE} & \textbf{RMSE} & $\mathbf{R^2}$ & \textbf{MAE} & \textbf{RMSE} & $\mathbf{R^2}$ & \textbf{MAE} & \textbf{RMSE} & $\mathbf{R^2}$ & \textbf{MAE} & \textbf{RMSE} & $\mathbf{R^2}$ \\
\midrule
\multicolumn{17}{l}{\textbf{Properties 0--5:} $\mu$, $\alpha$, $\epsilon_{\text{HOMO}}$, $\epsilon_{\text{LUMO}}$, $\Delta\epsilon$, $\langle R^2\rangle$} \\
\midrule
$\mu$ & FT-Full              & \textbf{.75} & \textbf{1.06} & \textbf{.493} & \textbf{.38} & \textbf{.59} & \textbf{.845} & \textbf{.24} & \textbf{.37} & \textbf{.938} & \textbf{.14} & \textbf{.22} & \textbf{.978} & \textbf{.11} & \textbf{.18} & \textbf{.986} \\
$\mu$ & Scratch-GNN          & .92 & 1.24 & .302 & .72 & 1.01 & .544 & .74 & 1.06 & .494 & .24 & .38 & .934 & .22 & .32 & .953 \\
$\mu$ & Freeze MPNN -- Reuse Head   & 1.03 & 1.37 & .155 & 1.00 & 1.34 & .193 & .99 & 1.33 & .203 & .97 & 1.31 & .224 & .97 & 1.31 & .231 \\
$\mu$ & Freeze MPNN -- New Head     & 1.02 & 1.36 & .161 & 1.00 & 1.33 & .196 & .98 & 1.33 & .207 & .97 & 1.30 & .232 & .96 & 1.29 & .246 \\
\addlinespace[2pt]
$\alpha$ & FT-Full          & \textbf{1.41} & \textbf{2.19} & \textbf{.928} & \textbf{.77} & \textbf{1.23} & \textbf{.977} & \textbf{.41} & \textbf{.79} & \textbf{.990} & \textbf{.31} & \textbf{.53} & \textbf{.996} & \textbf{.22} & \textbf{.39} & \textbf{.998} \\
$\alpha$ & Scratch-GNN      & 1.74 & 2.45 & .909 & 1.10 & 1.76 & .953 & .67 & 1.06 & .983 & .51 & .83 & .990 & .37 & .60 & .995 \\
$\alpha$ & Freeze MPNN -- Reuse Head & 4.99 & 6.75 & .311 & 4.84 & 6.58 & .345 & 4.78 & 6.53 & .354 & 4.68 & 6.41 & .378 & 4.63 & 6.37 & .387 \\
$\alpha$ & Freeze MPNN -- New Head   & 4.96 & 6.76 & .308 & 4.82 & 6.61 & .339 & 4.73 & 6.52 & .356 & 4.67 & 6.41 & .378 & 4.63 & 6.37 & .386 \\
\addlinespace[2pt]
$\epsilon_{\text{HOMO}}$ & FT-Full     & \textbf{.020} & \textbf{.035} & \textbf{.846} & \textbf{.014} & \textbf{.030} & \textbf{.885} & \textbf{.008} & \textbf{.018} & \textbf{.959} & \textbf{.006} & \textbf{.014} & \textbf{.975} & \textbf{.005} & \textbf{.012} & \textbf{.980} \\
$\epsilon_{\text{HOMO}}$ & Scratch-GNN & .024 & .039 & .805 & .017 & .029 & .890 & .014 & .024 & .924 & .008 & .015 & .972 & .006 & .009 & .989 \\
$\epsilon_{\text{HOMO}}$ & Freeze MPNN -- Reuse Head  & .042 & .066 & .435 & .040 & .063 & .491 & .039 & .062 & .503 & .039 & .061 & .513 & .038 & .060 & .534 \\
$\epsilon_{\text{HOMO}}$ & Freeze MPNN -- New Head    & .042 & .066 & .440 & .039 & .062 & .501 & .039 & .062 & .506 & .038 & .062 & .508 & .038 & .060 & .532 \\
\addlinespace[2pt]
$\epsilon_{\text{LUMO}}$ & FT-Full     & .055 & .073 & .061 & \textbf{.0104} & \textbf{.01587} & \textbf{.956} & \textbf{.00825} & \textbf{.0125} & \textbf{.972} & \textbf{.00456} & \textbf{.0074} & \textbf{.9904} & \textbf{.003} & \textbf{.005} & \textbf{.995} \\
$\epsilon_{\text{LUMO}}$ & Scratch-GNN & \textbf{.045} & \textbf{.057} & \textbf{.431} & .01389 & .021 & .921 & .015 & .023 & .905 & .00663 & .0102 & .9816 & .004 & .007 & .992 \\
$\epsilon_{\text{LUMO}}$ & Freeze MPNN -- Reuse Head  & .046 & .060 & .357 & .044 & .057 & .419 & .043 & .056 & .445 & .042 & .055 & .458 & .041 & .055 & .473 \\
$\epsilon_{\text{LUMO}}$ & Freeze MPNN -- New Head    & .046 & .060 & .366 & .043 & .057 & .436 & .042 & .056 & .448 & .042 & .055 & .461 & .041 & .054 & .478 \\
\addlinespace[2pt]
$\Delta\epsilon$ & FT-Full         & .0453 & .0623 & .278 & \textbf{.0173} & \textbf{.0318} & \textbf{.808} & \textbf{.0138} & \textbf{.0283} & \textbf{.847} & \textbf{.009} & \textbf{.0236} & \textbf{.894} & \textbf{.0051} & \textbf{.0207} & \textbf{.918} \\
$\Delta\epsilon$ & Scratch-GNN     & \textbf{.039} & \textbf{.055} & \textbf{.445} & .021 & .036 & .761 & .01593 & .023 & .8992 & .010 & .020 & .924 & .009857 & .013858 & .964 \\
$\Delta\epsilon$ & Freeze MPNN -- Reuse Head & .050 & .071 & .070 & .049 & .069 & .110 & .049 & .069 & .116 & .048 & .068 & .129 & .048 & .068 & .141 \\
$\Delta\epsilon$ & Freeze MPNN -- New Head   & .050 & .070 & .078 & .049 & .069 & .110 & .048 & .069 & .115 & .048 & .069 & .127 & .047 & .068 & .146 \\
\addlinespace[2pt]
$\langle R^2\rangle$ & FT-Full      & \textbf{22.9} & \textbf{56.3} & \textbf{.960} & \textbf{5.93} & \textbf{14.6} & \textbf{.997} & \textbf{3.90} & \textbf{12.1} & \textbf{.998} & 3.23 & 12.7 & .998 & \textbf{1.8032} & \textbf{4.593} & \textbf{.99973} \\
$\langle R^2\rangle$ & Scratch-GNN  & 24.0 & 40.6 & .979 & 8.45 & 18.3 & .996 & 5.91 & 15.5 & .997 & \textbf{3.13} & \textbf{7.15} & \textbf{.999} & 2.79 & 7.32 & .999 \\
$\langle R^2\rangle$ & Freeze MPNN -- Reuse Head   & 169 & 235 & .302 & 152 & 211 & .434 & 150 & 208 & .454 & 145 & 201 & .488 & 142 & 197 & .506 \\
$\langle R^2\rangle$ & Freeze MPNN -- New Head     & 174 & 241 & .267 & 150 & 208 & .453 & 148 & 205 & .469 & 143 & 198 & .504 & 140 & 195 & .516 \\
\midrule
\multicolumn{17}{l}{\textbf{Properties 6--11:} ZPVE, $U_0$, $U$, $H$, $G$, $c_v$} \\
\midrule
\text{ZPVE} & FT-Full         & \textbf{.0010} & \textbf{.0015} & \textbf{.991} & \textbf{.0004} & \textbf{.0006} & \textbf{.998} & \textbf{.0003} & \textbf{.0005} & \textbf{.999} & \textbf{.0002} & \textbf{.0003} & \textbf{.9996} & \textbf{.0001} & \textbf{.0002} & \textbf{.9998} \\
\text{ZPVE} & Scratch-GNN     & .002 & .003 & .960 & .0009 & .0013 & .993 & .0008 & .0011 & .995 & .0006 & .0008 & .997 & .0003 & .0004 & .999 \\
\text{ZPVE} & Freeze MPNN -- Reuse Head  & .006 & .008 & .745 & .005 & .007 & .781 & .005 & .007 & .790 & .005 & .007 & .803 & .005 & .007 & .817 \\
\text{ZPVE} & Freeze MPNN -- New Head    & .006 & .008 & .750 & .005 & .007 & .785 & .005 & .007 & .795 & .005 & .007 & .815 & .005 & .007 & .824 \\
\addlinespace[2pt]
$U_0$ & FT-Full              & \textbf{22.9} & \textbf{56.3} & \textbf{.960} & \textbf{5.93} & \textbf{14.6} & \textbf{.997} & \textbf{3.90} & \textbf{12.1} & \textbf{.998} & 3.23 & 12.7 & .998 & \textbf{1.8032} & \textbf{4.593} & \textbf{.99973} \\
$U_0$ & Scratch-GNN          & 24.0 & 40.6 & .979 & 8.45 & 18.3 & .996 & 5.91 & 15.5 & .997 & \textbf{3.13} & \textbf{7.15} & \textbf{.999} & 2.79 & 7.32 & .999 \\
$U_0$ & Freeze MPNN -- Reuse Head       & 169 & 235 & .302 & 152 & 211 & .434 & 150 & 208 & .454 & 145 & 201 & .488 & 142 & 197 & .506 \\
$U_0$ & Freeze MPNN -- New Head         & 174 & 241 & .267 & 150 & 208 & .453 & 148 & 205 & .469 & 143 & 198 & .504 & 140 & 195 & .516 \\
\addlinespace[2pt]
$U$ & FT-Full                & \textbf{7.59} & \textbf{12.8} & \textbf{.992} & \textbf{1.10} & \textbf{2.31} & \textbf{.9997} & \textbf{.19} & \textbf{.59} & \textbf{.99998} & 1.15 & 3.90 & .999 & \textbf{.08} & \textbf{.24} & \textbf{.99999} \\
$U$ & Scratch-GNN            & 19.1 & 29.0 & .958 & 4.72 & 8.66 & .996 & 1.32 & 2.89 & .99958 & \textbf{.17} & \textbf{.63} & \textbf{.99998} & .56 & 1.79 & .99984 \\
$U$ & Freeze MPNN -- Reuse Head         & 54.6 & 74.5 & .725 & 49.7 & 67.9 & .771 & 48.5 & 65.8 & .784 & 47.6 & 64.3 & .795 & 46.3 & 62.2 & .808 \\
$U$ & Freeze MPNN -- New Head           & 53.8 & 74.9 & .721 & 49.1 & 67.1 & .777 & 47.9 & 65.8 & .785 & 46.7 & 63.6 & .799 & 46.1 & 63.0 & .803 \\
\addlinespace[2pt]
$H$ & FT-Full                & \textbf{7.53} & \textbf{13.1} & \textbf{.991} & \textbf{1.10} & \textbf{2.27} & \textbf{.9997} & \textbf{.27} & \textbf{.71} & \textbf{.99998} & .82 & 1.50 & .99989 & \textbf{.20} & \textbf{.52} & \textbf{.99999} \\
$H$ & Scratch-GNN            & 17.8 & 25.5 & .968 & 3.62 & 8.02 & .997 & 1.92 & 5.09 & .999 & \textbf{.73} & \textbf{4.23} & \textbf{.999} & .32 & 1.47 & .99989 \\
$H$ & Freeze MPNN -- Reuse Head         & 54.7 & 74.7 & .723 & 49.7 & 67.9 & .771 & 48.6 & 66.0 & .784 & 47.7 & 64.5 & .793 & 46.4 & 62.2 & .808 \\
$H$ & Freeze MPNN -- New Head           & 53.8 & 74.7 & .723 & 49.0 & 67.0 & .777 & 48.0 & 65.8 & .785 & 46.7 & 64.0 & .797 & 46.2 & 63.0 & .803 \\
\addlinespace[2pt]
$G$ & FT-Full                & \textbf{7.37} & \textbf{13.0} & \textbf{.992} & \textbf{1.39} & \textbf{3.75} & \textbf{.999} & \textbf{.42} & \textbf{1.13} & \textbf{.99994} & 2.95 & 4.70 & .999 & \textbf{.09} & \textbf{.22} & \textbf{.99999} \\
$G$ & Scratch-GNN            & 17.9 & 26.3 & .966 & 4.09 & 8.09 & .997 & 2.36 & 4.84 & .999 & \textbf{.433} & \textbf{1.6418} & \textbf{.999866} & .94 & 2.71 & .99964 \\
$G$ & Freeze MPNN -- Reuse Head         & 54.7 & 74.7 & .723 & 49.7 & 67.7 & .773 & 48.5 & 65.8 & .785 & 47.7 & 64.6 & .792 & 46.5 & 62.7 & .805 \\
$G$ & Freeze MPNN -- New Head           & 53.3 & 74.9 & .721 & 49.0 & 67.4 & .774 & 48.0 & 65.9 & .784 & 46.7 & 63.7 & .799 & 46.1 & 63.0 & .803 \\
\addlinespace[2pt]
$c_v$ & FT-Full              & \textbf{6.75} & \textbf{12.4} & \textbf{.992} & \textbf{1.39} & \textbf{2.85} & \textbf{.9996} & \textbf{.32} & \textbf{.85} & \textbf{.99996} & \textbf{.25} & \textbf{.84} & \textbf{.99997} & \textbf{.22} & \textbf{.86} & \textbf{.99996} \\
$c_v$ & Scratch-GNN          & 23.2 & 32.3 & .948 & 4.09 & 7.87 & .997 & 1.74 & 5.38 & .999 & .45 & 1.92 & .99982 & .70 & 2.36 & .99972 \\
$c_v$ & Freeze MPNN -- Reuse Head       & 54.6 & 74.5 & .724 & 49.7 & 67.7 & .773 & 48.8 & 66.0 & .783 & 47.6 & 64.4 & .794 & 46.6 & 62.8 & .804 \\
$c_v$ & Freeze MPNN -- New Head         & 53.1 & 74.5 & .724 & 48.8 & 67.1 & .777 & 48.0 & 65.9 & .784 & 46.7 & 64.0 & .797 & 45.7 & 62.3 & .807 \\
\bottomrule
\end{tabular}%
}
\vspace{2pt}
\end{table}

\newpage

\begin{figure}[H]
  \centering
  \setlength{\textfloatsep}{6pt}
  \setlength{\floatsep}{6pt}
  \setlength{\intextsep}{6pt}
  \captionsetup{font=small}
  \setlength{\tabcolsep}{1pt}
  \renewcommand{\arraystretch}{0.9}

  \begin{subfigure}[t]{\textwidth}
    \centering
    \begin{tabular}{cccc}
      \includegraphics[width=.24\linewidth]{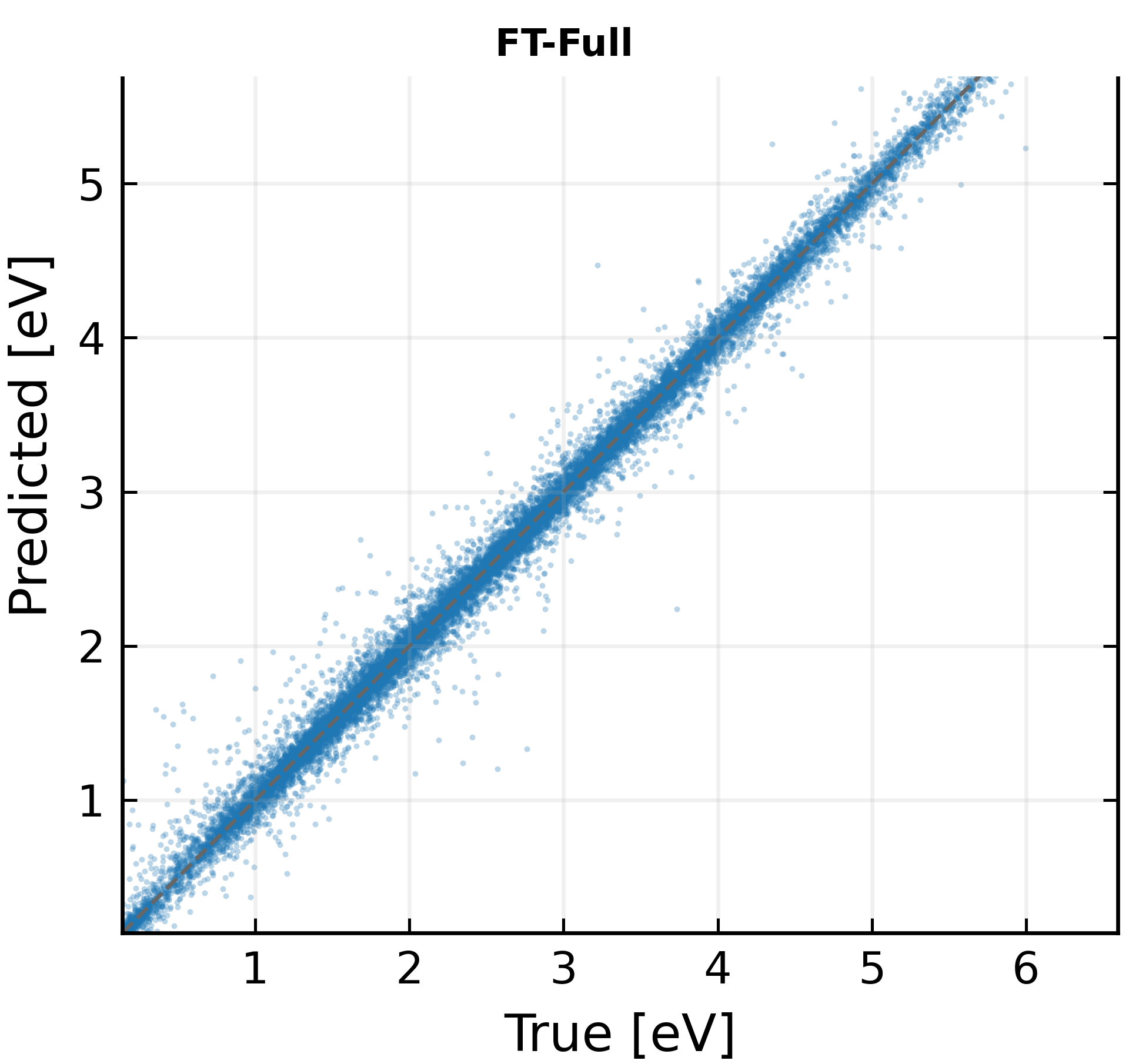} &
      \includegraphics[width=.24\linewidth]{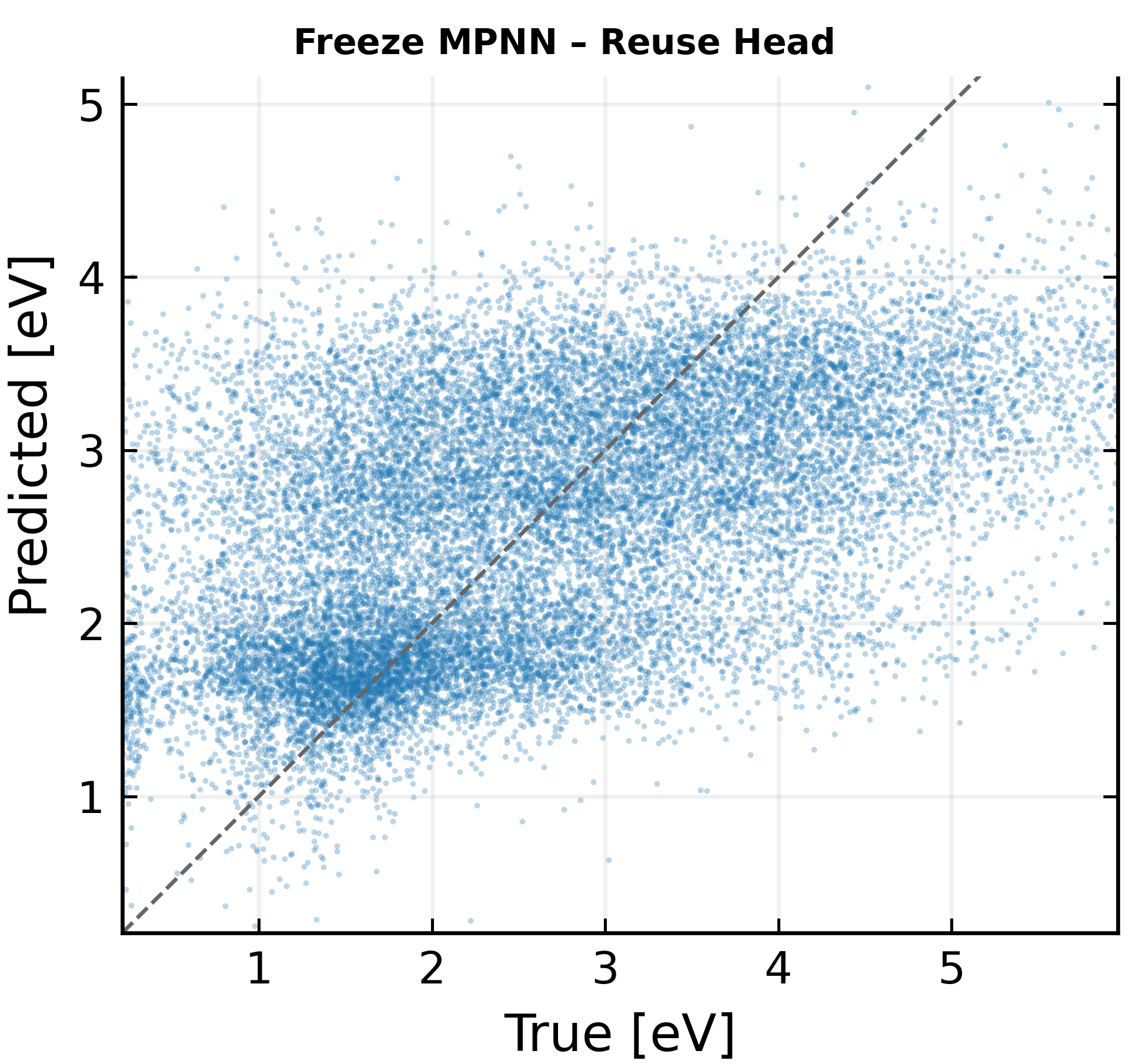} &
      \includegraphics[width=.24\linewidth]{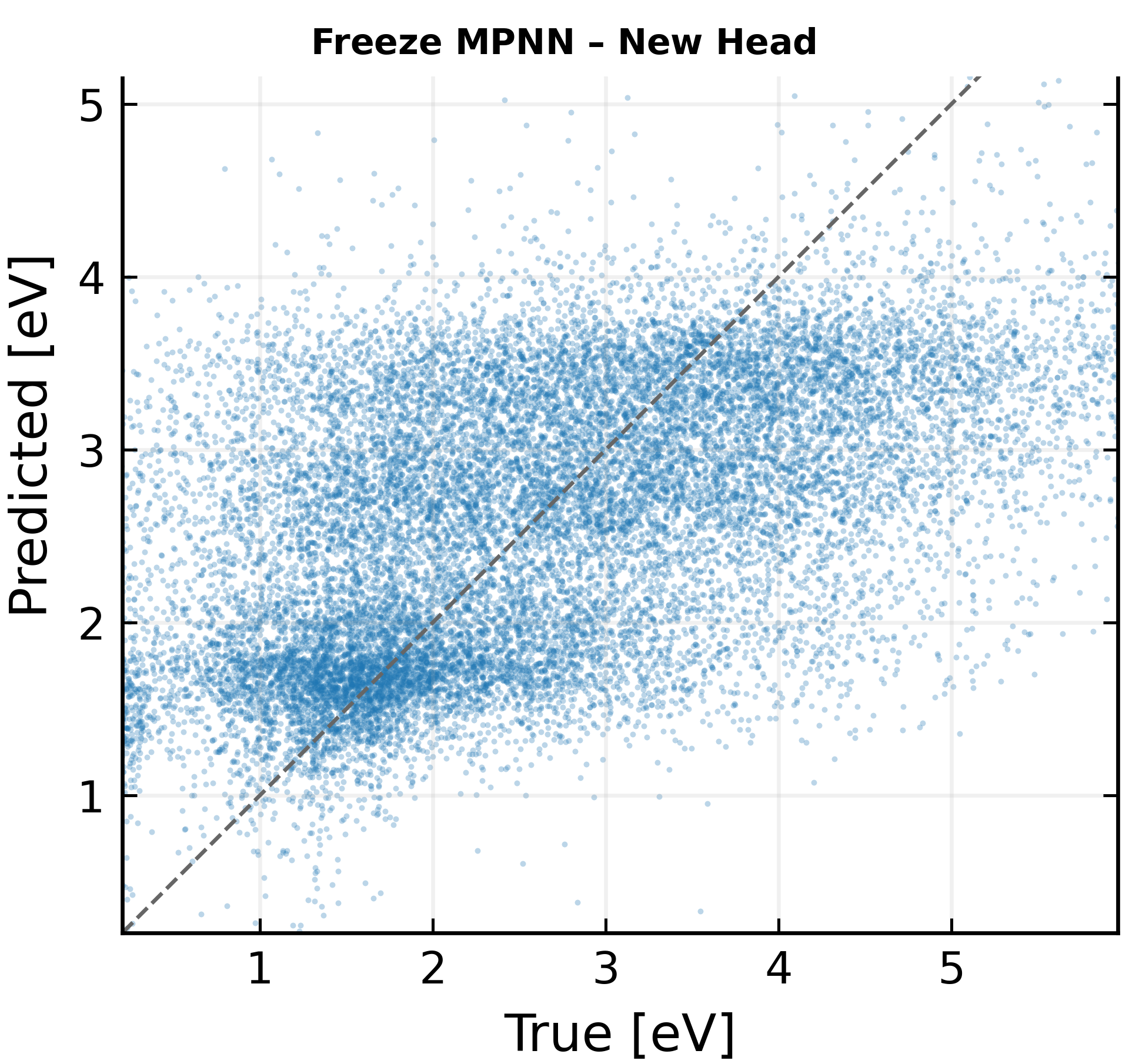} &
      \includegraphics[width=.24\linewidth]{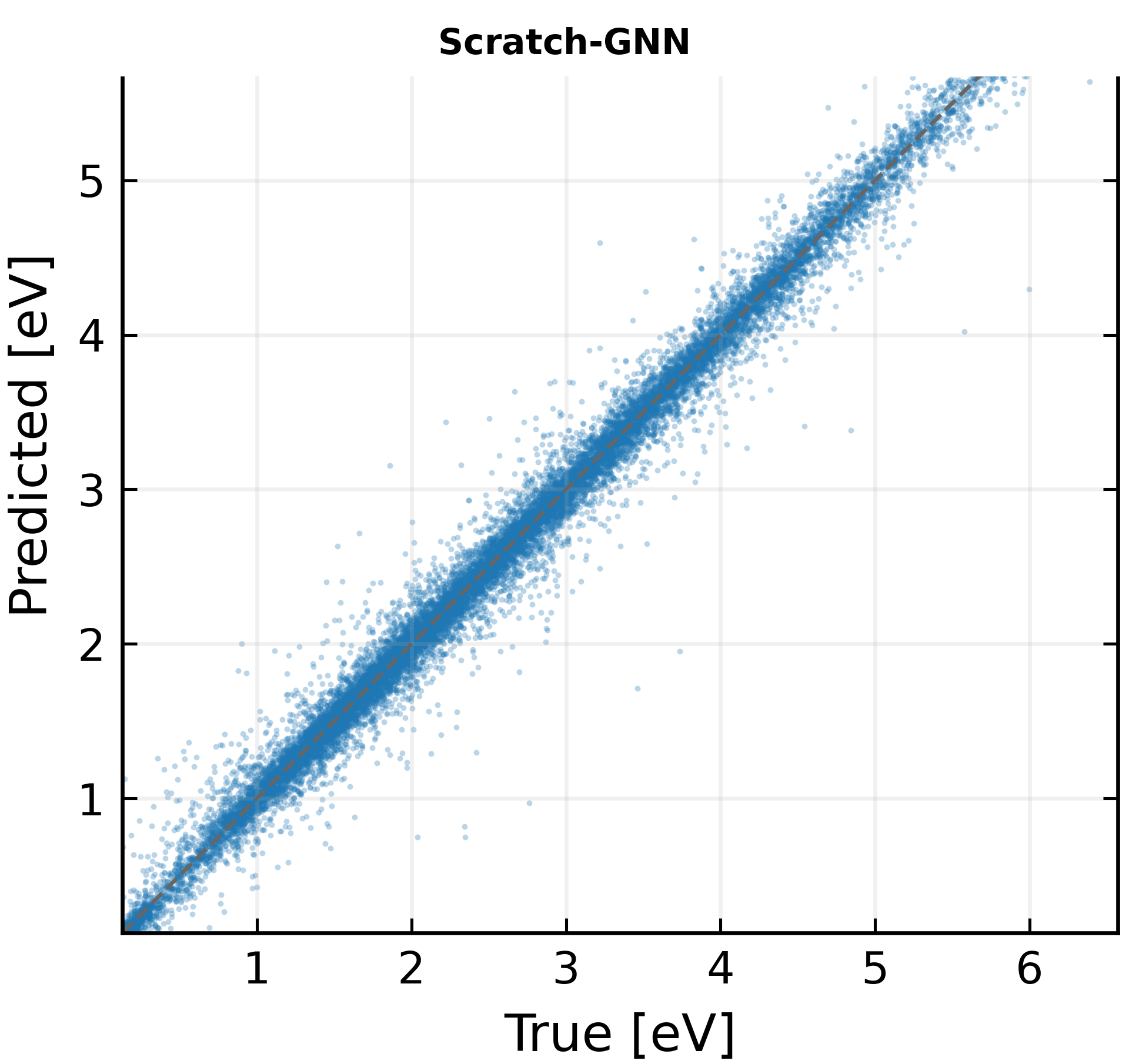} \\
      \includegraphics[width=.24\linewidth]{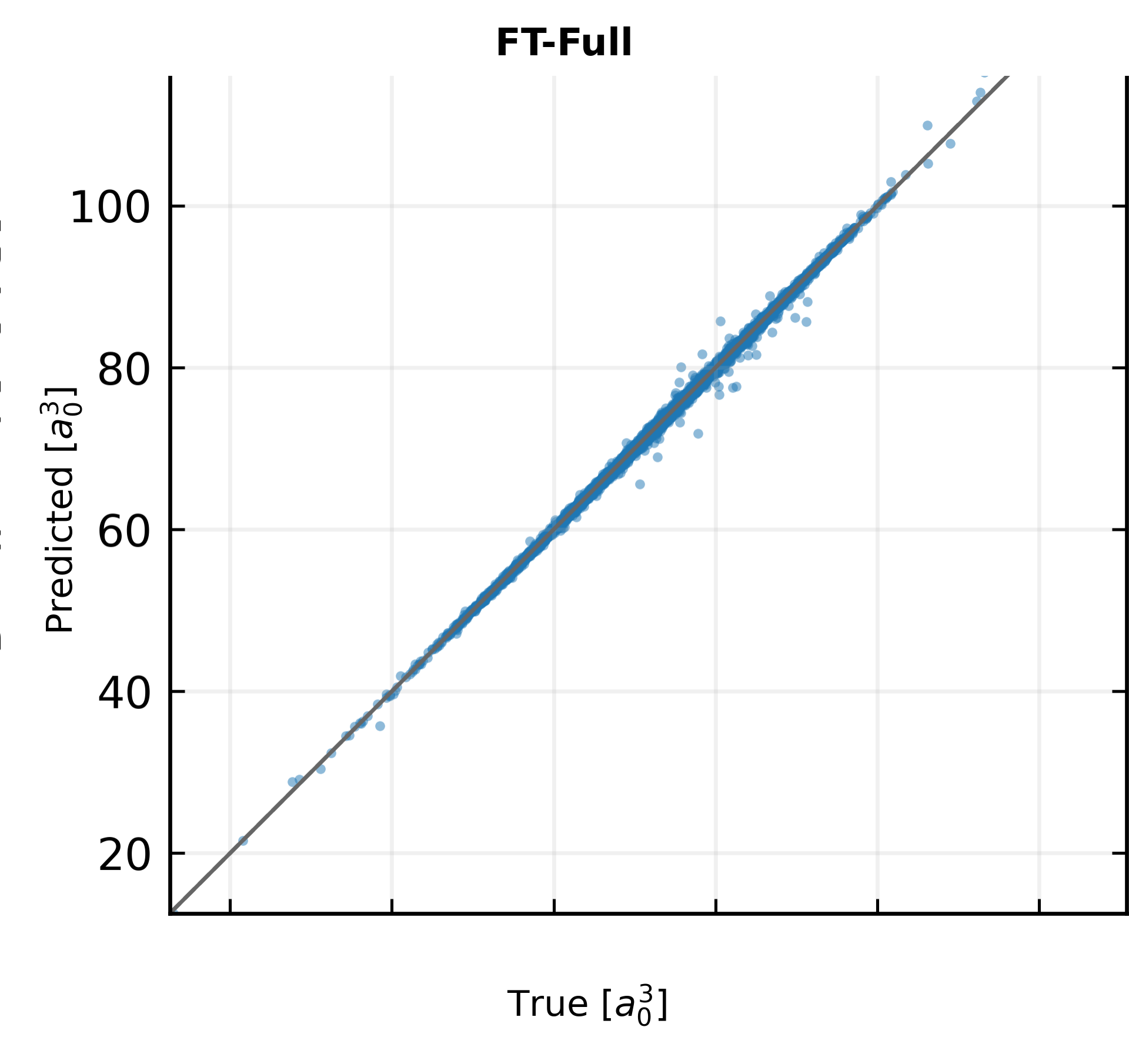} &
      \includegraphics[width=.24\linewidth]{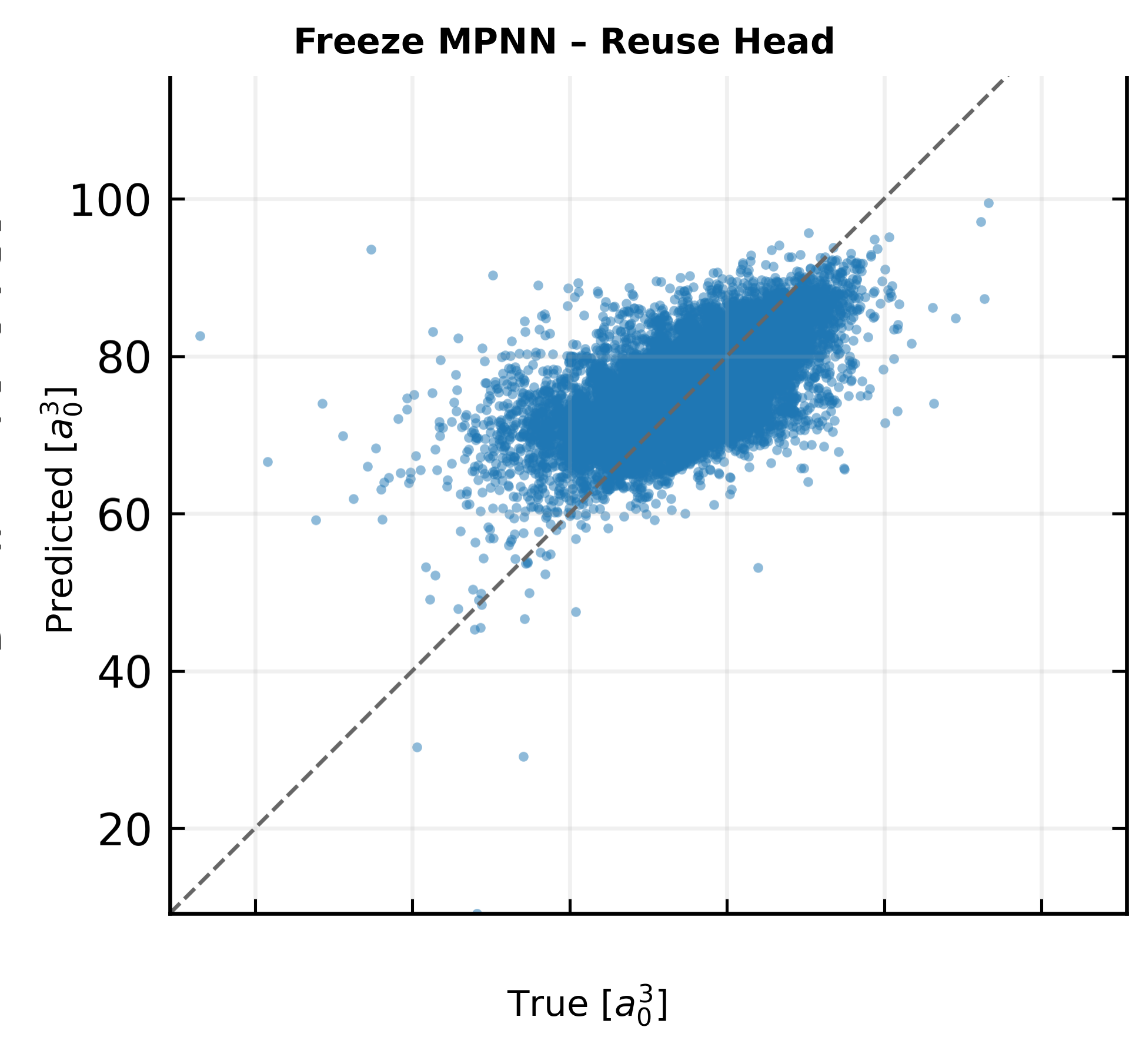} &
      \includegraphics[width=.24\linewidth]{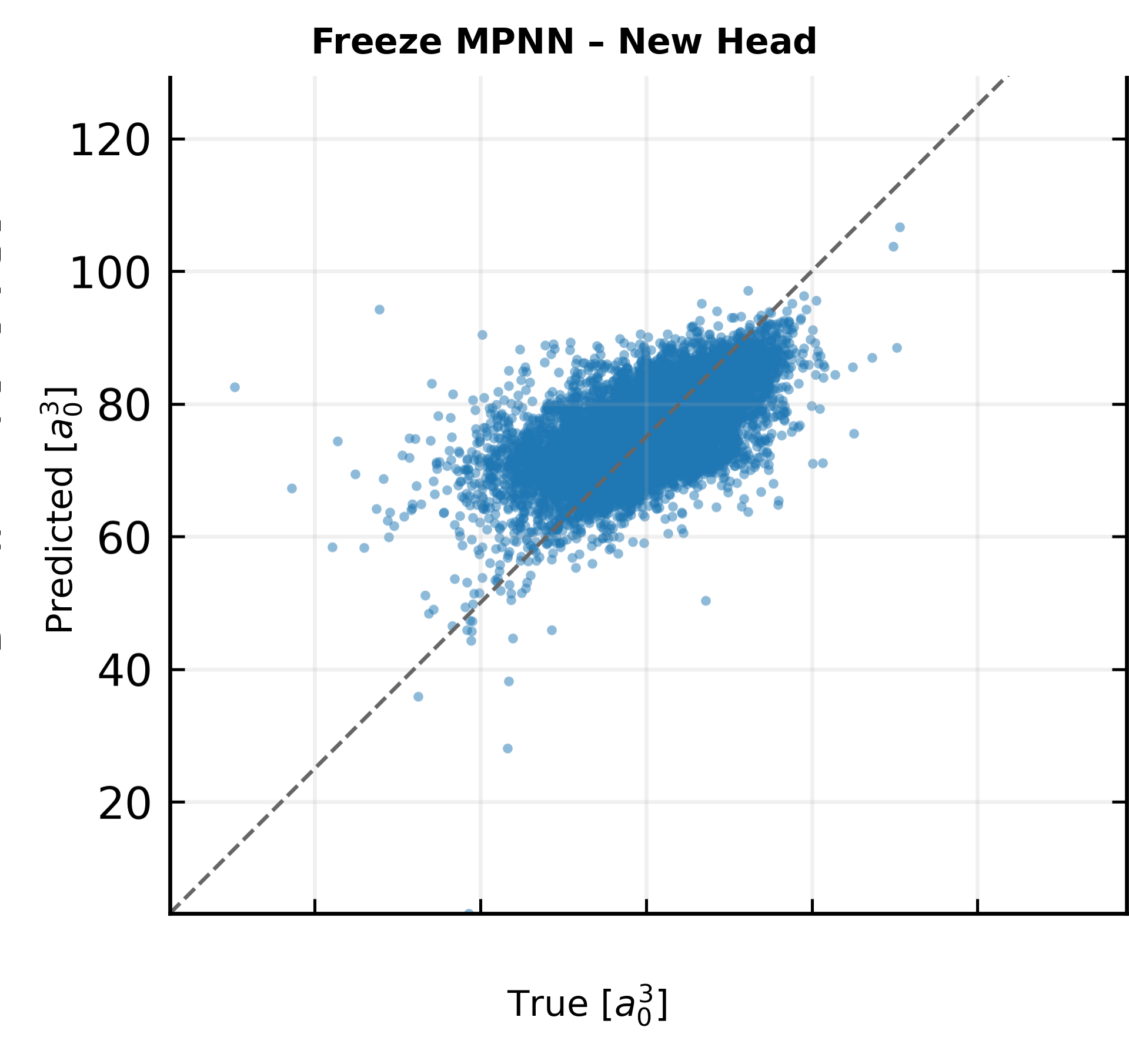} &
      \includegraphics[width=.24\linewidth]{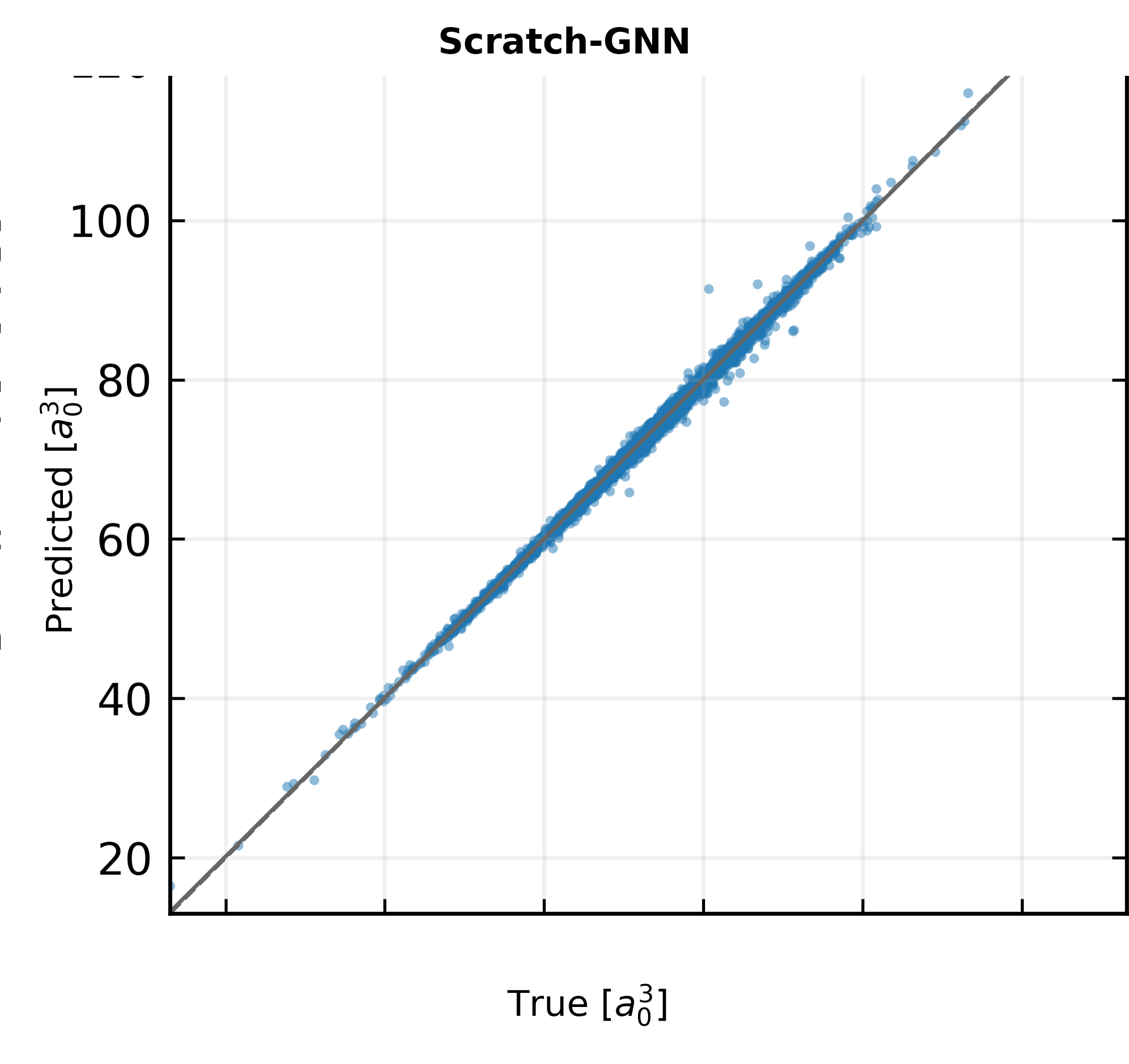} \\
      \includegraphics[width=.24\linewidth]{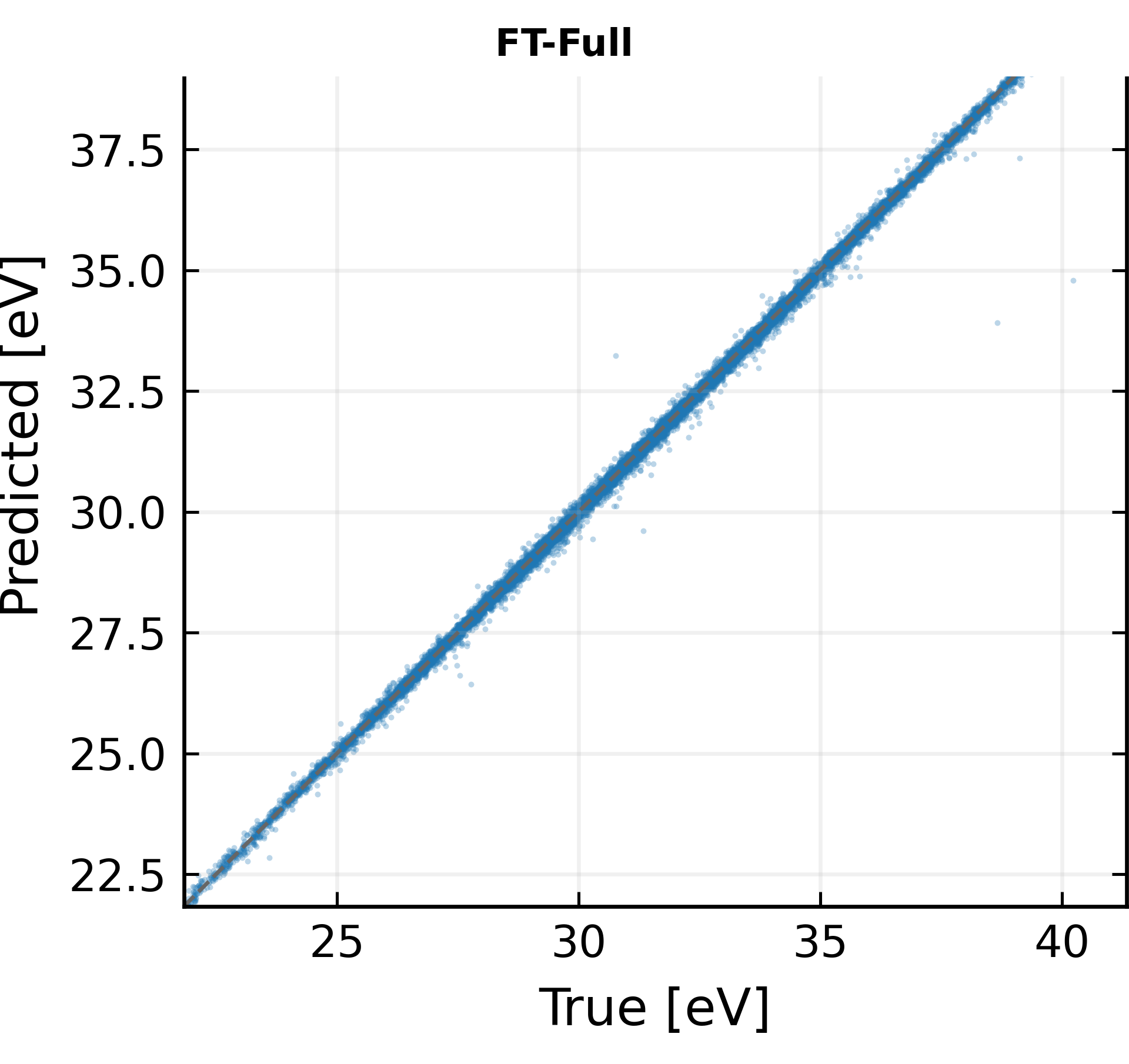} &
      \includegraphics[width=.24\linewidth]{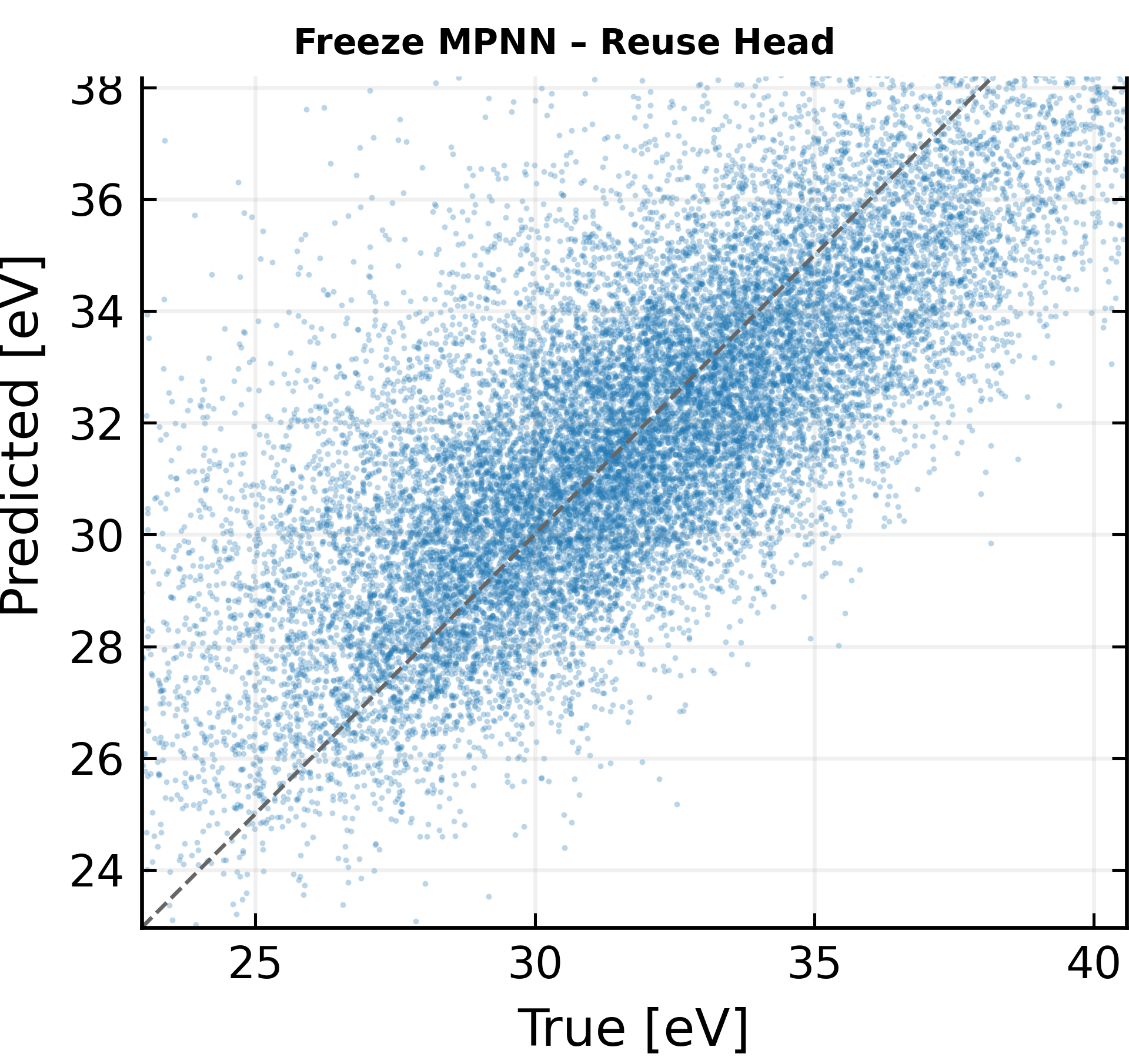} &
      \includegraphics[width=.24\linewidth]{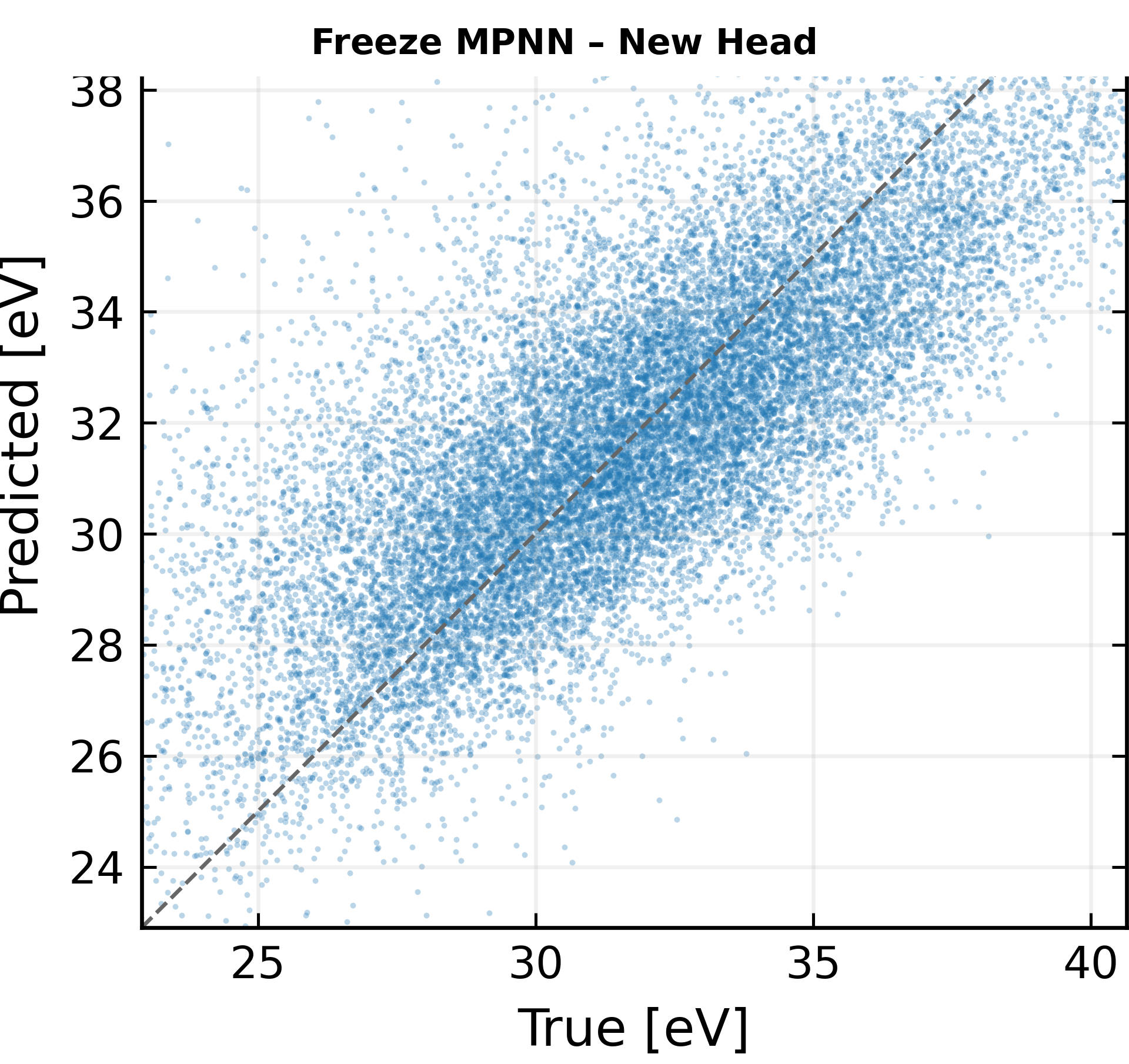} &
      \includegraphics[width=.24\linewidth]{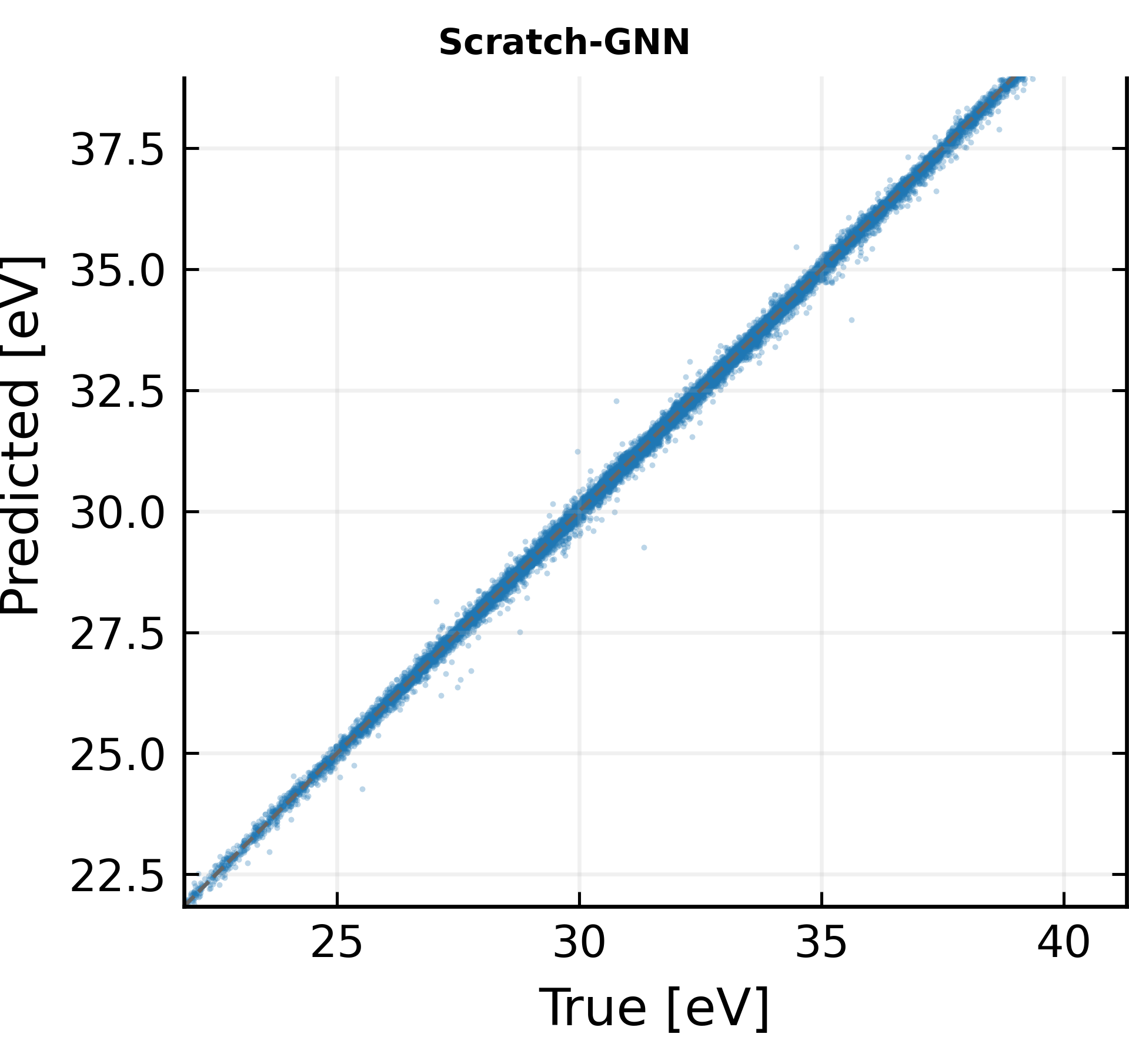} \\
    \end{tabular}
    \caption{QM9 parity plots for $\mu$ (top row), $\alpha$ (middle row), and $c_v$ (bottom row) across FT-Full, Freeze MPNN – Reuse Head, Freeze MPNN – New Head, and Scratch-GNN (rows: properties; columns: adaptation strategies).}
    \label{fig:qm9-props}
  \end{subfigure}

  \vspace{0.8em}

  \begin{subfigure}[t]{\textwidth}
    \centering
    \begin{tabular}{cccc}
      \includegraphics[width=.24\linewidth]{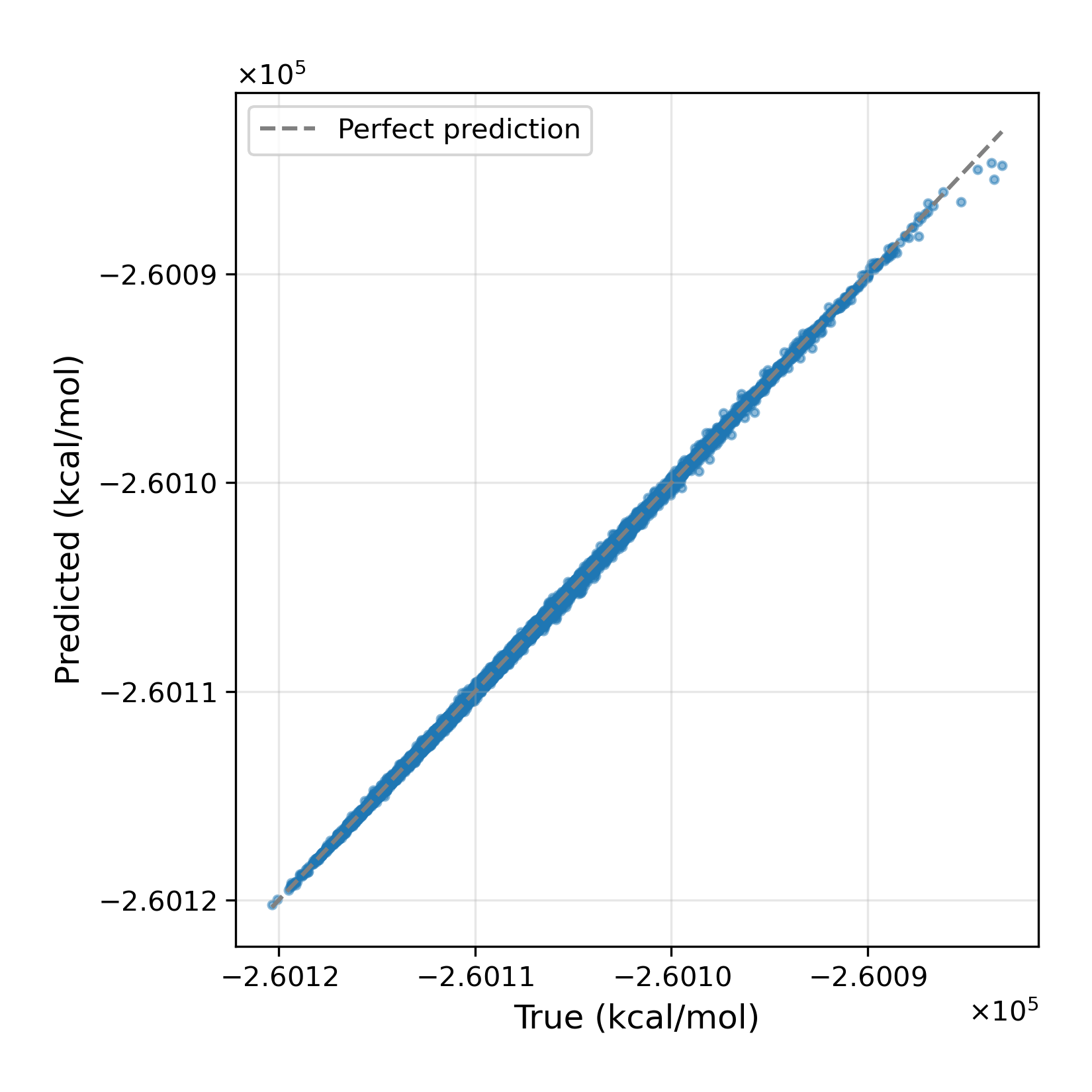} &
      \includegraphics[width=.24\linewidth]{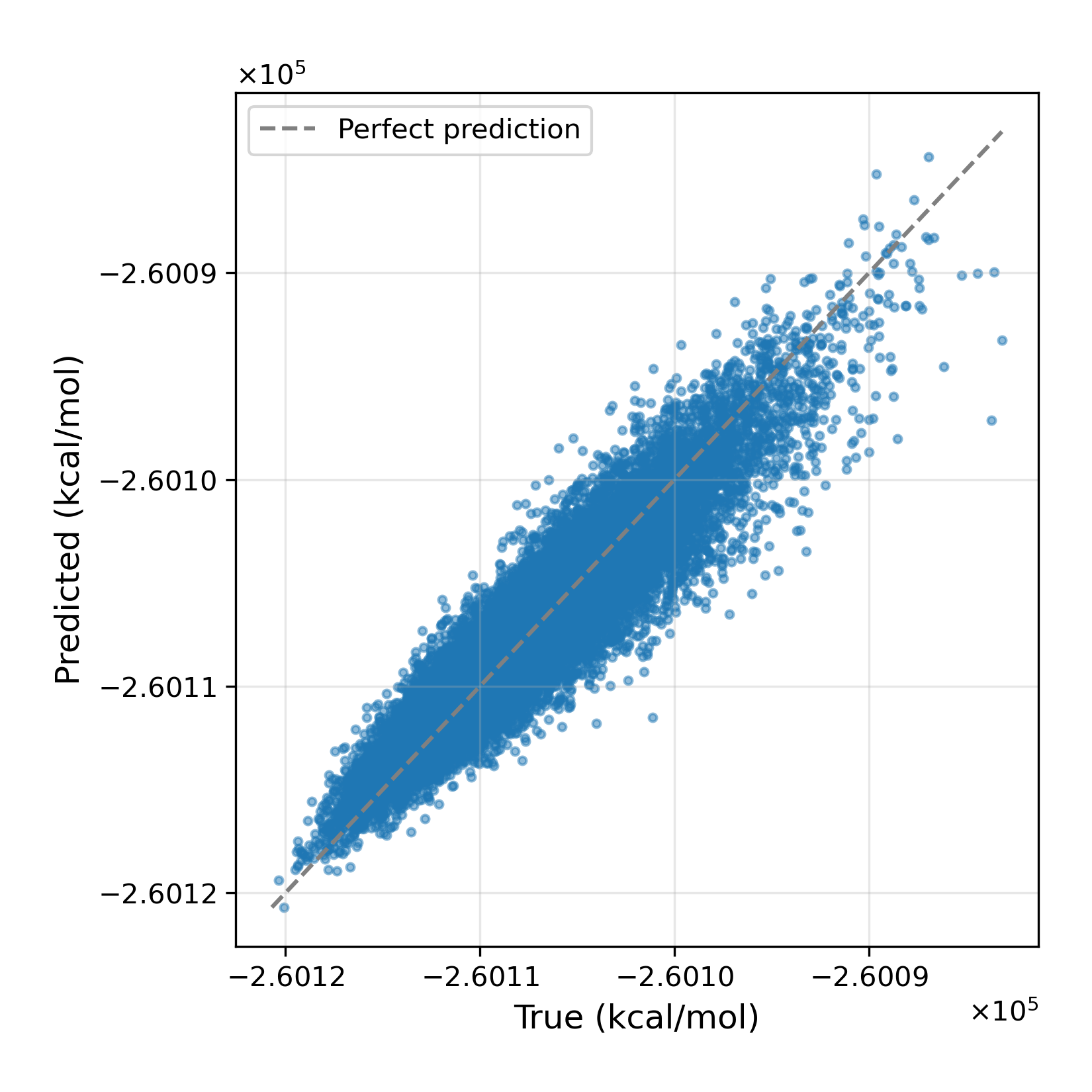} &
      \includegraphics[width=.24\linewidth]{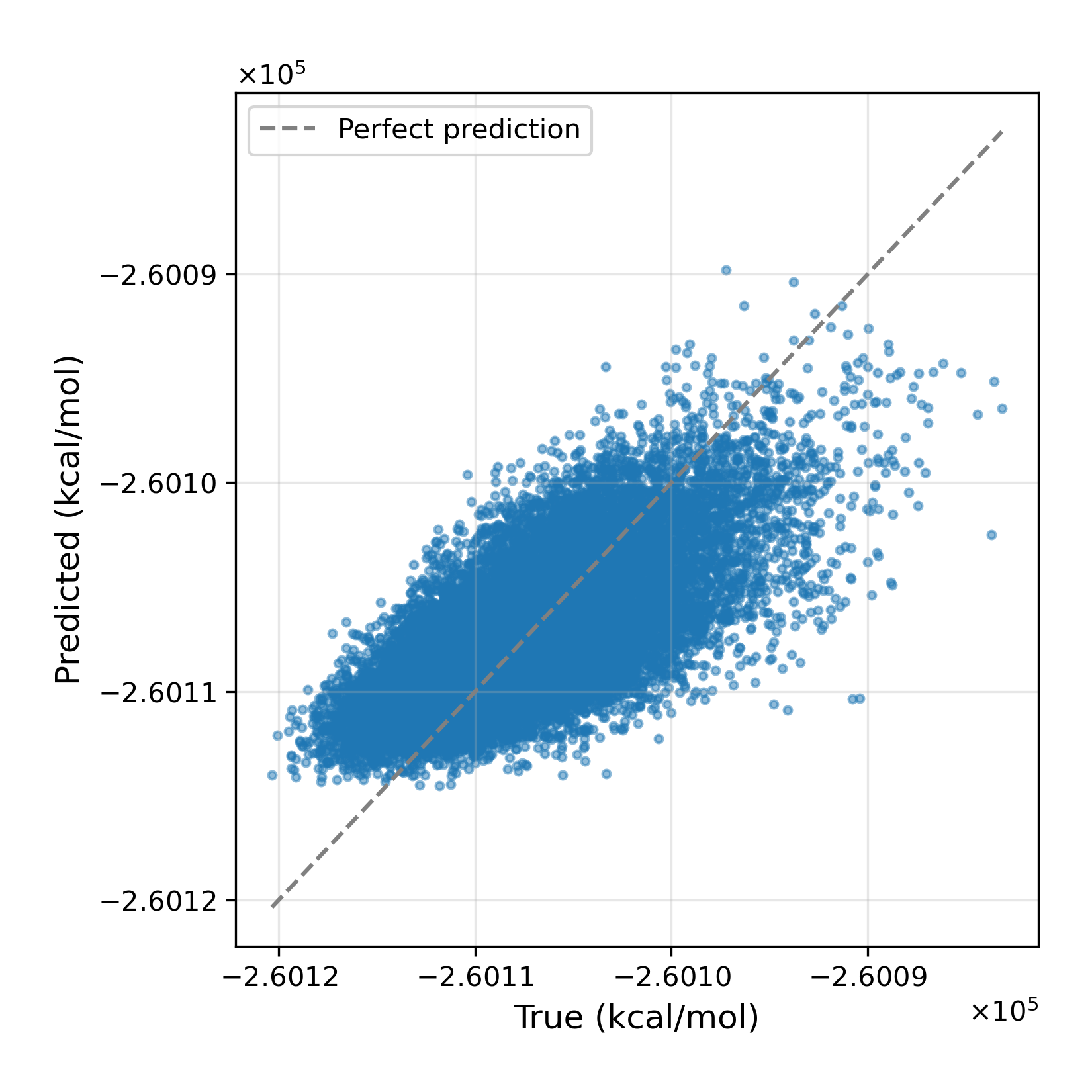} &
      \includegraphics[width=.24\linewidth]{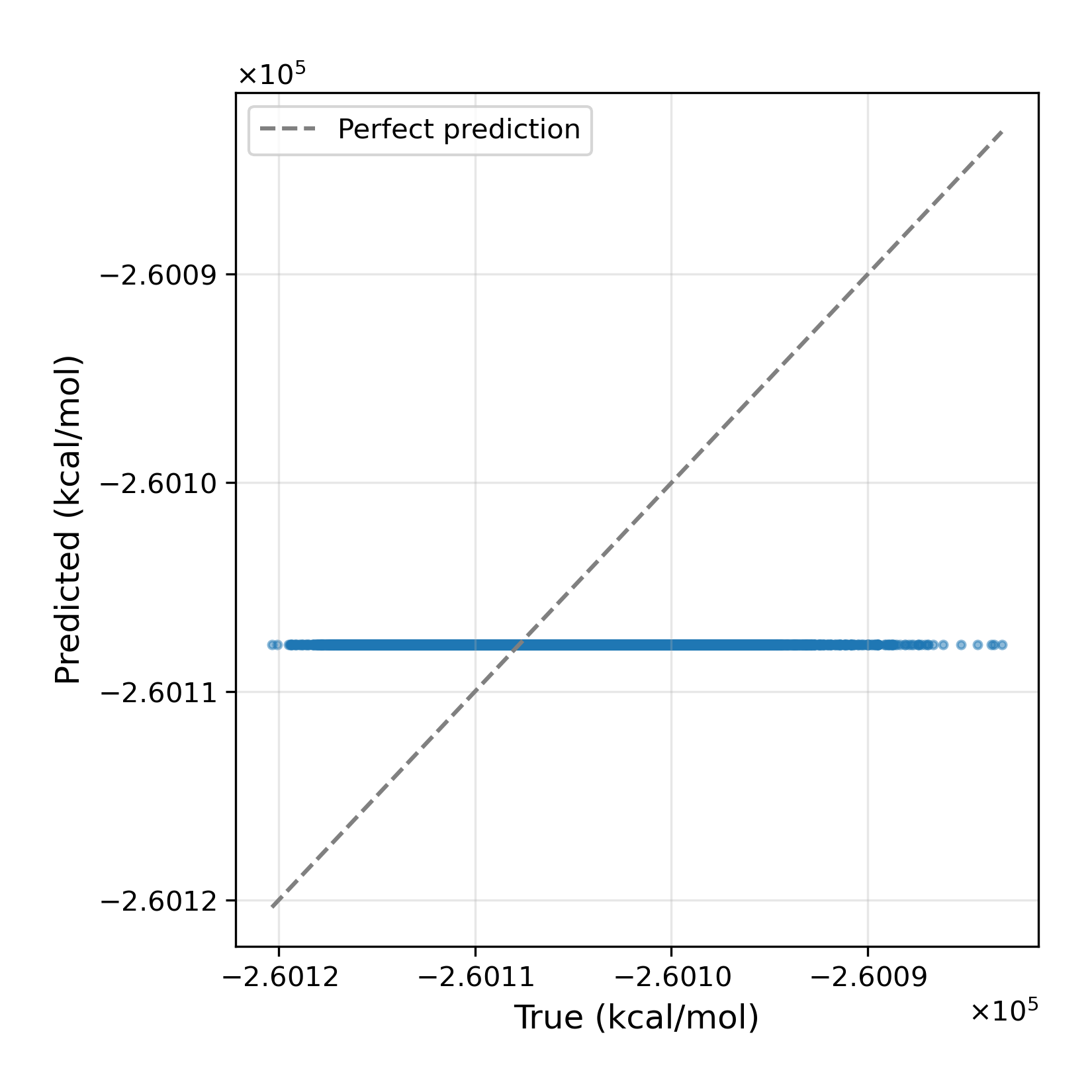} \\
      \includegraphics[width=.24\linewidth]{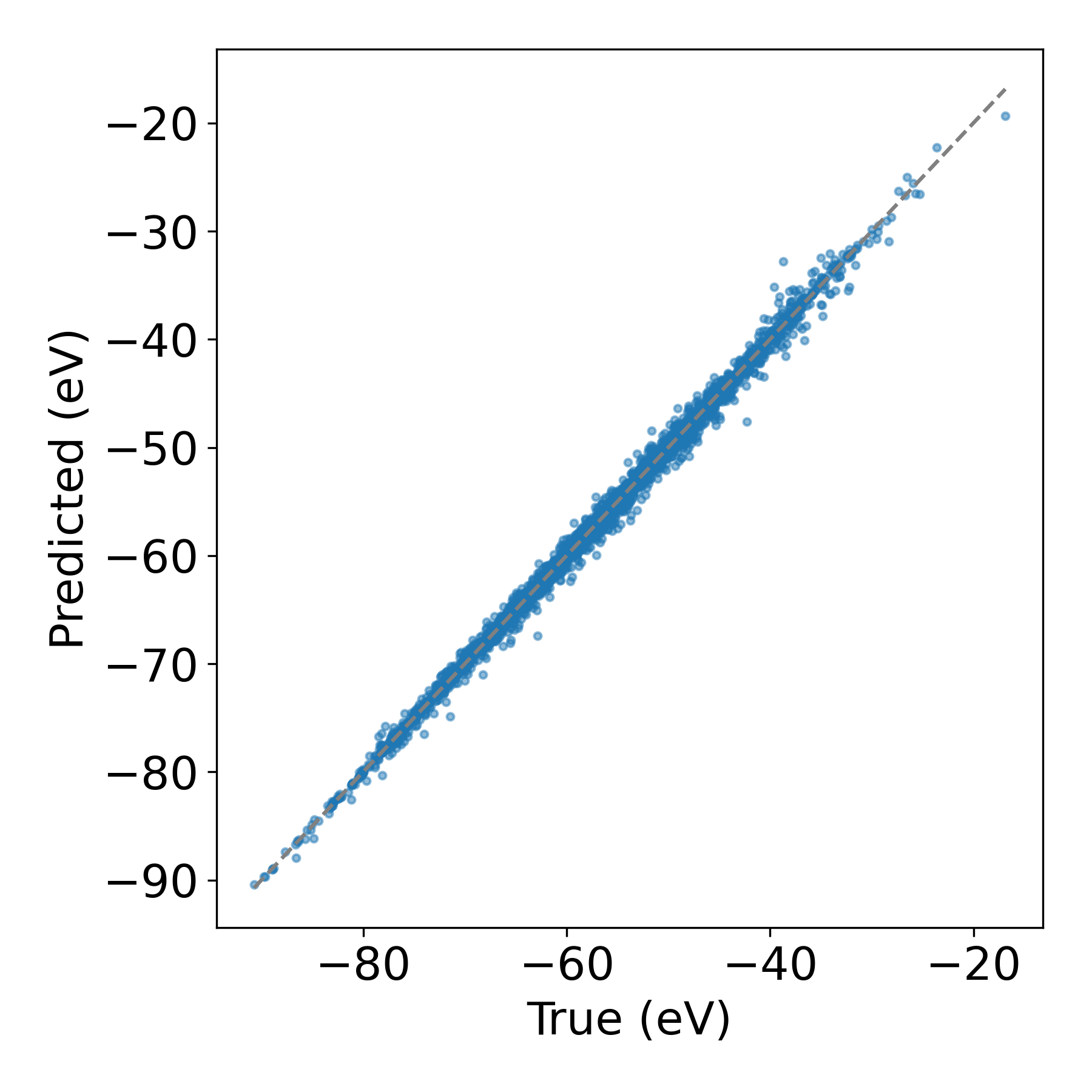} &
      \includegraphics[width=.24\linewidth]{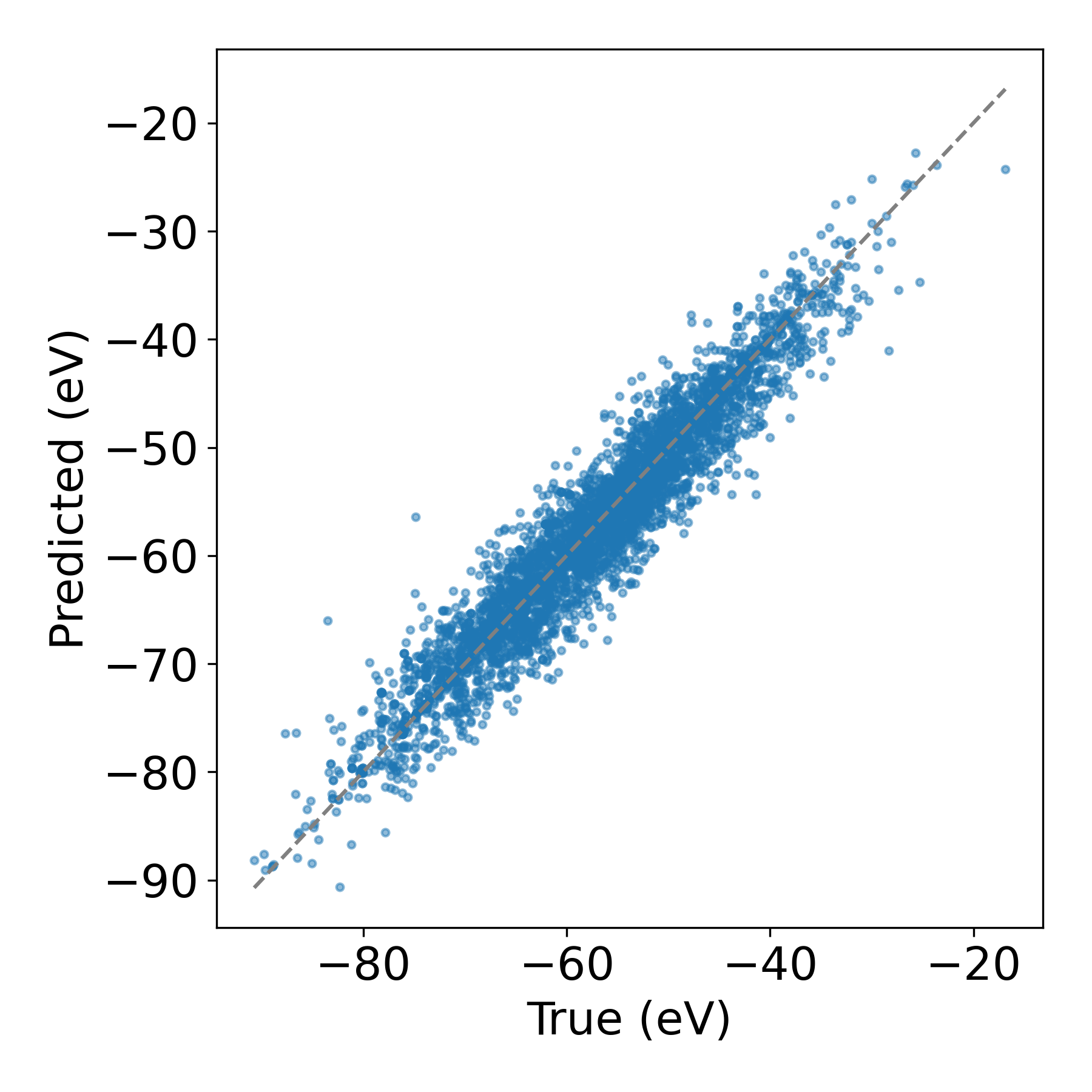} &
      \includegraphics[width=.24\linewidth]{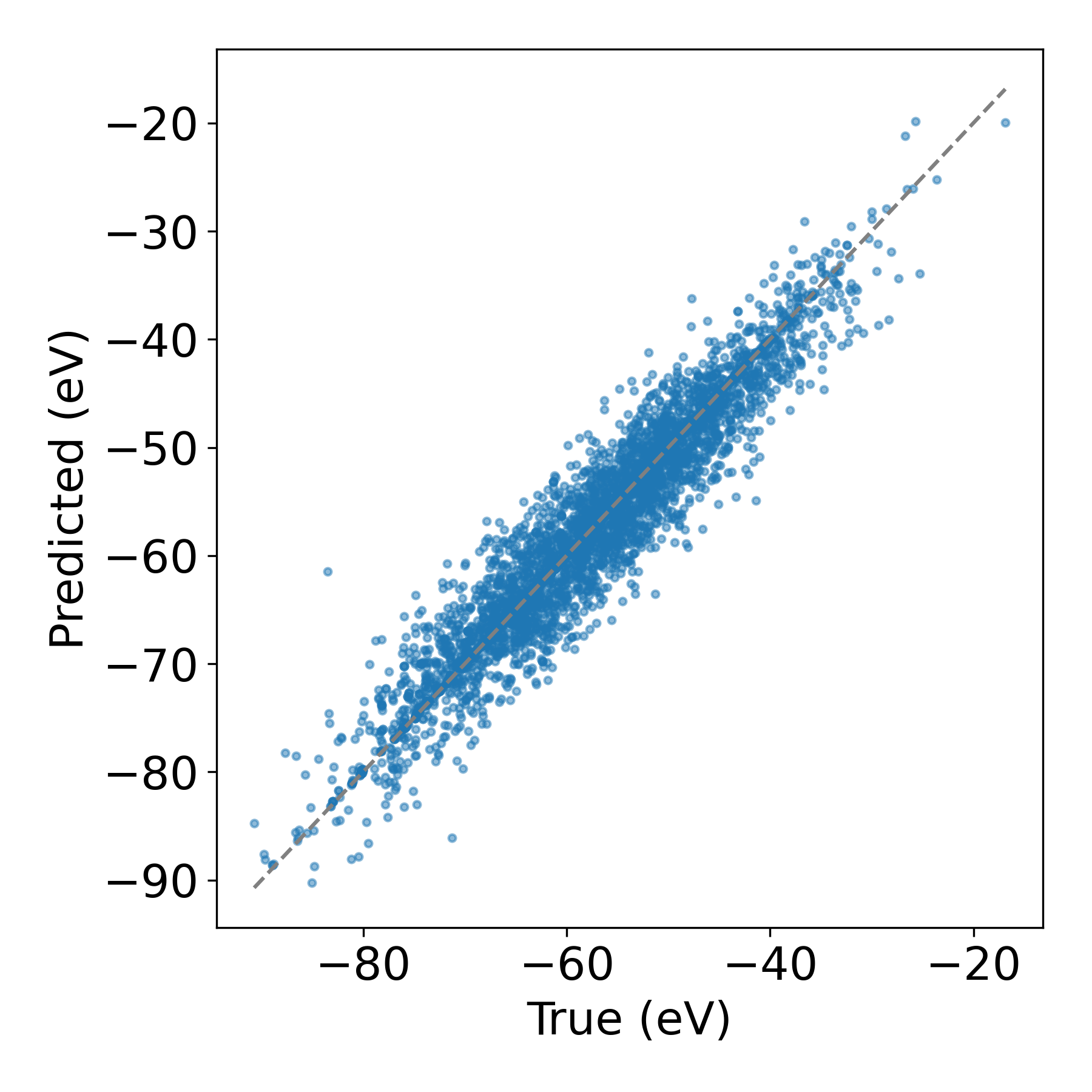} &
      \includegraphics[width=.24\linewidth]{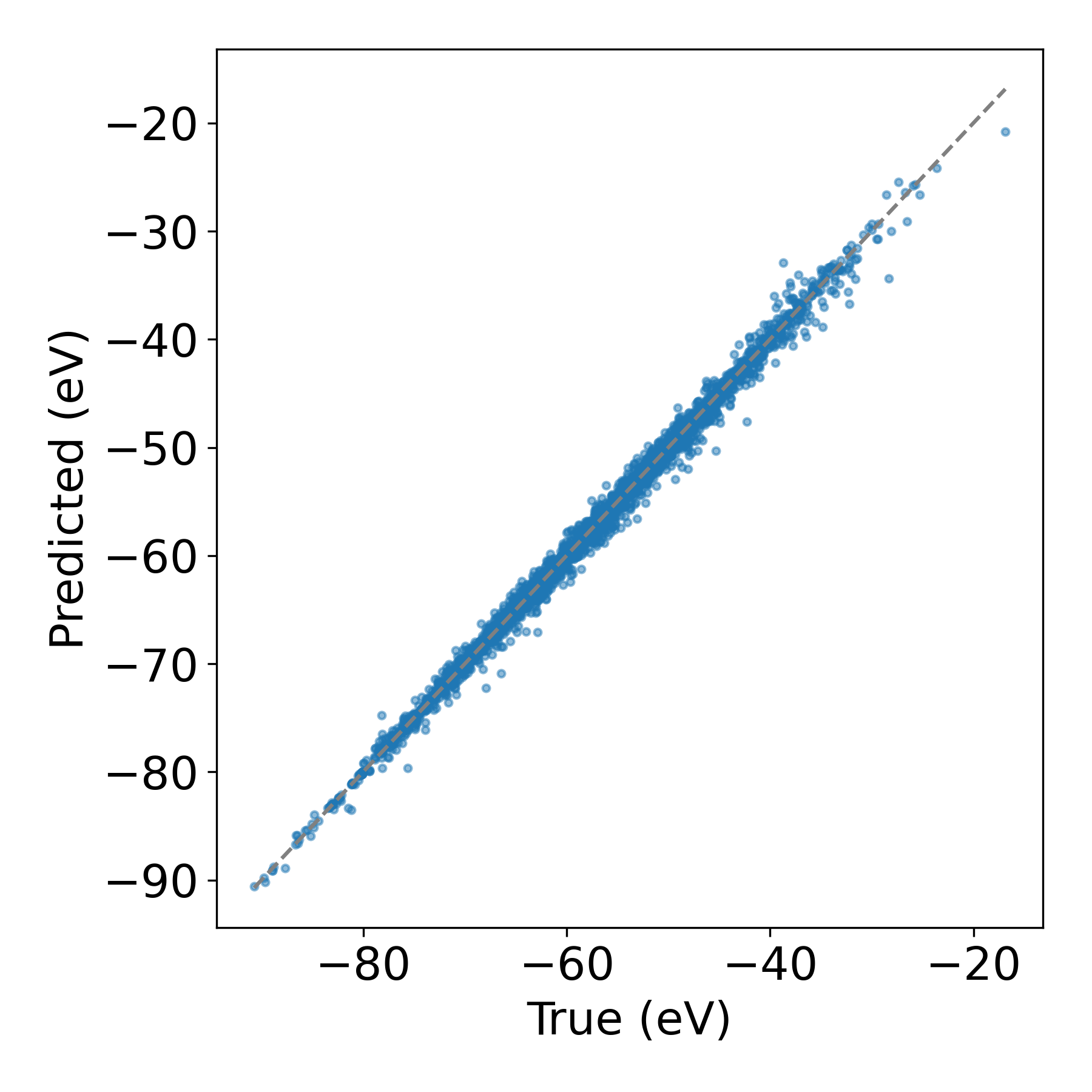} \\
    \end{tabular}
    \caption{ MD17 (Uracil, top row, energy in kcal/mol) and Transition1x (bottom row, energy in eV) scatter plots across FT-Full, Freeze MPNN – Reuse Head, Freeze MPNN – New Head, and Scratch-GNN.}
    \label{fig:md17-transition1x-scatter}
  \end{subfigure}

  \caption{Parity and scatter plot comparisons across adaptation strategies. 
  (a) QM9 properties ($\mu$, $\alpha$, $c_v$). 
  (b) MD17 (Uracil) and Transition1x.}
\end{figure}

\clearpage

\begin{table}[H]
\centering
\caption{Seed 0 test errors across training fractions (Transition1x and MD17).}
\label{tab:t1x_md17_side_by_side_onefrac}
\setlength{\tabcolsep}{3pt}
\renewcommand{\arraystretch}{0.9}
\small

\begin{subtable}[t]{\linewidth}
\centering
\caption{Transition1x}
\begin{tabular}{c|ccc|ccc|ccc|ccc}
\toprule
\multirow{2}{*}{Frac (\%)} &
\multicolumn{3}{c|}{Scratch-GNN} &
\multicolumn{3}{c|}{FT-Full} &
\multicolumn{3}{c|}{Freeze MPNN – Reuse Head} &
\multicolumn{3}{c}{Freeze MPNN – New Head} \\
& MAE & RMSE & $R^2$
& MAE & RMSE & $R^2$
& MAE & RMSE & $R^2$
& MAE & RMSE & $R^2$ \\
\midrule
1  & 2.704 & 3.472 & 0.8877 & \textbf{2.334} & \textbf{2.987} & \textbf{0.9168} & 3.829 & 4.883 & 0.7778 & 4.598 & 5.943 & 0.6708 \\
5  & \textbf{1.618} & \textbf{2.083} & \textbf{0.9596} & 1.829 & 2.399 & 0.9464 & 3.112 & 4.001 & 0.8508 & 3.375 & 4.387 & 0.8206 \\
10 & 1.528 & 1.949 & 0.9646 & \textbf{1.297} & \textbf{1.775} & \textbf{0.9706} & 3.001 & 3.851 & 0.8618 & 2.967 & 3.846 & 0.8621 \\
25 & \textbf{0.987} & \textbf{1.410} & \textbf{0.9815} & 0.976 & 1.458 & 0.9802 & 2.623 & 3.399 & 0.8923 & 2.591 & 3.555 & 0.8822 \\
50 & 0.863 & 1.229 & 0.9859 & \textbf{0.624} & \textbf{0.983} & \textbf{0.9910} & 2.454 & 3.245 & 0.9019 & 2.172 & 3.220 & 0.9034 \\
\bottomrule
\end{tabular}
\end{subtable}

\vspace{0.8em}

\begin{subtable}[t]{\linewidth}
\centering
\caption{MD17}
\begin{tabular}{c|ccc|ccc|ccc|ccc}
\toprule
\multirow{2}{*}{Frac (\%)} &
\multicolumn{3}{c|}{Scratch-GNN} &
\multicolumn{3}{c|}{FT-Full} &
\multicolumn{3}{c|}{Freeze MPNN – Reuse Head} &
\multicolumn{3}{c}{Freeze MPNN – New Head} \\
& MAE & RMSE & $R^2$
& MAE & RMSE & $R^2$
& MAE & RMSE & $R^2$
& MAE & RMSE & $R^2$ \\
\midrule
1  & 3.852 & 4.920 & -0.0087 & \textbf{1.408} & \textbf{1.838} & \textbf{0.8592} & 2.240 & 2.890 & 0.6520 & 2.867 & 3.670 & 0.4387 \\
5  & 3.852 & 4.923 & -0.0099 & \textbf{0.638} & \textbf{0.878} & \textbf{0.9679} & 1.868 & 2.429 & 0.7541 & 2.813 & 3.596 & 0.4613 \\
10 & 3.852 & 4.928 & -0.0119 & \textbf{0.365} & \textbf{0.505} & \textbf{0.9894} & 1.731 & 2.251 & 0.7889 & 2.755 & 3.520 & 0.4838 \\
25 & 3.852 & 4.922 & -0.0093 & \textbf{0.168} & \textbf{0.241} & \textbf{0.9976} & 1.569 & 2.049 & 0.8250 & 2.734 & 3.493 & 0.4918 \\
50 & 3.852 & 4.919 & -0.0081 & \textbf{0.116} & \textbf{0.160} & \textbf{0.9989} & 1.490 & 1.938 & 0.8435 & 2.715 & 3.475 & 0.4967 \\
\bottomrule
\end{tabular}
\end{subtable}

\normalsize
\end{table}
\clearpage
\begin{table}[htbp]
\caption{QM9 (props 0--11): MAE (mean $\pm$ sd).}
\centering
\footnotesize
\setlength{\tabcolsep}{4pt}
\renewcommand{\arraystretch}{0.9}
\begin{tabular}{@{}l r r r r r@{}}
\toprule
\textbf{Property} & \textbf{Frac} & \textbf{FT-Full} & \textbf{Scratch-GNN} & \textbf{Freeze MPNN – Reuse Head} & \textbf{Freeze MPNN – New Head} \\
\midrule
$\mu$ & 1\%  & \textbf{0.7577$\pm$0.0165} & 0.9709$\pm$0.0768 & 1.0358$\pm$0.0017 & 1.0209$\pm$0.0016 \\
$\mu$ & 5\%  & \textbf{0.4042$\pm$0.0342} & 0.6978$\pm$0.0423 & 1.0016$\pm$0.0003 & 0.9943$\pm$0.0032 \\
$\mu$ & 10\% & \textbf{0.3409$\pm$0.0717} & 0.7095$\pm$0.0432 & 0.9882$\pm$0.0014 & 0.9800$\pm$0.0006 \\
$\mu$ & 25\% & \textbf{0.1730$\pm$0.0821} & 0.3232$\pm$0.1176 & 0.9714$\pm$0.0013 & 0.9606$\pm$0.0045 \\
$\mu$ & 50\% & \textbf{0.0900$\pm$0.0284} & 0.2250$\pm$0.0923 & 0.9598$\pm$0.0008 & 0.9475$\pm$0.0012 \\
\midrule
$\alpha$ & 1\%  & \textbf{1.4065$\pm$0.0759} & 1.8692$\pm$0.1010 & 5.0125$\pm$0.0036 & 4.9826$\pm$0.0138 \\
$\alpha$ & 5\%  & \textbf{0.8010$\pm$0.0838} & 0.9416$\pm$0.0937 & 4.8581$\pm$0.0065 & 4.8210$\pm$0.0035 \\
$\alpha$ & 10\% & \textbf{0.4146$\pm$0.0532} & 0.7051$\pm$0.0615 & 4.7901$\pm$0.0104 & 4.7410$\pm$0.0065 \\
$\alpha$ & 25\% & \textbf{0.2789$\pm$0.0257} & 0.4165$\pm$0.0579 & 4.6855$\pm$0.0128 & 4.6583$\pm$0.0150 \\
$\alpha$ & 50\% & \textbf{0.1644$\pm$0.0473} & 0.3068$\pm$0.0640 & 4.6171$\pm$0.0081 & 4.5936$\pm$0.0272 \\
\midrule
$\epsilon_{\text{HOMO}}$ & 1\%  & \textbf{0.0194$\pm$0.0007} & 0.0232$\pm$0.0006 & 0.0430$\pm$0.0001 & 0.0425$\pm$0.0003 \\
$\epsilon_{\text{HOMO}}$ & 5\%  & \textbf{0.0117$\pm$0.0014} & 0.0156$\pm$0.0013 & 0.0407$\pm$0.0001 & 0.0398$\pm$0.0005 \\
$\epsilon_{\text{HOMO}}$ & 10\% & \textbf{0.0075$\pm$0.0004} & 0.0138$\pm$0.0010 & 0.0400$\pm$0.0001 & 0.0394$\pm$0.0003 \\
$\epsilon_{\text{HOMO}}$ & 25\% & \textbf{0.0075$\pm$0.0045} & 0.00814$\pm$0.00080 & 0.0391$\pm$0.0001 & 0.0384$\pm$0.0003 \\
$\epsilon_{\text{HOMO}}$ & 50\% & \textbf{0.0036$\pm$0.0010} & 0.0047$\pm$0.0008 & 0.0384$\pm$0.0001 & 0.0376$\pm$0.0003 \\
\midrule
$\epsilon_{\text{LUMO}}$ & 1\%  & \textbf{0.0362$\pm$0.0043} & 0.0420$\pm$0.0044 & 0.0468$\pm$0.0000 & 0.0463$\pm$0.0002 \\
$\epsilon_{\text{LUMO}}$ & 5\%  & \textbf{0.0083$\pm$0.0008} & 0.0148$\pm$0.0015 & 0.0445$\pm$0.0001 & 0.0436$\pm$0.0001 \\
$\epsilon_{\text{LUMO}}$ & 10\% & \textbf{0.0077$\pm$0.0014} & 0.0096$\pm$0.0013 & 0.0432$\pm$0.0001 & 0.0427$\pm$0.0004 \\
$\epsilon_{\text{LUMO}}$ & 25\% & \textbf{0.0038$\pm$0.0010} & 0.0060$\pm$0.0008 & 0.0426$\pm$0.0001 & 0.0420$\pm$0.0000 \\
$\epsilon_{\text{LUMO}}$ & 50\% & \textbf{0.0022$\pm$0.0005} & 0.0037$\pm$0.0005 & 0.0417$\pm$0.0001 & 0.0411$\pm$0.0000 \\
\midrule
$\Delta\epsilon$ & 1\%  & \textbf{0.0356$\pm$0.0096} & 0.0421$\pm$0.0036 & 0.0504$\pm$0.0006 & 0.0506$\pm$0.0003 \\
$\Delta\epsilon$ & 5\%  & \textbf{0.0172$\pm$0.0006} & 0.0198$\pm$0.0009 & 0.0493$\pm$0.0001 & 0.0490$\pm$0.0001 \\
$\Delta\epsilon$ & 10\% & \textbf{0.0137$\pm$0.0003} & 0.0158$\pm$0.0008 & 0.0489$\pm$0.0001 & 0.0485$\pm$0.0003 \\
$\Delta\epsilon$ & 25\% & \textbf{0.0085$\pm$0.0003} & 0.0101$\pm$0.0006 & 0.0482$\pm$0.0001 & 0.0480$\pm$0.0001 \\
$\Delta\epsilon$ & 50\% & \textbf{0.0049$\pm$0.0002} & 0.0066$\pm$0.0004 & 0.0477$\pm$0.0002 & 0.0474$\pm$0.0002 \\
\midrule
$\langle R^2\rangle$ & 1\%  & \textbf{23.2168$\pm$0.9881} & 23.2620$\pm$5.1081 & 166.5560$\pm$0.2536 & 168.1886$\pm$4.1979 \\
$\langle R^2\rangle$ & 5\%  & \textbf{6.6308$\pm$0.5000} & 8.0239$\pm$0.6830 & 150.6659$\pm$0.5741 & 147.7025$\pm$1.3143 \\
$\langle R^2\rangle$ & 10\% & \textbf{4.0833$\pm$0.1075} & 6.3721$\pm$0.7614 & 146.9561$\pm$0.6701 & 145.3964$\pm$1.4968 \\
$\langle R^2\rangle$ & 25\% & \textbf{2.5925$\pm$0.3689} & 3.9823$\pm$0.8943 & 142.1898$\pm$0.5972 & 140.5308$\pm$1.4015 \\
$\langle R^2\rangle$ & 50\% & \textbf{1.4706$\pm$0.2911} & 2.7494$\pm$0.7245 & 139.2548$\pm$0.4842 & \multicolumn{1}{c}{\textemdash} \\
\midrule
\text{ZPVE} & 1\%  & \textbf{0.0010$\pm$0.0001} & 0.00224$\pm$0.00018 & 0.0058$\pm$0.0001 & 0.0058$\pm$0.0001 \\
\text{ZPVE} & 5\%  & \textbf{0.0005$\pm$0.0001} & 0.00084$\pm$0.00017 & 0.0054$\pm$0.0001 & 0.0052$\pm$0.0001 \\
\text{ZPVE} & 10\% & \textbf{0.0003$\pm$0.0000} & 0.00068$\pm$0.00008 & 0.0053$\pm$0.0001 & 0.0051$\pm$0.0001 \\
\text{ZPVE} & 25\% & \textbf{0.00016$\pm$0.00005} & 0.00044$\pm$0.00009 & 0.0051$\pm$0.0001 & 0.0049$\pm$0.0001 \\
\text{ZPVE} & 50\% & \textbf{0.00010$\pm$0.00000} & 0.00023$\pm$0.00005 & 0.0049$\pm$0.0000 & 0.0048$\pm$0.0001 \\
\midrule
$U_0$ & 1\%  & \textbf{6.8059$\pm$0.7549} & 20.34$\pm$4.02 & 55.1488$\pm$0.1482 & \multicolumn{1}{c}{\textemdash} \\
$U_0$ & 5\%  & \textbf{1.2198$\pm$0.1314} & 3.7268$\pm$1.4069 & 50.0781$\pm$0.2172 & 49.1247$\pm$0.0684 \\
$U_0$ & 10\% & \textbf{0.2278$\pm$0.0415} & 2.0008$\pm$0.5626 & 48.8050$\pm$0.2263 & 48.1325$\pm$0.1493 \\
$U_0$ & 25\% & \textbf{0.661$\pm$0.629} & 0.6943$\pm$0.4716 & 47.6216$\pm$0.0937 & 46.5978$\pm$0.1019 \\
$U_0$ & 50\% & 0.7479$\pm$1.3234 & \textbf{0.4015$\pm$0.1349} & 46.3496$\pm$0.0957 & 45.7383$\pm$0.2316 \\
\midrule
$U$ & 1\%  & \textbf{8.1865$\pm$1.7256} & 21.4002$\pm$4.8043 & 55.0049$\pm$0.2389 & 54.0091$\pm$0.3962 \\
$U$ & 5\%  & \textbf{1.3264$\pm$0.1660} & 3.7971$\pm$0.4636 & 50.0862$\pm$0.2231 & 49.1533$\pm$0.1417 \\
$U$ & 10\% & \textbf{0.2558$\pm$0.0323} & 2.0150$\pm$0.2719 & 48.7583$\pm$0.1435 & 48.0121$\pm$0.0622 \\
$U$ & 25\% & \textbf{0.1575$\pm$0.0168} & 1.2988$\pm$0.2987 & 47.5961$\pm$0.1014 & 46.5852$\pm$0.0877 \\
$U$ & 50\% & \textbf{0.1297$\pm$0.0610} & 0.3721$\pm$0.1819 & 46.3819$\pm$0.1636 & 45.7615$\pm$0.2716 \\
\midrule
$H$ & 1\%  & \textbf{8.3220$\pm$1.1318} & 22.8861$\pm$5.4500 & 54.7327$\pm$0.6307 & 53.7960$\pm$0.7556 \\
$H$ & 5\%  & \textbf{1.2112$\pm$0.3207} & 4.2645$\pm$0.7229 & 49.9731$\pm$0.2110 & 49.1671$\pm$0.1090 \\
$H$ & 10\% & \textbf{1.0197$\pm$1.3388} & 2.2663$\pm$0.3569 & 48.7792$\pm$0.1985 & 48.0704$\pm$0.0690 \\
$H$ & 25\% & 2.1081$\pm$1.0954 & \textbf{0.6889$\pm$0.2584} & 47.5994$\pm$0.1364 & 46.6205$\pm$0.1105 \\
$H$ & 50\% & \textbf{0.1272$\pm$0.0296} & 0.4319$\pm$0.0355 & 46.3839$\pm$0.1553 & 45.6545$\pm$0.3422 \\
\midrule
$G$ & 1\%  & \textbf{6.4345$\pm$0.8082} & 24.1209$\pm$3.5678 & 54.8076$\pm$0.2832 & 53.6652$\pm$0.4290 \\
$G$ & 5\%  & \textbf{1.3465$\pm$0.2090} & 3.6769$\pm$1.4491 & 50.0792$\pm$0.2375 & 49.0682$\pm$0.1579 \\
$G$ & 10\% & \textbf{0.5478$\pm$0.6099} & 2.1879$\pm$0.4418 & 49.0170$\pm$0.2175 & 48.0606$\pm$0.0685 \\
$G$ & 25\% & \textbf{0.3151$\pm$0.2209} & 0.8576$\pm$0.1648 & 47.6430$\pm$0.1432 & 46.5855$\pm$0.0968 \\
$G$ & 50\% & \textbf{0.1480$\pm$0.0623} & 0.3745$\pm$0.1275 & 46.4602$\pm$0.1084 & 45.7993$\pm$0.1058 \\
\midrule
$c_v$ & 1\%  & \textbf{0.4767$\pm$0.0815} & 0.6879$\pm$0.1588 & 2.3254$\pm$0.0088 & 2.3208$\pm$0.0213 \\
$c_v$ & 5\%  & \textbf{0.2937$\pm$0.0262} & 0.3414$\pm$0.0361 & 2.1419$\pm$0.0113 & 2.0734$\pm$0.0099 \\
$c_v$ & 10\% & \textbf{0.1328$\pm$0.0102} & 0.2473$\pm$0.0270 & 2.0922$\pm$0.0117 & 2.0468$\pm$0.0133 \\
$c_v$ & 25\% & \textbf{0.1112$\pm$0.0403} & 0.1387$\pm$0.0102 & 2.0278$\pm$0.0100 & 2.0092$\pm$0.0104 \\
$c_v$ & 50\% & \textbf{0.0683$\pm$0.0186} & 0.0925$\pm$0.0030 & 2.0014$\pm$0.0096 & 1.9843$\pm$0.0144 \\
\bottomrule
\end{tabular}
\end{table}

\begin{table}[htbp]
\caption{QM9 (props 0--11): RMSE (mean $\pm$ sd).}
\centering
\footnotesize
\setlength{\tabcolsep}{4pt}
\renewcommand{\arraystretch}{0.9}
\begin{tabular}{@{}l r r r r r@{}}
\toprule
\textbf{Property} & \textbf{Frac} & \textbf{FT-Full} & \textbf{Scratch-GNN} & \textbf{Freeze MPNN – Reuse Head} & \textbf{Freeze MPNN – New Head} \\
\midrule
$\mu$ & 1\%  & \textbf{1.0992$\pm$0.0311} & 1.3128$\pm$0.0862 & 1.3944$\pm$0.0036 & 1.3827$\pm$0.0031 \\
$\mu$ & 5\%  & \textbf{0.6340$\pm$0.0622} & 1.0122$\pm$0.0392 & 1.3560$\pm$0.0004 & 1.3464$\pm$0.0092 \\
$\mu$ & 10\% & \textbf{0.5532$\pm$0.1297} & 1.0289$\pm$0.0441 & 1.3447$\pm$0.0017 & 1.3369$\pm$0.0039 \\
$\mu$ & 25\% & \textbf{0.2965$\pm$0.1498} & 0.5224$\pm$0.2013 & 1.3270$\pm$0.0010 & 1.3183$\pm$0.0047 \\
$\mu$ & 50\% & \textbf{0.1557$\pm$0.0344} & 0.3410$\pm$0.1353 & 1.3155$\pm$0.0022 & 1.3044$\pm$0.0017 \\
\midrule
$\alpha$ & 1\%  & \textbf{2.2217$\pm$0.0922} & 2.6751$\pm$0.1500 & 6.8264$\pm$0.0097 & 6.8148$\pm$0.0319 \\
$\alpha$ & 5\%  & \textbf{1.3491$\pm$0.1416} & 1.5159$\pm$0.1436 & 6.6674$\pm$0.0064 & 6.6534$\pm$0.0246 \\
$\alpha$ & 10\% & \textbf{0.8603$\pm$0.0794} & 1.1895$\pm$0.1108 & 6.6002$\pm$0.0110 & 6.5634$\pm$0.0243 \\
$\alpha$ & 25\% & \textbf{0.5912$\pm$0.0421} & 0.7953$\pm$0.0484 & 6.4758$\pm$0.0117 & 6.4540$\pm$0.0168 \\
$\alpha$ & 50\% & \textbf{0.4540$\pm$0.0546} & 0.6076$\pm$0.0724 & 6.4010$\pm$0.0066 & 6.3655$\pm$0.0244 \\
\midrule
$\epsilon_{\text{HOMO}}$ & 1\%  & \textbf{0.0314$\pm$0.0023} & 0.0353$\pm$0.0022 & 0.0650$\pm$0.0003 & 0.0645$\pm$0.0009 \\
$\epsilon_{\text{HOMO}}$ & 5\%  & \textbf{0.0225$\pm$0.0042} & 0.0238$\pm$0.0016 & 0.0612$\pm$0.0002 & 0.0606$\pm$0.0008 \\
$\epsilon_{\text{HOMO}}$ & 10\% & \textbf{0.0141$\pm$0.0023} & 0.0213$\pm$0.0020 & 0.0601$\pm$0.0001 & 0.0601$\pm$0.0011 \\
$\epsilon_{\text{HOMO}}$ & 25\% & \textbf{0.0131$\pm$0.0054} & 0.01310$\pm$0.00143 & 0.0587$\pm$0.0001 & 0.0588$\pm$0.0018 \\
$\epsilon_{\text{HOMO}}$ & 50\% & \textbf{0.0073$\pm$0.0032} & 0.0074$\pm$0.0010 & 0.0577$\pm$0.0003 & 0.0573$\pm$0.0015 \\
\midrule
$\epsilon_{\text{LUMO}}$ & 1\%  & \textbf{0.0481$\pm$0.0048} & 0.0542$\pm$0.0045 & 0.0609$\pm$0.0001 & 0.0603$\pm$0.0002 \\
$\epsilon_{\text{LUMO}}$ & 5\%  & \textbf{0.0135$\pm$0.0012} & 0.0226$\pm$0.0021 & 0.0580$\pm$0.0001 & 0.0574$\pm$0.0001 \\
$\epsilon_{\text{LUMO}}$ & 10\% & \textbf{0.0123$\pm$0.0015} & 0.0150$\pm$0.0022 & 0.0568$\pm$0.0002 & 0.0565$\pm$0.0003 \\
$\epsilon_{\text{LUMO}}$ & 25\% & \textbf{0.0070$\pm$0.0006} & 0.0095$\pm$0.0010 & 0.0561$\pm$0.0001 & 0.0556$\pm$0.0003 \\
$\epsilon_{\text{LUMO}}$ & 50\% & \textbf{0.0049$\pm$0.0003} & 0.0065$\pm$0.0008 & 0.0552$\pm$0.0001 & 0.0546$\pm$0.0003 \\
\midrule
$\Delta\epsilon$ & 1\%  & \textbf{0.0515$\pm$0.0111} & 0.0573$\pm$0.0035 & 0.0706$\pm$0.0006 & 0.0699$\pm$0.0002 \\
$\Delta\epsilon$ & 5\%  & \textbf{0.0316$\pm$0.0007} & 0.0328$\pm$0.0022 & 0.0686$\pm$0.0001 & 0.0684$\pm$0.0004 \\
$\Delta\epsilon$ & 10\% & 0.0280$\pm$0.0002 & \textbf{0.0245$\pm$0.0008} & 0.0681$\pm$0.0001 & 0.0681$\pm$0.0005 \\
$\Delta\epsilon$ & 25\% & 0.0235$\pm$0.0002 & \textbf{0.0178$\pm$0.0016} & 0.0672$\pm$0.0001 & 0.0675$\pm$0.0009 \\
$\Delta\epsilon$ & 50\% & 0.0207$\pm$0.0001 & \textbf{0.0116$\pm$0.0011} & 0.0668$\pm$0.0001 & 0.0668$\pm$0.0006 \\
\midrule
$\langle R^2\rangle$ & 1\%  & 53.3307$\pm$3.0195 & \textbf{40.5592$\pm$4.8106} & 234.4117$\pm$0.5865 & 238.2671$\pm$2.7102 \\
$\langle R^2\rangle$ & 5\%  & 21.9086$\pm$4.3777 & \textbf{18.1305$\pm$1.4486} & 211.5598$\pm$0.6974 & 207.1786$\pm$0.7734 \\
$\langle R^2\rangle$ & 10\% & 15.8307$\pm$5.1456 & \textbf{14.7323$\pm$1.9581} & 206.0278$\pm$0.9465 & 203.5778$\pm$0.9030 \\
$\langle R^2\rangle$ & 25\% & 9.8263$\pm$1.9435 & \textbf{9.5217$\pm$2.2620} & 199.7364$\pm$0.8563 & 197.3767$\pm$0.5750 \\
$\langle R^2\rangle$ & 50\% & \textbf{3.1432$\pm$1.2702} & 6.2765$\pm$2.2011 & 196.1412$\pm$0.6511 & \multicolumn{1}{c}{\textemdash} \\
\midrule
\text{ZPVE} & 1\%  & \textbf{0.0015$\pm$0.0002} & 0.00312$\pm$0.00016 & 0.0079$\pm$0.0001 & 0.0079$\pm$0.0001 \\
\text{ZPVE} & 5\%  & \textbf{0.0007$\pm$0.0001} & 0.00122$\pm$0.00019 & 0.0073$\pm$0.0001 & 0.0072$\pm$0.0001 \\
\text{ZPVE} & 10\% & \textbf{0.0005$\pm$0.0000} & 0.0010$\pm$0.0001 & 0.0071$\pm$0.0000 & 0.0070$\pm$0.0000 \\
\text{ZPVE} & 25\% & \textbf{0.00028$\pm$0.00004} & 0.00062$\pm$0.00011 & 0.0068$\pm$0.0001 & 0.0067$\pm$0.0002 \\
\text{ZPVE} & 50\% & \textbf{0.00020$\pm$0.00000} & 0.00033$\pm$0.00010 & 0.0066$\pm$0.0001 & 0.0065$\pm$0.0003 \\
\midrule
$U_0$ & 1\%  & \textbf{12.4224$\pm$0.5643} & 30.52$\pm$4.81 & 75.1424$\pm$0.2326 & \multicolumn{1}{c}{\textemdash} \\
$U_0$ & 5\%  & \textbf{3.6411$\pm$1.2723} & 7.9565$\pm$2.7541 & 68.2204$\pm$0.1942 & 66.9494$\pm$0.1672 \\
$U_0$ & 10\% & \textbf{0.8269$\pm$0.1438} & 5.0344$\pm$0.7367 & 65.9464$\pm$0.1846 & 65.4106$\pm$0.2578 \\
$U_0$ & 25\% & 2.345$\pm$1.900 & \textbf{2.0024$\pm$1.0222} & 63.7465$\pm$0.3282 & 62.8722$\pm$0.4157 \\
$U_0$ & 50\% & \textbf{1.4182$\pm$1.7119} & 2.2912$\pm$0.6134 & 61.8331$\pm$0.2224 & 61.7864$\pm$0.7091 \\
\midrule
$U$ & 1\%  & \textbf{14.3750$\pm$2.4058} & 30.8397$\pm$6.3372 & 74.9396$\pm$0.3829 & 75.3829$\pm$0.6211 \\
$U$ & 5\%  & \textbf{3.6353$\pm$0.7986} & 7.9399$\pm$0.9619 & 68.1858$\pm$0.2560 & 66.9354$\pm$0.0577 \\
$U$ & 10\% & \textbf{0.8459$\pm$0.1153} & 5.1327$\pm$0.6310 & 65.9359$\pm$0.1059 & 65.2291$\pm$0.3336 \\
$U$ & 25\% & \textbf{0.7297$\pm$0.0594} & 3.2095$\pm$0.6603 & 63.7476$\pm$0.4400 & 62.9208$\pm$0.6109 \\
$U$ & 50\% & \textbf{0.4196$\pm$0.1694} & 2.1307$\pm$1.3483 & 61.8695$\pm$0.3004 & 61.7847$\pm$0.7101 \\
\midrule
$H$ & 1\%  & \textbf{14.9561$\pm$2.2223} & 33.1715$\pm$6.1513 & 74.4733$\pm$1.0421 & 75.3221$\pm$0.7833 \\
$H$ & 5\%  & \textbf{3.6540$\pm$0.7941} & 9.0532$\pm$1.5772 & 67.9623$\pm$0.3059 & 67.1212$\pm$0.1870 \\
$H$ & 10\% & \textbf{2.2634$\pm$1.9150} & 5.2958$\pm$0.5094 & 65.8999$\pm$0.1755 & 65.3445$\pm$0.3194 \\
$H$ & 25\% & 4.1636$\pm$1.7231 & \textbf{2.2006$\pm$0.4154} & 63.7764$\pm$0.4765 & 62.8851$\pm$0.4608 \\
$H$ & 50\% & \textbf{0.5788$\pm$0.2786} & 1.7848$\pm$0.4448 & 61.9653$\pm$0.5602 & 61.6874$\pm$0.8141 \\
\midrule
$G$ & 1\%  & \textbf{12.0347$\pm$1.0884} & 34.6739$\pm$3.5364 & 74.6174$\pm$0.4509 & 75.1795$\pm$0.4777 \\
$G$ & 5\%  & \textbf{3.8139$\pm$0.6396} & 7.8531$\pm$2.8004 & 68.1259$\pm$0.3587 & 66.9176$\pm$0.1089 \\
$G$ & 10\% & \textbf{1.1244$\pm$0.7131} & 5.0506$\pm$0.9337 & 66.1711$\pm$0.1795 & 65.3407$\pm$0.3569 \\
$G$ & 25\% & \textbf{1.0722$\pm$0.7492} & 2.1913$\pm$0.4460 & 63.8013$\pm$0.3822 & 62.9467$\pm$0.6000 \\
$G$ & 50\% & \textbf{0.5986$\pm$0.2376} & 1.5450$\pm$0.3266 & 62.0011$\pm$0.4610 & 61.8870$\pm$0.2618 \\
\midrule
$c_v$ & 1\%  & \textbf{0.6930$\pm$0.0914} & 0.9104$\pm$0.1951 & 3.0341$\pm$0.0051 & 3.0421$\pm$0.0136 \\
$c_v$ & 5\%  & \textbf{0.4353$\pm$0.0366} & 0.4728$\pm$0.0423 & 2.8346$\pm$0.0057 & 2.7706$\pm$0.0066 \\
$c_v$ & 10\% & \textbf{0.2449$\pm$0.0339} & 0.3477$\pm$0.0377 & 2.7872$\pm$0.0140 & 2.7444$\pm$0.0050 \\
$c_v$ & 25\% & \textbf{0.1961$\pm$0.0384} & 0.2028$\pm$0.0126 & 2.7275$\pm$0.0119 & 2.7110$\pm$0.0016 \\
$c_v$ & 50\% & \textbf{0.1020$\pm$0.0205} & 0.1337$\pm$0.0041 & 2.6984$\pm$0.0025 & 2.6827$\pm$0.0043 \\
\bottomrule
\end{tabular}
\end{table}

\begin{table}[htbp]
\caption{QM9 (props 0--11): $R^2$ (mean $\pm$ sd).}
\centering
\footnotesize
\setlength{\tabcolsep}{4pt}
\renewcommand{\arraystretch}{0.9}
\begin{tabular}{@{}l r r r r r@{}}
\toprule
\textbf{Property} & \textbf{Frac} & \textbf{FT-Full} & \textbf{Scratch-GNN} & \textbf{Freeze MPNN – Reuse Head} & \textbf{Freeze MPNN – New Head} \\
\midrule
$\mu$ & 1\%  & \textbf{0.4637$\pm$0.0257} & 0.2329$\pm$0.0961 & 0.1418$\pm$0.0045 & 0.1561$\pm$0.0039 \\
$\mu$ & 5\%  & \textbf{0.8211$\pm$0.0339} & 0.5461$\pm$0.0353 & 0.1884$\pm$0.0004 & 0.1952$\pm$0.0006 \\
$\mu$ & 10\% & \textbf{0.8570$\pm$0.0574} & 0.5273$\pm$0.0471 & 0.2020$\pm$0.0020 & 0.2087$\pm$0.0011 \\
$\mu$ & 25\% & \textbf{0.9544$\pm$0.0447} & 0.8695$\pm$0.0912 & 0.2228$\pm$0.0012 & 0.2329$\pm$0.0055 \\
$\mu$ & 50\% & \textbf{0.9892$\pm$0.0045} & 0.9419$\pm$0.0489 & 0.2362$\pm$0.0025 & 0.2491$\pm$0.0019 \\
\midrule
$\alpha$ & 1\%  & \textbf{0.9260$\pm$0.0063} & 0.8925$\pm$0.0114 & 0.3030$\pm$0.0020 & 0.3036$\pm$0.0030 \\
$\alpha$ & 5\%  & \textbf{0.9725$\pm$0.0057} & 0.9653$\pm$0.0071 & 0.3351$\pm$0.0013 & 0.3364$\pm$0.0017 \\
$\alpha$ & 10\% & \textbf{0.9887$\pm$0.0020} & 0.9787$\pm$0.0038 & 0.3484$\pm$0.0022 & 0.3540$\pm$0.0011 \\
$\alpha$ & 25\% & \textbf{0.9948$\pm$0.0008} & 0.9906$\pm$0.0011 & 0.3728$\pm$0.0023 & 0.3770$\pm$0.0032 \\
$\alpha$ & 50\% & \textbf{0.9970$\pm$0.0009} & 0.9945$\pm$0.0014 & 0.3871$\pm$0.0013 & 0.3925$\pm$0.0059 \\
\midrule
$\epsilon_{\text{HOMO}}$ & 1\%  & \textbf{0.8707$\pm$0.0163} & 0.8357$\pm$0.0185 & 0.4423$\pm$0.0049 & 0.4539$\pm$0.0078 \\
$\epsilon_{\text{HOMO}}$ & 5\%  & \textbf{0.9318$\pm$0.0264} & 0.9252$\pm$0.0104 & 0.5061$\pm$0.0040 & 0.5176$\pm$0.0094 \\
$\epsilon_{\text{HOMO}}$ & 10\% & \textbf{0.9737$\pm$0.0084} & 0.9398$\pm$0.0111 & 0.5233$\pm$0.0022 & 0.5260$\pm$0.0113 \\
$\epsilon_{\text{HOMO}}$ & 25\% & 0.9747$\pm$0.0210 & \textbf{0.9775$\pm$0.0045} & 0.5449$\pm$0.0010 & 0.5467$\pm$0.0220 \\
$\epsilon_{\text{HOMO}}$ & 50\% & 0.9918$\pm$0.0079 & \textbf{0.9925$\pm$0.0022} & 0.5609$\pm$0.0040 & 0.5684$\pm$0.0205 \\
\midrule
$\epsilon_{\text{LUMO}}$ & 1\%  & \textbf{0.5961$\pm$0.0794} & 0.4881$\pm$0.0836 & 0.3571$\pm$0.0009 & 0.3670$\pm$0.0013 \\
$\epsilon_{\text{LUMO}}$ & 5\%  & \textbf{0.9683$\pm$0.0058} & 0.9104$\pm$0.0160 & 0.4181$\pm$0.0015 & 0.4291$\pm$0.0013 \\
$\epsilon_{\text{LUMO}}$ & 10\% & \textbf{0.9733$\pm$0.0064} & 0.9607$\pm$0.0122 & 0.4416$\pm$0.0024 & 0.4454$\pm$0.0016 \\
$\epsilon_{\text{LUMO}}$ & 25\% & \textbf{0.9916$\pm$0.0016} & 0.9843$\pm$0.0032 & 0.4553$\pm$0.0013 & 0.4621$\pm$0.0015 \\
$\epsilon_{\text{LUMO}}$ & 50\% & \textbf{0.9957$\pm$0.0006} & 0.9926$\pm$0.0019 & 0.4720$\pm$0.0012 & 0.4803$\pm$0.0013 \\
\midrule
$\Delta\epsilon$ & 1\%  & \textbf{0.4726$\pm$0.2293} & 0.3787$\pm$0.0805 & 0.0688$\pm$0.0017 & 0.0745$\pm$0.0038 \\
$\Delta\epsilon$ & 5\%  & \textbf{0.8101$\pm$0.0089} & 0.7964$\pm$0.0259 & 0.1088$\pm$0.0015 & 0.1156$\pm$0.0037 \\
$\Delta\epsilon$ & 10\% & 0.8508$\pm$0.0024 & \textbf{0.8863$\pm$0.0070} & 0.1204$\pm$0.0015 & 0.1250$\pm$0.0057 \\
$\Delta\epsilon$ & 25\% & 0.8948$\pm$0.0017 & \textbf{0.9396$\pm$0.0111} & 0.1429$\pm$0.0012 & 0.1415$\pm$0.0083 \\
$\Delta\epsilon$ & 50\% & 0.9187$\pm$0.0011 & \textbf{0.9743$\pm$0.0051} & 0.1534$\pm$0.0031 & 0.1569$\pm$0.0056 \\
\midrule
$\langle R^2\rangle$ & 1\%  & 0.9637$\pm$0.0039 & \textbf{0.9788$\pm$0.0053} & 0.2989$\pm$0.0035 & 0.2772$\pm$0.0152 \\
$\langle R^2\rangle$ & 5\%  & 0.9936$\pm$0.0021 & \textbf{0.9958$\pm$0.0007} & 0.4289$\pm$0.0038 & 0.4533$\pm$0.0033 \\
$\langle R^2\rangle$ & 10\% & 0.9965$\pm$0.0022 & \textbf{0.9972$\pm$0.0007} & 0.4584$\pm$0.0050 & 0.4722$\pm$0.0029 \\
$\langle R^2\rangle$ & 25\% & 0.9987$\pm$0.0005 & \textbf{0.9989$\pm$0.0004} & 0.4910$\pm$0.0044 & 0.5038$\pm$0.0023 \\
$\langle R^2\rangle$ & 50\% & \textbf{0.99986$\pm$0.00011} & 0.99938$\pm$0.00044 & 0.5091$\pm$0.0033 & \multicolumn{1}{c}{\textemdash} \\
\midrule
\text{ZPVE} & 1\%  & \textbf{0.9905$\pm$0.0020} & 0.9592$\pm$0.0041 & 0.7453$\pm$0.0043 & 0.7480$\pm$0.0068 \\
\text{ZPVE} & 5\%  & \textbf{0.9982$\pm$0.0005} & 0.9936$\pm$0.0021 & 0.7833$\pm$0.0018 & 0.7870$\pm$0.0024 \\
\text{ZPVE} & 10\% & \textbf{0.9991$\pm$0.0001} & 0.9958$\pm$0.0006 & 0.7924$\pm$0.0014 & 0.7996$\pm$0.0027 \\
\text{ZPVE} & 25\% & \textbf{0.99969$\pm$0.00007} & 0.99819$\pm$0.00069 & 0.8092$\pm$0.0027 & 0.8185$\pm$0.0031 \\
\text{ZPVE} & 50\% & \textbf{0.99986$\pm$0.00003} & 0.99953$\pm$0.00020 & 0.8229$\pm$0.0012 & 0.8317$\pm$0.0044 \\
\midrule
$U_0$ & 1\%  & \textbf{0.9925$\pm$0.0007} & 0.9535$\pm$0.0145 & 0.7249$\pm$0.0017 & \multicolumn{1}{c}{\textemdash} \\
$U_0$ & 5\%  & \textbf{0.99929$\pm$0.00042} & 0.9966$\pm$0.0019 & 0.7724$\pm$0.0009 & 0.7809$\pm$0.0024 \\
$U_0$ & 10\% & \textbf{0.999965$\pm$0.000010} & 0.9987$\pm$0.0004 & 0.7872$\pm$0.0021 & 0.7907$\pm$0.0033 \\
$U_0$ & 25\% & 0.99954$\pm$0.00051 & \textbf{0.9998$\pm$0.0002} & 0.8013$\pm$0.0036 & 0.8066$\pm$0.0043 \\
$U_0$ & 50\% & \textbf{0.99979$\pm$0.00036} & 0.9997$\pm$0.0002 & 0.8130$\pm$0.0028 & 0.8132$\pm$0.0059 \\
\midrule
$U$ & 1\%  & \textbf{0.98958$\pm$0.00316} & 0.9522$\pm$0.0186 & 0.7253$\pm$0.0029 & 0.7231$\pm$0.0046 \\
$U$ & 5\%  & \textbf{0.99932$\pm$0.00023} & 0.9969$\pm$0.0007 & 0.7726$\pm$0.0016 & 0.7808$\pm$0.0022 \\
$U$ & 10\% & \textbf{0.99997$\pm$0.00001} & 0.9987$\pm$0.0003 & 0.7874$\pm$0.0020 & 0.7919$\pm$0.0039 \\
$U$ & 25\% & \textbf{0.999974$\pm$0.000004} & 0.9995$\pm$0.0002 & 0.8011$\pm$0.0046 & 0.8064$\pm$0.0053 \\
$U$ & 50\% & \textbf{0.99999$\pm$0.00001} & 0.9997$\pm$0.0003 & 0.8128$\pm$0.0030 & 0.8133$\pm$0.0059 \\
\midrule
$H$ & 1\%  & \textbf{0.9890$\pm$0.0035} & 0.9450$\pm$0.0199 & 0.7287$\pm$0.0081 & 0.7224$\pm$0.0055 \\
$H$ & 5\%  & \textbf{0.99926$\pm$0.00032} & 0.9959$\pm$0.0014 & 0.7742$\pm$0.0019 & 0.7795$\pm$0.0032 \\
$H$ & 10\% & \textbf{0.99961$\pm$0.00052} & 0.9986$\pm$0.0003 & 0.7876$\pm$0.0017 & 0.7911$\pm$0.0040 \\
$H$ & 25\% & 0.99905$\pm$0.00056 & \textbf{0.9998$\pm$0.0001} & 0.8009$\pm$0.0050 & 0.8066$\pm$0.0043 \\
$H$ & 50\% & \textbf{0.99998$\pm$0.00001} & 0.9998$\pm$0.0001 & 0.8120$\pm$0.0050 & 0.8138$\pm$0.0064 \\
\midrule
$G$ & 1\%  & \textbf{0.9928$\pm$0.0014} & 0.9410$\pm$0.0117 & 0.7276$\pm$0.0037 & 0.7235$\pm$0.0021 \\
$G$ & 5\%  & \textbf{0.99927$\pm$0.00023} & 0.9967$\pm$0.0023 & 0.7731$\pm$0.0018 & 0.7811$\pm$0.0023 \\
$G$ & 10\% & \textbf{0.99991$\pm$0.00011} & 0.9987$\pm$0.0005 & 0.7867$\pm$0.0012 & 0.7911$\pm$0.0041 \\
$G$ & 25\% & \textbf{0.99993$\pm$0.00009} & 0.9998$\pm$0.0001 & 0.8009$\pm$0.0040 & 0.8063$\pm$0.0052 \\
$G$ & 50\% & \textbf{0.99998$\pm$0.00002} & 0.9999$\pm$0.0001 & 0.8119$\pm$0.0045 & 0.8126$\pm$0.0030 \\
\midrule
$c_v$ & 1\%  & \textbf{0.9704$\pm$0.0080} & 0.9473$\pm$0.0239 & 0.4409$\pm$0.0015 & 0.4383$\pm$0.0048 \\
$c_v$ & 5\%  & \textbf{0.9884$\pm$0.0019} & 0.9863$\pm$0.0025 & 0.5117$\pm$0.0019 & 0.5337$\pm$0.0026 \\
$c_v$ & 10\% & \textbf{0.9964$\pm$0.0009} & 0.9926$\pm$0.0016 & 0.5282$\pm$0.0052 & 0.5424$\pm$0.0015 \\
$c_v$ & 25\% & \textbf{0.99760$\pm$0.00095} & 0.9975$\pm$0.0003 & 0.5482$\pm$0.0044 & 0.5534$\pm$0.0006 \\
$c_v$ & 50\% & \textbf{0.99935$\pm$0.00025} & 0.9989$\pm$0.0001 & 0.5579$\pm$0.0009 & 0.5632$\pm$0.0005 \\
\bottomrule
\end{tabular}
\end{table}
\begin{table}[H]
\centering
\scriptsize
\setlength{\tabcolsep}{3pt}
\renewcommand{\arraystretch}{0.9}
\caption{Transition1x test set — mean $\pm$ std across seeds (0–4). Lower is better for MAE/RMSE; higher is better for $R^2$.}
\label{tab:t1x_seedwise_meanstd}

\begin{adjustbox}{max width=\linewidth}
\begin{minipage}{\linewidth}

\begin{subtable}[t]{0.95\linewidth}
\centering
\caption{MAE $\downarrow$}
\begin{tabular}{c|cccc}
\toprule
\textbf{Fraction (\%)} & \textbf{FT-Full} & \textbf{Freeze MPNN – Reuse Head} & \textbf{Freeze MPNN – New Head} & \textbf{Scratch-GNN} \\
\midrule
1   & \textbf{2.360$\pm$0.087} & 3.824$\pm$0.007 & 4.603$\pm$0.026 & 2.707$\pm$0.036 \\
5   & 1.737$\pm$0.093 & 3.151$\pm$0.022 & 3.297$\pm$0.043 & \textbf{1.638$\pm$0.044} \\
10  & \textbf{1.313$\pm$0.102} & 2.990$\pm$0.011 & 3.016$\pm$0.056 & 1.505$\pm$0.032 \\
25  & \textbf{0.913$\pm$0.041} & 2.620$\pm$0.024 & 2.523$\pm$0.039 & 0.918$\pm$0.088 \\
50  & \textbf{0.634$\pm$0.023} & 2.449$\pm$0.013 & 2.187$\pm$0.009 & 0.699$\pm$0.105 \\
\bottomrule
\end{tabular}
\end{subtable}

\vspace{0.4\baselineskip}

\begin{subtable}[t]{0.95\linewidth}
\centering
\caption{RMSE $\downarrow$}
\begin{tabular}{c|cccc}
\toprule
\textbf{Fraction (\%)} &\textbf{FT-Full} & \textbf{Freeze MPNN – Reuse Head} & \textbf{Freeze MPNN – New Head} & \textbf{Scratch-GNN} \\
\midrule
1   & 3.021$\pm$0.113 & 4.882$\pm$0.003 & 5.929$\pm$0.034 & \textbf{3.477$\pm$0.051} \\
5   & 2.290$\pm$0.110 & 4.050$\pm$0.028 & 4.293$\pm$0.053 & \textbf{2.079$\pm$0.055} \\
10  &  \textbf{1.798$\pm$0.130} & 3.849$\pm$0.012 & 3.919$\pm$0.074 & 1.930$\pm$0.029 \\
25  & 1.355$\pm$0.064 & 3.401$\pm$0.023 & 3.538$\pm$0.015 & \textbf{1.307$\pm$0.120} \\
50  & \textbf{1.000$\pm$0.029} & 3.229$\pm$0.016 & 3.243$\pm$0.014 & 1.020$\pm$0.130 \\
\bottomrule
\end{tabular}
\end{subtable}

\vspace{0.4\baselineskip}

\begin{subtable}[t]{0.95\linewidth}
\centering
\caption{$R^2$ $\uparrow$}
\begin{tabular}{c|cccc}
\toprule
\textbf{Fraction (\%)} & \textbf{FT-Full} & \textbf{Freeze MPNN – Reuse Head} & \textbf{Freeze MPNN – New Head} & \textbf{Scratch-GNN} \\
\midrule
1   & \textbf{0.9148$\pm$0.0064} & 0.7779$\pm$0.0003 & 0.6724$\pm$0.0038 & 0.8873$\pm$0.0033 \\
5   & 0.9510$\pm$0.0046 & 0.8471$\pm$0.0021 & 0.8282$\pm$0.0042 & \textbf{0.9597$\pm$0.0022} \\
10  & \textbf{0.9697$\pm$0.0042} & 0.8620$\pm$0.0009 & 0.8568$\pm$0.0054 & 0.9653$\pm$0.0010 \\
25  & 0.9828$\pm$0.0016 & 0.8922$\pm$0.0015 & 0.8834$\pm$0.0010 & \textbf{0.9839$\pm$0.0028} \\
50  & \textbf{0.9907$\pm$0.0006} & 0.9028$\pm$0.0010 & 0.9020$\pm$0.0008 & 0.9902$\pm$0.0025 \\
\bottomrule
\end{tabular}
\end{subtable}

\end{minipage}
\end{adjustbox}
\end{table}

\begin{table}[H]
\centering
\scriptsize
\setlength{\tabcolsep}{3pt}
\renewcommand{\arraystretch}{0.9}
\caption{MD17 test set — mean $\pm$ std across seeds. Lower is better for MAE/RMSE; higher is better for $R^2$. \emph{Note:} FT-Full at 10\% excludes corrupted seed4; 5\% uses seeds \{0,1,2,4\}.}
\label{tab:md17_seedwise_meanstd}

\begin{adjustbox}{max width=\linewidth}
\begin{minipage}{\linewidth}

\begin{subtable}[t]{0.95\linewidth}
\centering
\caption{MAE $\downarrow$}
\begin{tabular}{c|cccc}
\toprule
\textbf{Fraction (\%)} & \textbf{FT-Full} & \textbf{Freeze MPNN – Reuse Head} & \textbf{Freeze MPNN – New Head} & \textbf{Scratch-GNN} \\
\midrule
1   & \textbf{1.394$\pm$0.055} & 2.246$\pm$0.037 & 2.867$\pm$0.002 & 3.852$\pm$0.000 \\
5   & \textbf{0.837$\pm$0.324} & 1.865$\pm$0.014 & 2.811$\pm$0.004 & 3.852$\pm$0.001 \\
10  & \textbf{0.394$\pm$0.027} & 1.743$\pm$0.010 & 2.760$\pm$0.004 & 3.852$\pm$0.001 \\
25  & \textbf{0.179$\pm$0.012} & 1.586$\pm$0.019 & 2.738$\pm$0.004 & 3.852$\pm$0.000 \\
50  & \textbf{0.113$\pm$0.006} & 1.490$\pm$0.006 & 2.713$\pm$0.004 & 3.852$\pm$0.000 \\
100 & \textbf{0.079$\pm$0.017} & 1.447$\pm$0.015$^\ast$ & 2.698$\pm$0.003 & 3.852$\pm$0.000 \\
\bottomrule
\end{tabular}
\end{subtable}

\vspace{0.4\baselineskip}

\begin{subtable}[t]{0.95\linewidth}
\centering
\caption{RMSE $\downarrow$}
\begin{tabular}{c|cccc}
\toprule
\textbf{Fraction (\%)} &\textbf{FT-Full} & \textbf{Freeze MPNN – Reuse Head} & \textbf{Freeze MPNN – New Head} & \textbf{Scratch-GNN} \\
\midrule
1   & \textbf{1.819$\pm$0.072} & 2.904$\pm$0.041 & 3.670$\pm$0.004 & 4.923$\pm$0.004 \\
5   & \textbf{1.138$\pm$0.425} & 2.417$\pm$0.026 & 3.594$\pm$0.005 & 4.922$\pm$0.001 \\
10  & \textbf{0.547$\pm$0.040} & 2.271$\pm$0.014 & 3.526$\pm$0.006 & 4.928$\pm$0.001 \\
25   & \textbf{0.256$\pm$0.016} & 2.055$\pm$0.025 & 3.498$\pm$0.005 & 4.919$\pm$0.002 \\
50   & \textbf{0.157$\pm$0.008} & 1.941$\pm$0.006 & 3.473$\pm$0.005 & 4.919$\pm$0.000 \\
100   & \textbf{0.109$\pm$0.025} & 1.848$\pm$0.040$^\ast$ & 3.448$\pm$0.004 & 4.920$\pm$0.001 \\
\bottomrule
\end{tabular}
\end{subtable}

\vspace{0.4\baselineskip}

\begin{subtable}[t]{0.95\linewidth}
\centering
\caption{$R^2$ $\uparrow$}
\begin{tabular}{c|cccc}
\toprule
\textbf{Fraction (\%)} & \textbf{FT-Full} & \textbf{Freeze MPNN – Reuse Head} & \textbf{Freeze MPNN – New Head} & \textbf{Scratch-GNN} \\
\midrule
1   & \textbf{0.8620$\pm$0.0110} & 0.6487$\pm$0.0103 & 0.4387$\pm$0.0013 & -0.0091$\pm$0.0016 \\
5   & \textbf{0.9404$\pm$0.0475} & 0.7547$\pm$0.0054 & 0.4617$\pm$0.0014 & -0.0094$\pm$0.0005 \\
10  & \textbf{0.9875$\pm$0.0018} & 0.7852$\pm$0.0025 & 0.4819$\pm$0.0018 & -0.0116$\pm$0.0004 \\
25  & \textbf{0.9973$\pm$0.0003} & 0.8241$\pm$0.0054 & 0.4900$\pm$0.0014 & -0.0086$\pm$0.0010 \\
50  & \textbf{0.9990$\pm$0.0001} & 0.8432$\pm$0.0010 & 0.4976$\pm$0.0015 & -0.0081$\pm$0.0000 \\
100 & \textbf{0.9995$\pm$0.0002} & 0.8576$\pm$0.0063$^\ast$ & 0.5047$\pm$0.0012 & -0.0088$\pm$0.0003 \\
\bottomrule
\end{tabular}
\end{subtable}

\end{minipage}
\end{adjustbox}
\end{table}

\begin{table}[H]
\centering
\caption{Epochs to reach within 2\% of best validation MAE (mean$\pm$std; lower is better).}
\label{tab:convergence_2pct_all}
\setlength{\tabcolsep}{2pt}        
\renewcommand{\arraystretch}{0.8}  
\small

\begin{adjustbox}{max width=\linewidth}
\begin{minipage}{\linewidth}

\begin{subtable}[t]{\linewidth}
\centering
\caption{MD17 (Uracil) — epochs to reach within 2\% of best \textbf{val MAE} (mean$\pm$std over 5 seeds).}
\label{tab:md17_convergence_2pct}
\begin{tabular}{c|cccc}
\toprule
\textbf{Fraction (\%)} & \textbf{FT-Full} & \textbf{Freeze MPNN – Reuse Head} & \textbf{Freeze MPNN – New Head} & \textbf{Scratch-GNN} \\
\midrule
1   & 76.8$\pm$3.3  & 50.8$\pm$5.7  & 19.8$\pm$2.9 & -- \\
5   & 89.4$\pm$4.0  & 66.4$\pm$6.3  & 17.4$\pm$3.9 & -- \\
10  & 70.0$\pm$35.3 & 61.0$\pm$6.6  & 29.0$\pm$0.0 & -- \\
25  & 92.6$\pm$3.8  & 80.0$\pm$7.1  & 22.2$\pm$3.1 & -- \\
50  & 91.0$\pm$2.8  & 74.6$\pm$3.9  & 20.4$\pm$2.7 & -- \\
100 & 88.8$\pm$8.2  & 67.0$\pm$7.0  & 18.8$\pm$0.4 & -- \\
\bottomrule
\end{tabular}
\end{subtable}

\vspace{0.6em}

\begin{subtable}[t]{\linewidth}
\centering
\caption{Transition1x — epochs to reach within 2\% of best \textbf{val MAE} (mean$\pm$std over 5 seeds).}
\label{tab:t1x_convergence_2pct}
\begin{tabular}{c|cccc}
\toprule
\textbf{Fraction (\%)} & \textbf{FT-Full} & \textbf{Freeze MPNN – Reuse Head} & \textbf{Freeze MPNN – New Head} & \textbf{Scratch-GNN} \\
\midrule
1   & 47.0$\pm$6.8  & 59.2$\pm$4.9  & 18.2$\pm$1.1 & 42.6$\pm$11.5 \\
5   & 55.2$\pm$16.4 & 45.6$\pm$9.4  & 45.6$\pm$4.7 & 84.6$\pm$5.6  \\
10  & 72.8$\pm$6.3  & 50.4$\pm$3.2  & 47.6$\pm$4.7 & 90.8$\pm$4.2  \\
25  & 79.4$\pm$6.7  & 54.6$\pm$11.2 & 69.6$\pm$7.2 & 89.6$\pm$2.6  \\
50  & 77.6$\pm$6.8  & 58.8$\pm$7.8  & 77.0$\pm$2.9 & 92.8$\pm$3.3  \\
100 & 87.0$\pm$5.2  & 77.6$\pm$4.4  & 77.0$\pm$6.9 & 84.6$\pm$9.8  \\
\bottomrule
\end{tabular}
\end{subtable}

\vspace{0.6em}

\begin{subtable}[t]{\linewidth}
\centering
\caption{QM9 — epochs to reach within 2\% of best \textbf{val MAE}. Each cell is mean$\pm$std \emph{across properties} (per-property values already averaged across seeds).}
\label{tab:qm9_convergence_meanstd}
\begin{tabular}{c|cccc}
\toprule
\textbf{Fraction (\%)} & \textbf{FT-Full} & \textbf{Freeze MPNN – Reuse Head} & \textbf{Freeze MPNN – New Head} & \textbf{Scratch-GNN} \\
\midrule
1   & 53.2$\pm$22.3 & 28.4$\pm$13.2 & 25.8$\pm$11.7 & 83.7$\pm$17.9 \\
5   & 60.2$\pm$25.8 & 28.9$\pm$14.4 & 31.3$\pm$15.5 & 84.6$\pm$11.1 \\
10  & 61.0$\pm$27.1 & 30.4$\pm$10.9 & 30.2$\pm$10.7 & 82.8$\pm$18.4 \\
25  & 52.6$\pm$24.5 & 33.0$\pm$8.7  & 33.8$\pm$13.1 & 83.7$\pm$16.1 \\
50  & 65.2$\pm$25.9 & 39.2$\pm$12.0 & 36.6$\pm$11.2 & 91.1$\pm$7.1  \\
100 & 79.8$\pm$21.8 & 38.0$\pm$10.5 & 44.2$\pm$13.3 & 88.3$\pm$8.9  \\
\bottomrule
\end{tabular}
\end{subtable}

\end{minipage}
\end{adjustbox}

\normalsize
\end{table}

\end{document}